\documentclass[]{aastex701}

\usepackage{xspace} 
\usepackage{amsmath}

\usepackage{siunitx}
\DeclareSIUnit{\mmag}{mmag}
\DeclareSIUnit{\mag}{mag}
\DeclareSIUnit{\dex}{dex}
\DeclareSIUnit{\parsec}{pc}
\DeclareSIUnit{\year}{yr}
\DeclareSIUnit{\Msun}{\mathnormal{M_\odot}}
\DeclareSIUnit{\Rsun}{\mathnormal{R_\odot}}
\newcommand{\unsim}{\mathord{\sim}}

\newcommand{\phoebents}{\textsc{phoebe}}
\newcommand{\phoebe}{\phoebents~}

\newcommand{\phoebaints}{\textsc{phoebai}}
\newcommand{\phoebai}{\phoebaints~}

\newcommand{\phoenixnts}{\textsc{phoenix}}
\newcommand{\phoenix}{\phoenixnts~}

\newcommand{\teff}{T_{\mathrm{eff}}}
\newcommand{\logg}{\log \, g}
\newcommand{\abun}{[\mathrm{M}/\mathrm{H}]}
\newcommand{\gbp}{G_\mathrm{BP}}
\newcommand{\grp}{G_\mathrm{RP}}
\newcommand{\ebv}{E_{B-V}}

\newcommand{\keplernts}{Kepler}
\newcommand{\kepler}{\keplernts~}

\newcommand{\tessnts}{TESS}
\newcommand{\tess}{\tessnts~}

\newcommand{\op}[1]{\texttt{#1}}

\renewcommand{\vec}[1]{\boldsymbol{\mathbf{#1}}}

\begin{document}

\title{Gaia Eclipsing Binary Stars. Model solutions for 1+ million systems in Gaia DR4}

\author[orcid=0000-0002-1913-0281,sname='Prša']{Andrej Prša}
\affiliation{Villanova University, Dept.~of Astrophysics and Planetary Science, 800 E Lancaster Ave, Villanova PA 19085, USA}
\email[show]{aprsa@villanova.edu}

\author[orcid=0000-0002-3051-274X]{Marcin Wrona}
\affiliation{Villanova University, Dept.~of Astrophysics and Planetary Science, 800 E Lancaster Ave, Villanova PA 19085, USA}
\affiliation{Astronomical Observatory, University of Warsaw, Al. Ujazdowskie 4, 00-478 Warszawa, Poland}
\email{marcin.wrona@villanova.edu}

\author[orcid=0000-0003-4200-7852]{Matthias Fabry}
\affiliation{Villanova University, Dept.~of Astrophysics and Planetary Science, 800 E Lancaster Ave, Villanova PA 19085, USA}
\email{matthias.fabry@villanova.edu}

\author[orcid=0000-0002-0004-0569]{Tilak Pawar}
\affiliation{Villanova University, Dept.~of Astrophysics and Planetary Science, 800 E Lancaster Ave, Villanova PA 19085, USA}
\email{tilaksingh.pawar@villanova.edu}

\author[orcid=0000-0002-1584-2281]{Behzad Tahmasebzadeh}
\affiliation{Villanova University, Dept.~of Astrophysics and Planetary Science, 800 E Lancaster Ave, Villanova PA 19085, USA}
\email{behzad.tahmasebzadeh@villanova.edu}

\author[orcid=0000-0001-5473-856X]{Kelly Hambleton}
\affiliation{Villanova University, Dept.~of Astrophysics and Planetary Science, 800 E Lancaster Ave, Villanova PA 19085, USA}
\email{kelly.hambleton@villanova.edu}

\author[orcid=0000-0001-6220-3266]{Berry Holl}
\affiliation{Department of Astronomy, University of Geneva, Chemin Pegasi 51, 1290 Versoix, Switzerland}
\affiliation{Department of Astronomy, University of Geneva, Ch. d'Ecogia 16, 1290 Versoix, Switzerland}
\email{berry.holl@unige.ch}

\author[orcid=0000-0002-1391-9097]{Gregor Traven}
\affiliation{University of Ljubljana, Faculty of Mathematics and Physics, Jadranska 19, SI-1000 Ljubljana, Slovenia}
\email{gregor.traven@fmf.uni-lj.si}

\author[orcid=0000-0003-1578-6993]{Nami Mowlavi}
\affiliation{Department of Astronomy, University of Geneva, Chemin Pegasi 51, 1290 Versoix, Switzerland}
\email{nami.mowlavi@unige.ch}


\begin{abstract}

Gaia Data Release 4 (DR4) provides epoch photometry for 3.1 million eclipsing binary (EB) candidates and epoch radial velocities for $\unsim\num{200000}$ of them. We model these systems homogeneously with \phoebaints, a set of neural networks trained on \phoebe light curves in the DR4 passbands, with emphasis on the 1+ million systems that are detached or semi-detached according to the morphology of their light curves. We find the best solutions by global optimization and sample their posteriors with MCMC, using the $G$, $\gbp$ and $\grp$ light curves and, where available, epoch radial velocities ($\unsim\num{23700}$ single-lined and $\unsim\num{2500}$ double-lined systems). We validate the solutions on synthetic light curves and radial velocities with Gaia-like noise; they typically recover the sum of the fractional radii to within \numrange{1}{3}\%, and the masses and radii of double-lined systems to within \numrange{3}{4}\%. The data and the solutions are available at \url{https://gaiaEBs.villanova.edu}, interactively and through an API. Early results demonstrate the potential of the catalog: eccentricity rises with orbital period, as expected from tidal circularization; at the same morphology, binaries above the Kraft break are eccentric more often than those below it; 388 systems show apsidal motion within the 5.5 years of Gaia photometry, at rates consistent with theory; and \num{1730} double-lined EBs yield masses and radii with typical uncertainties of $\unsim$3--6\%. On average, our solutions agree with the geometric and the physical EB solutions published in DR4, but the differences hint at their underestimated uncertainties, and their trends underscore the need for posterior sampling.

\end{abstract}


\section{Introduction} \label{sec:introduction}

Binary stars are ubiquitous. About half of stars with masses of $\unsim 1\,M_\odot$ are found in binary or multiple systems \citep{raghavan2010}, with their multiplicity rates increasing further with mass \citep{sana2012, sana2014, moe2017}, and their close binary fraction with decreasing metallicity \citep{moe2019, bate2019}. Binaries are thus a natural product of star formation and make up a large fraction of the visible Universe. Understanding binaries means understanding stellar formation and evolution \citep{stacy2010}, internal stellar structure by studying tidal interactions and/or tidally induced pulsations \citep{thompson2012}, accretion physics in semi-detached binaries \citep{bisikalo2010}, and lateral mass and energy flows in contact binaries \citep{fabry2025}, to name just a few. At the same time, there are many open questions, e.g., what mechanism (or combination of mechanisms) drives multiplicity rates \citep{duchene2013}, what causes the distribution of mass ratios \citep{wells2021}, how (close) binarity affects stellar evolution (for example, blue stragglers, yellow giants, magnetic interaction, \dots), how orbital tightening works \citep{leigh2022}, and how exoplanets that orbit binary stars form and evolve \citep{fitzmaurice2022}. Eclipsing binaries (EBs) promise the answers to these and similar questions; yet astronomers have studied EBs for over two centuries, ever since John Goodricke suggested in 1783 that eclipses are responsible for Algol's brightness variation. So why are the answers so elusive?

The principal reason for the remaining open questions is that traditional observation techniques (ground-based photometry, follow-up spectroscopy, long-baseline interferometry) are best suited to single objects and are time-consuming. Thus, it is difficult to draw inferences about entire populations of binaries. The first of the recent missions that pushed the EB field forward was \kepler \citep{kirk2016}, but the downside of \kepler is that its targets are faint (i.e., difficult to follow up) and limited to a single $\unsim$100-deg${}^2$ field (i.e., spatially biased), and telemetry did not allow a steady stream of full-frame images (FFIs), so the sample is incomplete. The situation improved with \tess \citep{ricker2015}: \tess observes the bright end of the stellar population, targets are sourced across the sky, and we have 200-second FFIs. These benefits come at the expense of large (21 arcsec) pixels, adversely affecting photometry in crowded fields, but \tess still serves as a proverbial gold mine for EBs off the Galactic plane.

Gaia \citep{gaia2016} is a cornerstone ESA mission that couples astrometric, photometric and spectroscopic observations of the entire sky. It conducted its science operations from 2014 July through 2025 January. The mission yielded positions and photometry for $\unsim$2.8 billion stars, parallaxes and proper motions for $\unsim$1.85 billion of them, low-resolution spectroscopy for $\unsim$1.8 billion stars, and high-resolution spectroscopy for $\unsim$300 million stars \citep{gaia2026}.

Gaia observations follow a strict scanning law described by a 6-hour spin and a 63-day precession period \citep{gaia2016}. Astrometric observations are first: each star crosses the astrometric focal plane that consists of 9 CCD strips, with the total scanning time of $\unsim$40 seconds. Photometric observations in BP and RP are next: the BP and RP prisms are immediately downstream from the astrometric CCDs, so the photometric field-of-view crossing trails by mere seconds. Finally, the focal plane of the Radial Velocity Spectrometer (RVS) consists of 3 CCD strips, so it ``catches'' comparatively fewer sources, again with a delay of mere seconds. Because of the high resolving power ($R \equiv \lambda/\Delta\lambda \approx \num{11500}$), RVS targets are also magnitude-limited to $G_{\rm RVS} \sim 16$ \citep{gaia2026}. In summary, astrometric, photometric, and spectroscopic Gaia data are near-simultaneous.

Gaia Data Release 3 (DR3; \citealt{gaia2023}) was already remarkable: it provided us with source classification and probabilities for 1.6 billion objects \citep{creevey2023} and variable star analysis for 1.8 billion sources \citep{eyer2023}, gave us chemical cartography of the Milky Way \citep{recioblanco2023}, surveyed over 150 thousand solar system objects \citep{tanga2023}, and cataloged hundreds of microlensing events all over the sky \citep{wyrzykowski2023}. In terms of binary and multiple stellar systems, DR3 proved equally groundbreaking: Gaia characterized over 800 thousand objects as binary/multiple \citep{arenou2023}, determined astrometric solutions for over 500 thousand objects \citep{halbwachs2023}, and produced a catalog of over 2 million eclipsing binary candidates \citep{mowlavi2023}.

\begin{figure}
    \centering
    \includegraphics[width=\linewidth]{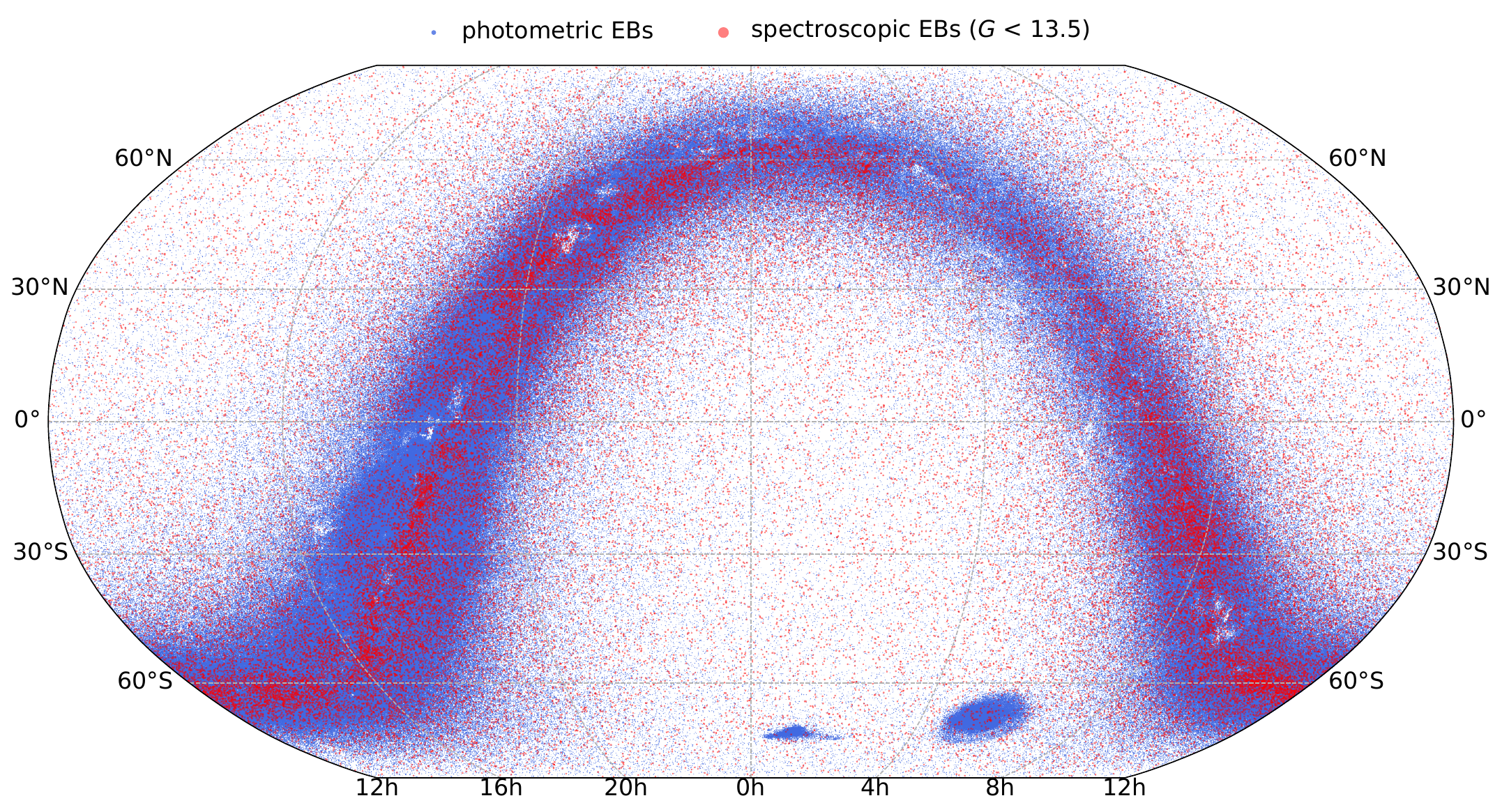}
    \caption{An equatorial map of the $\unsim$3.1 million EB candidates of our sample. Photometric candidates are depicted in blue, while those with radial velocity data and $G < 13.5$ are depicted in red.}
    \label{fig:ebmap}
\end{figure}

Gaia Data Release 4 (DR4) proved to be transformative. It covers 66 months of observations, from 2014 July through 2020 January. DR4 released all 2.8 billion processed sources \citep{gaia2026} and, for the first time, their \emph{epoch astrometry, photometry and spectroscopy}; earlier releases had light curves and radial velocities only for selected sources. It gave us complete astrometric solutions for $\unsim$1.85 billion stars. DR4 also flagged non-single stars \citep{2026gdr4.reptE..11A} and eclipsing binary candidates \citep{DR4-DPACP-264} among all variables. Doubling the baseline increased the number of EB candidates with published ephemerides by $\sim$10\%, to 2.4 million \citep{DR4-DPACP-264}. Of these, $\unsim$1.6 million were already in the DR3 catalog and $\unsim$0.8 million are new, while $\unsim$0.6 million DR3 candidates are no longer included. The variability classification \citep{DR4-DPACP-258} adds another $\unsim$1.2 million EB candidates, of which only $\unsim\num{710000}$ have confirmed EB characteristics. Our sample thus consists of $\unsim$3.1 million candidates; $\unsim\num{200000}$ of them have radial velocity (RV) observations, and $\unsim\num{104000}$ have at least seven valid measurements, enough for an orbital fit. Fig.~\ref{fig:ebmap} depicts the candidates and highlights the $\unsim\num{72000}$ systems with RV observations that are brighter than $G = 13.5$. These contemporaneous, multi-modal observations allow us, for the first time, to model 1+ million detached and semi-detached EBs \emph{homogeneously} and \emph{impersonally}.

\section{Data Provenance and Conditioning}

In this section we describe the data that we use for our analysis and how we condition them.

\subsection{Eclipsing Binary Candidates} \label{sec:candidates}

We combine two sets of EB candidates from the Gaia DR4 archive. The first is the catalog of \citet{DR4-DPACP-264}, published as the archive table \texttt{vari\_eclipsing\_binary}, with ephemerides and geometric models for \num{2392500} EBs; we refer to it as the CU7 catalog. The second set consists of the sources that Gaia's variability classification \citep{DR4-DPACP-258} assigns to the class of eclipsing binaries (\texttt{ECL} in the archive table \texttt{vari\_classifier\_result}), but that are not in the CU7 catalog. The archive provides no ephemerides for these \num{1233129} sources. We therefore determine them ourselves (Sec.~\ref{sec:ephemerides}) and keep the $\unsim\num{710000}$ sources that have a reliable period or that OGLE (\citealt{udalski2015}; \citealt{glowacki2024}; \citealt{ogle2026}) or the RVs confirm; we refer to them as the classifier candidates. In total, our sample holds $\unsim$3.1 million EB candidates.

\subsection{Photometric Data Conditioning} \label{sec:photcond}

For this work we use the Gaia DR4 archival data and condition them according to the Coordination Unit 7 (CU7 -- variability analysis) prescription (\citealt{DR4-DPACP-264}; \citealt[][Section~15.2.3.2]{2026gdr4.reptE..15A}), which we outline here for completeness.

\begin{description}
    \item[Sources of data] \verb|epoch_photometry| and \verb|vari_epoch_flags| from the main Gaia DR4 archive, and ESA's additional flux errors \citep{gaiadr4afe}.

    \item[Basic cleaning] we drop points with missing, zero, or negative flux, and $G$ transits with fewer than 5 CCDs; in each band, we drop transits that are less than 105 minutes apart (Gaia cannot observe the same star twice that quickly, so at least one of the transits is anomalous; \citealt{gaia2016}); and we drop all $\gbp$ and $\grp$ points that have numerical saturation or hot column flags set \citep[][Section~25.12.1]{gaiadr4doc25}.

    \item[Passband comparison] for every transit and passband we compute a star's brightness deviation $d = (\mathrm{med}-\mathrm{mag})/\mathrm{IQR}$, where $\mathrm{med}$ is the median magnitude, $\mathrm{mag}$ is the observed magnitude in a given passband, and $\mathrm{IQR}$ is the interquartile range (width of the middle half of the data). True brightness deviations need to correlate across passbands, so potential outliers ($|d| > 3$) are kept only if all passbands show the same deviation, or when only $G$ passband data are deemed useful.

    \item[Outlier error pruning] within each passband, drop all data points whose magnitude errors exceed the median error by more than 20\,IQR in $G$ or 10\,IQR in $\gbp$ and $\grp$.

    \item[Apply survey limits] drop $G$ data acquired during known observation blackouts; drop data fainter than $G = 24.5$, $\gbp = 24$, $\grp = 23.5$; drop data whose errors are outside the 0.03--99.9$^\mathrm{th}$ percentile range for their magnitude in $G$, 0.01--99.95 in $\gbp$, and 0.01--99.9 in $\grp$.

    \item[Remove $\gbp$ and $\grp$ outliers] from the brightest point down, drop data more than 1\,IQR brighter than the median; stop at the first point whose previous or next transit is within 2 days and at least as bright. Consecutive transits are typically only hours apart, so this protects brightenings that last longer than a single transit. Because only bright points are pruned, eclipses always survive.

    \item[Remove $G$ outliers] drop the brightest point if it is more than twice as far from the median as the second brightest.

    \item[Adjust per-point uncertainties] the magnitudes are calculated as $\mathrm{mag} = \mathrm{ZP} - 2.5 \log_{10} f$, where $\mathrm{ZP}$ are the published zero-points for the specific passband \citep[][Section~5.4.2.2]{gaiadr4doc5}; uncertainties are calculated as $\mathrm{mag\_err} = 1.0857 (\mathrm{flux\_error}^2 + \mathrm{AFE}^2)^{1/2} / f$, where $\mathrm{AFE}$ is ESA's ``extra error,'' introduced by \citet{evans2023} and available on ESA's website, with DR4 values from \citet{gaiadr4afe} and \citet{evans2026}.

    \item[Leave out flux jumps] we do not model $\unsim\num{2100}$ EB candidates whose $G$ fluxes jump between two levels as a neighboring star falls inside or outside of the $G$ window; this step is not part of the CU7 prescription.
\end{description}

This highly technical process conditions the data by removing outliers and bad data points, adjusts the uncertainties and calibrates flux measurements in all Gaia passbands. CU7 also averages the CCD fluxes of each $G$ transit anew after rejecting outliers. This step needs the CCD data, which can be downloaded in bulk only for stars brighter than $G = 16$, and it changes only $\unsim$6\% of the $G$ points, typically by \qty{0.02}{\mag}. For detailed information please refer to \citet{DR4-DPACP-264} and \citet[][Section~15.2.3.2]{2026gdr4.reptE..15A}.

\subsection{Radial Velocity Data Conditioning} \label{sec:rvcond}

For systems with spectroscopic data we use the epoch radial velocities from the Gaia DR4 archive. CU6 (RVS processing) derived these velocities from the RVS spectra and validated them \citep{sartoretti2026, blommeGaiaDataRelease2026}. Here we summarize the steps that pertain to single-lined (SB1) and double-lined (SB2) systems; the cuts that we additionally apply ourselves are given in Sec.~\ref{sec:rvs}.

\begin{description}
    \item[Sources of data] \verb|rvs_epoch_parameters_single| lists the transits whose spectra show one set of lines, and \verb|rvs_epoch_parameters_double| lists those that show two. Velocities and observing times are barycentric \citep[][Section~25.18]{gaiadr4doc25}. Epoch velocities are available for stars down to $G_{\rm RVS} = 14$, and double-lined ones down to $G_{\rm RVS} = 12$ \citep{sartoretti2026, blommeGaiaDataRelease2026}.

    \item[Single-lined velocities] each velocity is measured by comparing the observed spectrum with a template. For $G_{\rm RVS} \leq 11$, it is the median of three methods (cross-correlation in direct space and in Fourier space, and $\chi^2$ minimization); for fainter stars, only the cross-correlation in Fourier space is used \citep{sartoretti2026}. The formal uncertainties underestimate the scatter between transits, so the archive provides uncertainties that were corrected as a function of magnitude \citep{blommeGaiaDataRelease2026}.

    \item[Double-lined velocities] each spectrum is also compared with a combination of two templates. If that combination fits significantly better, the two resulting velocities are published in place of the single one. A star is considered a candidate SB2 if at least 10 of its transits are double-lined \citep[][details in \citealt{damerdji2026b}]{blommeGaiaDataRelease2026}. The uncertainties of these velocities were not corrected \citep{blommeGaiaDataRelease2026} and can be underestimated \citep[][Section~11.6.7]{2026gdr4.reptE..11A}.

    \item[Validity flags] CU6 flagged nearly half of the epoch velocities as invalid, for example because of high stellar temperature, emission lines, contamination by a neighboring star, a poorly matching template, or a high probability of being an outlier \citep{blommeGaiaDataRelease2026}. Outliers are identified from the velocities themselves and from the shape of the cross-correlation function \citep{lobel2026}. We use only the velocities flagged as valid; for SB2s, both velocities of a transit need to be valid.

    \item[SB2 component assignment] the primary and the secondary are identified independently in each transit, so their labels can switch from one transit to the next. The archive provides consistent labels only for SB2s that are confirmed by an orbital solution \citep[][Section~25.18.1]{gaiadr4doc25}, which is the case for about a third of the $\unsim\num{4300}$ EBs with double-lined velocities. For the others, and for those whose orbital solution has a wrong period, we assign the components from our own orbital fits where possible, and inspect the results by eye.
\end{description}

The orbital solutions in the Gaia archive are based on an earlier version of these velocities, which the Gaia pipeline cleaned further \citep[][Sections~11.5 and 11.6]{2026gdr4.reptE..11A}. The RV uncertainties are increased by the astrometric excess noise. For SB1s, transits flagged as outliers in velocity, $G_{\rm RVS}$, line broadening, or height of the cross-correlation peak are dropped, and at least 12 velocities are required \citep{damerdji2026a}. For SB2s, velocity pairs that deviate from the linear relation between the two components are dropped, and at least 10 double-lined velocities are required. Our cuts require fewer velocities (see Sec.~\ref{sec:rvs}), so our sample also includes systems that have no orbital solution in the archive.

\subsection{Distances} \label{sec:distances}

Distances are based on DR4 parallaxes corrected for the parallax bias, $\varpi_\mathrm{c} = \varpi - \varpi_\mathrm{bias}$, where $\varpi_\mathrm{bias}$ is the \texttt{tentative\_parallax\_bias} given in the DR4 catalog. It is a function of magnitude, color, and sky position, derived by \citet{lindegren2026} from quasars, clusters, and the Magellanic Clouds. For EB sources without a bias value we use the median of the EB sources that have one, $-0.047$\,mas.

Orbital motion in binaries can increase the astrometric residuals, so the formal parallax uncertainties are often too small. For sources with Renormalized Unit Weight Error (RUWE) $>1$, we inflate the parallax uncertainty by a factor $f$ following \citet{elbadry2025}:
\begin{equation}
    f = 1 + \left(f_\mathrm{max} - 1\right) \left[ 1 - e^{-2.77\,(\mathrm{RUWE} - 1)} \right], \qquad
    f_\mathrm{max} = 3.73 \left( \frac{\varpi}{10\,\mathrm{mas}} \right)^{0.065} \left( \frac{\sigma_\eta(G)}{0.1\,\mathrm{mas}} \right)^{-0.056},
\end{equation}
where $f_\mathrm{max}$ is the maximum inflation factor: $f$ rises from 1 at $\mathrm{RUWE} = 1$ and approaches $f_\mathrm{max}$ for $\mathrm{RUWE} \gtrsim 2$. Here $\sigma_\eta(G)$ is the per-CCD along-scan astrometric uncertainty at magnitude $G$ \citep{elbadry2025}.

If $\varpi_\mathrm{c}$ exceeds 10 times its uncertainty $\sigma_\varpi$ (including the factor $f$), we take $r = 1/\varpi_\mathrm{c}$. Otherwise we compute a geometric distance posterior from the DR4 $\varpi_\mathrm{c}$ and $\sigma_\varpi$, using the Galactic prior of \citet{bailerjones2021},
\begin{equation}
    P(r) \propto r^{\beta} \exp\left[ -\left( r/L \right)^{\alpha} \right],
\end{equation}
where $\alpha$, $\beta$, and $L$ are given for each HEALPix level-5 pixel. We take the median of this posterior as the distance, and the $16^\mathrm{th}$ and $84^\mathrm{th}$ percentiles as its uncertainty. For sources without a parallax, we use the distances from the General Stellar Parameterizer from Photometry \citep[GSP-Phot;][]{andrae2023}. In total, 84.6\% of the dereddened sources (Sec.~\ref{sec:lc_dereddening}) have geometric distances, 14.9\% inverse parallaxes, and 0.5\% GSP-Phot distances. The two parallax-based distances agree to within 3\% at $\varpi_\mathrm{c}/\sigma_\varpi = 10$, where we switch between them, and for sources with $\varpi_\mathrm{c}/\sigma_\varpi > 20$ they agree with the DR3 distances of \citet{bailerjones2021} to 0.2\%.

\subsection{Gaia DR4 Passbands} \label{sec:passbands}

\begin{figure}[t!]
    \centering
    \includegraphics[width=0.7\linewidth]{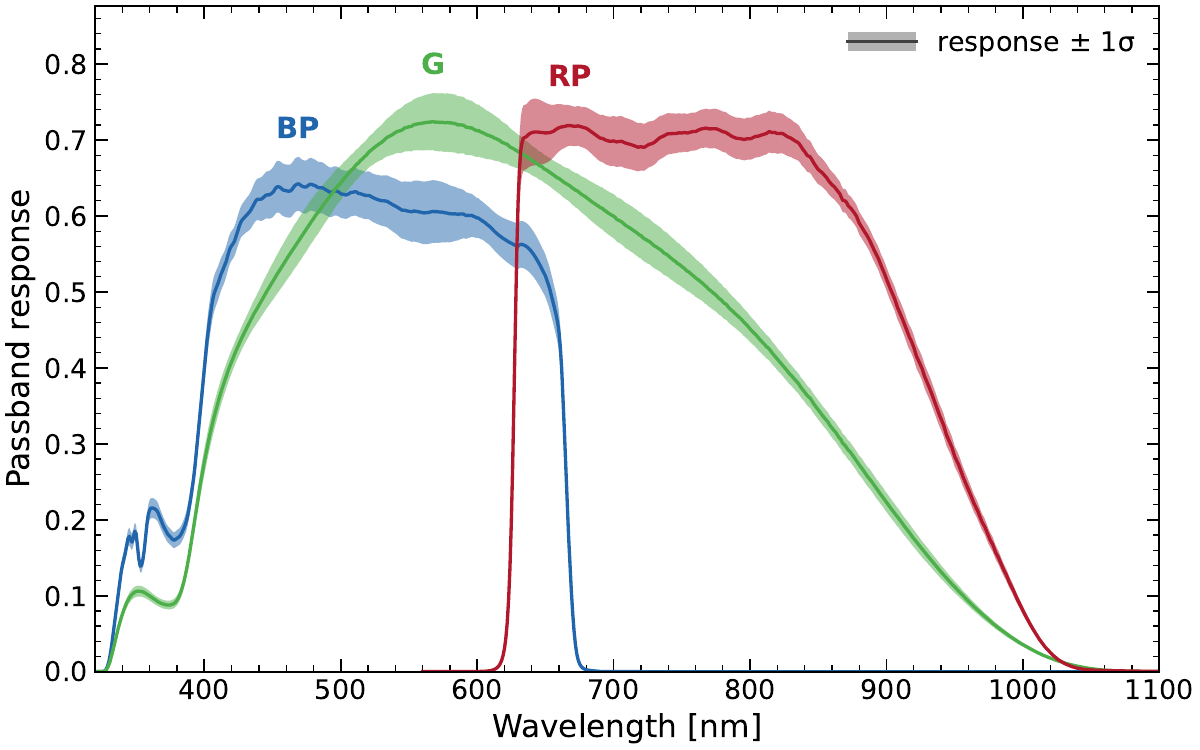} \\
    \caption{Gaia DR4 passband transmissions as a function of wavelength. The shaded bands show the $1\sigma$ uncertainties.}
    \label{fig:passbands}
\end{figure}

Gaia photometric passbands (transmission curves for the entire assembly: filters, prisms, optical path, quantum efficiency and any data processing features) are calibrated for each data release separately. The internal average instrument response is generated for each data cycle; this response is then calibrated to external standards. The BP and RP transmission curves are inferred by comparing synthetic and observed spectral energy distributions (SEDs) of stars across the Hertzsprung--Russell diagram. Starting from pre-flight filter responses, multiplicative perturbations are parameterized by a Legendre series and the coefficients are determined by global optimization over a curated sample of single stars with high parallax precision. Fig.~\ref{fig:passbands} shows the transmission functions of all three photometric passbands, along with their per-wavelength uncertainties \citep{gaia_pb_2026}.

The impact of passbands can be significant; we therefore compare the SED throughput of the DR4 passbands with that of the previous versions. Gaia magnitudes in passband $X \in \{ G, \mathrm{BP}, \mathrm{RP} \}$ are related to photo-electron count rates $N_e$ as:
\begin{equation}
    m_X = - \frac 52 \log_{10} N_{e,X} + \mathrm{ZP}_X,
\end{equation}
where $\mathrm{ZP}_X$ is the photometric zero-point of passband $X$, i.e., the magnitude that corresponds to $N_{e,X} = 1 \,\mathrm e^-/\unit{\second}$, as provided by Gaia, and $N_{e,X}$ is the photo-electron count rate:
\begin{equation} \label{eq:photoelectron_counts}
    N_{e,X} = \frac A{hc} \int \lambda S(\lambda) \mathcal P_X(\lambda) d\lambda \equiv \frac{A}{hc}f_X.
\end{equation}
Here, $A$ is the geometric collecting area of the telescope, $S(\lambda)$ is the spectral flux density in $\unit{\watt\per\square\meter\per\meter}$, and $\mathcal P_X(\lambda)$ is the passband transmission function. In the color indices, the factor $A/hc$ cancels out and we are left with:
\begin{equation}
    G - \gbp = -\frac 52 \log_{10} \frac{f_G}{f_\mathrm{BP}} + \mathrm{ZP}_G - \mathrm{ZP}_\mathrm{BP} \quad \textrm{and} \quad \grp - G = -\frac 52 \log_{10} \frac{f_\mathrm{RP}}{f_G} + \mathrm{ZP}_\mathrm{RP} - \mathrm{ZP}_G.
\end{equation}
Thus, for a given set of passbands, colors depend only on atmospheric and extinction parameters ($\teff$, $\logg$, $\abun$, $\ebv$). Passband transmissions then directly affect colors and, in turn, the inferred atmospheric and extinction parameters.

\begin{figure}[t!]
    \centering
    \includegraphics[width=\linewidth]{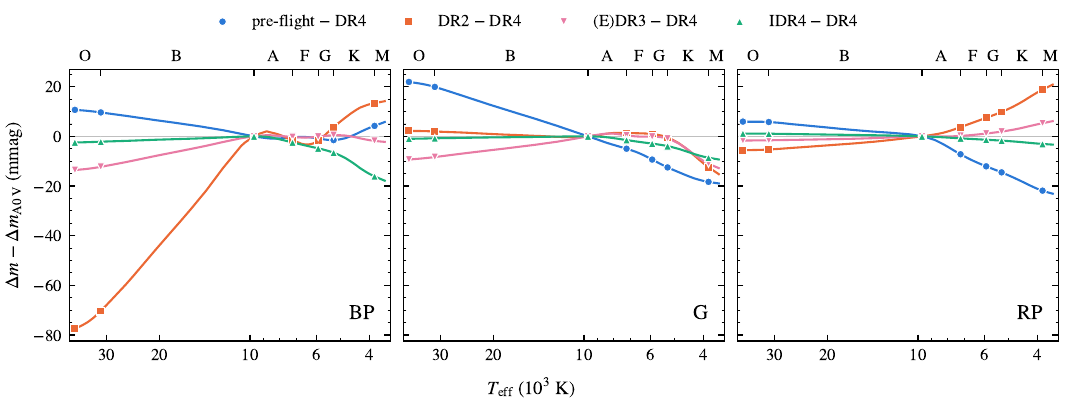} \\
    \caption{Impact of passband transmission functions on per-band magnitude offsets relative to an A0\,V star. The largest offsets are those of Gaia DR2 in $\gbp$ (almost $\qty{80}{\mmag}$ for OB stars); Gaia (E)DR3 deviates mainly for the OB stars and M dwarfs (up to $\qty{15}{\mmag}$) and is otherwise within $\unsim\qty{5}{\mmag}$.}
    \label{fig:pb_effect}
\end{figure}

To quantify the effect, we created a grid in the ($\teff$, $\logg$)-space across the main sequence \citep{pecaut2013} using \citet{castelli2004} model atmospheres. We then integrated passband-weighted spectral flux densities into photo-electron count rates (Eq.~\ref{eq:photoelectron_counts}) and compared the values for the pre-flight \citep{jordi2010}, DR2 \citep{evans2018}, (E)DR3 \citep{riello2021} and intermediate DR4 (IDR4; \citealt{montegriffo2026}) passbands with those for the final DR4 passbands \citep{evans2026}. Table~\ref{tab:passbands} lists the count rates and colors across spectral types for all passband versions; comparing DR4 with (E)DR3, for example, we see that colors are roughly consistent for A--K dwarfs, but differ by $\unsim\qtyrange{4}{8}{\mmag}$ for OB stars and $\unsim\qtyrange{9}{16}{\mmag}$ for M dwarfs. This translates to a systematic bias of $\unsim\qty{10}{\kelvin}$ for A--G stars, up to $\unsim\qty{70}{\kelvin}$ for K and M dwarfs, and $\qtyrange{2}{3}{\kilo\kelvin}$ for OB stars, where color indices barely constrain $\teff$ at all. Fig.~\ref{fig:pb_effect} depicts the temperature dependence of the passband-induced magnitude offsets, $\Delta m = -2.5 \log_{10}(N_e/N_e^\mathrm{DR4})$, relative to an A0\,V star, along the main sequence. Markers show the spectral types in Table~\ref{tab:passbands}. The choice of passband is thus important and using old passbands (especially DR2) would induce a systematic bias in model solutions.

\begin{deluxetable*}{lrrrrrrr}
\tablecolumns{8}
\tabletypesize{\scriptsize}
\tablecaption{Photo-electron count rates and Vega-normalized colors of main-sequence stars in the Gaia passbands.
\label{tab:passbands}}
\tablehead{
\multicolumn{1}{c}{\vrule height 10pt width 0ptSpT} & \multicolumn{1}{c}{\vrule height 10pt width 0ptO6.5\,V} & \multicolumn{1}{c}{\vrule height 10pt width 0ptB0\,V} & \multicolumn{1}{c}{\vrule height 10pt width 0ptA0\,V} & \multicolumn{1}{c}{\vrule height 10pt width 0ptF0\,V} & \multicolumn{1}{c}{\vrule height 10pt width 0ptG0\,V} & \multicolumn{1}{c}{\vrule height 10pt width 0ptK0\,V} & \multicolumn{1}{c}{\vrule height 10pt width 0ptM0\,V} \\
\multicolumn{1}{c}{$T_\mathrm{eff}$ (K)} & \multicolumn{1}{c}{38300} & \multicolumn{1}{c}{31400} & \multicolumn{1}{c}{9700} & \multicolumn{1}{c}{7220} & \multicolumn{1}{c}{5930} & \multicolumn{1}{c}{5270} & \multicolumn{1}{c}{3850} \\
\multicolumn{1}{c}{\vrule depth 5pt width 0pt$\log g$} & \multicolumn{1}{c}{\vrule depth 5pt width 0pt3.95} & \multicolumn{1}{c}{\vrule depth 5pt width 0pt3.98} & \multicolumn{1}{c}{\vrule depth 5pt width 0pt4.09} & \multicolumn{1}{c}{\vrule depth 5pt width 0pt4.17} & \multicolumn{1}{c}{\vrule depth 5pt width 0pt4.38} & \multicolumn{1}{c}{\vrule depth 5pt width 0pt4.56} & \multicolumn{1}{c}{\vrule depth 5pt width 0pt4.66}
}
\startdata
\cutinhead{$\log_{10} N_{e,\mathrm{BP}}$ at $\qty{10}{\parsec}$ in $\mathrm{e}^-/\unit{\second}$:}
pre-flight & 12.3849 & 11.9576 & 9.9177 & 9.2514 & 8.4610 & 7.9286 & 6.8002 \\
DR2 & 12.2476 & 11.8171 & 9.7452 & 9.0793 & 8.2888 & 7.7540 & 6.6241 \\
(E)DR3 & 12.2241 & 11.7959 & 9.7472 & 9.0809 & 8.2902 & 7.7574 & 6.6322 \\
IDR4 & 12.2077 & 11.7798 & 9.7353 & 9.0698 & 8.2801 & 7.7482 & 6.6259 \\
DR4 & 12.2090 & 11.7813 & 9.7376 & 9.0711 & 8.2805 & 7.7479 & 6.6218 \\
\cutinhead{$\log_{10} N_{e,G}$ at $\qty{10}{\parsec}$ in $\mathrm{e}^-/\unit{\second}$:}
pre-flight & 12.4007 & 11.9778 & 10.0032 & 9.3980 & 8.6677 & 8.1787 & 7.2155 \\
DR2 & 12.2852 & 11.8617 & 9.8799 & 9.2721 & 8.5402 & 8.0505 & 7.0897 \\
(E)DR3 & 12.2929 & 11.8688 & 9.8829 & 9.2755 & 8.5437 & 8.0537 & 7.0922 \\
IDR4 & 12.2572 & 11.8335 & 9.8506 & 9.2440 & 8.5125 & 8.0226 & 7.0590 \\
DR4 & 12.2583 & 11.8346 & 9.8520 & 9.2448 & 8.5128 & 8.0225 & 7.0570 \\
\cutinhead{$\log_{10} N_{e,\mathrm{RP}}$ at $\qty{10}{\parsec}$ in $\mathrm{e}^-/\unit{\second}$:}
pre-flight & 11.8770 & 11.4605 & 9.5991 & 9.1019 & 8.4512 & 8.0073 & 7.1757 \\
DR2 & 11.7867 & 11.3701 & 9.5043 & 9.0027 & 8.3485 & 7.9027 & 7.0646 \\
(E)DR3 & 11.7796 & 11.3630 & 9.4987 & 8.9985 & 8.3455 & 7.9003 & 7.0644 \\
IDR4 & 11.7869 & 11.3703 & 9.5071 & 9.0073 & 8.3549 & 7.9102 & 7.0762 \\
DR4 & 11.7874 & 11.3708 & 9.5072 & 9.0071 & 8.3544 & 7.9095 & 7.0750 \\
\cutinhead{$G - \gbp$}
pre-flight & 0.1791 & 0.1679 & 0.0048 & $-$0.1479 & $-$0.2982 & $-$0.4065 & $-$0.8195 \\
DR2 & 0.2487 & 0.2313 & 0.0061 & $-$0.1391 & $-$0.2858 & $-$0.3984 & $-$0.8215 \\
(E)DR3 & 0.1720 & 0.1615 & 0.0048 & $-$0.1427 & $-$0.2898 & $-$0.3969 & $-$0.8062 \\
IDR4 & 0.1691 & 0.1588 & 0.0047 & $-$0.1425 & $-$0.2880 & $-$0.3931 & $-$0.7897 \\
DR4 & 0.1676 & 0.1575 & 0.0046 & $-$0.1435 & $-$0.2899 & $-$0.3957 & $-$0.7972 \\
\cutinhead{$\grp - G$}
pre-flight & 0.3095 & 0.2937 & 0.0104 & $-$0.2595 & $-$0.4584 & $-$0.5712 & $-$0.9003 \\
DR2 & 0.3173 & 0.3001 & 0.0100 & $-$0.2554 & $-$0.4496 & $-$0.5595 & $-$0.8660 \\
(E)DR3 & 0.3331 & 0.3145 & 0.0104 & $-$0.2576 & $-$0.4545 & $-$0.5666 & $-$0.8806 \\
IDR4 & 0.3277 & 0.3097 & 0.0105 & $-$0.2566 & $-$0.4541 & $-$0.5670 & $-$0.8912 \\
DR4 & 0.3256 & 0.3078 & 0.0105 & $-$0.2573 & $-$0.4556 & $-$0.5692 & $-$0.8967
\enddata
\tablecomments{Pre-flight passbands are peak-normalized, so their rates are not on an absolute scale. $G - \gbp$ and $\grp - G$ color indices are computed from the same rates minus those of a \citeauthor{castelli2004} Vega model ($\teff = \qty{9550}{\kelvin}$, $\log g = 3.95$, $[\mathrm{M/H}] = -0.5$), so that differences between passband versions reflect passband shape alone.}
\end{deluxetable*}

We can similarly explore the floor in $\teff$ accuracy based on per-wavelength uncertainties of the transmission functions depicted in Fig.~\ref{fig:passbands}. Gaia DR4 provides $\sigma(\lambda)$ but not how the uncertainties at different wavelengths are correlated, which is important here: as Gaia magnitudes are tied to Vega, an error that only rescales a passband is absorbed by its zero-point, while an error that shifts its effective wavelength changes the colors. We treat the three passbands as independent, propagate $\sigma(\lambda)$ to the colors to first order, and consider two cases: errors fully correlated across each passband, and errors correlated over a Gaussian length $\ell$, where we adopt the $\ell$ between 5 and \qty{500}{\nano\meter} that affects the colors most. Short lengths average out across the passband and long ones mostly rescale it, so the largest effect comes from intermediate lengths. For FGK dwarfs the two cases give $\qty{16}{\kelvin}$ and $\qty{43}{K}$, respectively.

\section{Tools and Methodology}

\subsection{The \phoebe Model} \label{sec:phoebe}

\phoebe (PHysics Of Eclipsing BinariEs; \citealt{prsa2018}) is an open-source Python package for modeling single stars, eclipsing and ellipsoidal binaries, and contact systems. It is a complete rewrite of the original \textsc{phoebe} \citep{prsa2005}, which was built around the Wilson--Devinney (WD) code \citep{wilson1971}, and it was designed to match the precision of space-borne photometry. Each star is discretized into a triangulated surface mesh whose shape follows the Roche potential (for detached, semi-detached and contact configurations), the potential of a rotating single star, or a sphere. Every mesh element carries its own local properties: surface gravity, effective temperature (including gravity brightening and heating by mutual irradiation), radial velocity, and passband intensities as functions of the emergent angle. The intensities are interpolated from precomputed tables for blackbody radiation and for several model-atmosphere grids (cf.~Sec.~\ref{sec:phoenix}). Limb darkening is taken from the same tables or prescribed by the user. Observables are obtained by integrating over the visible elements at each epoch, with eclipses resolved element by element. The available observables are light curves, radial-velocity curves (flux-weighted, which captures the Rossiter--McLaughlin effect, or dynamical), spectral line profiles, orbits and the meshes themselves. Successive releases added spin--orbit misalignment and improved treatment of reflection \citep{horvat2018}, interstellar extinction \citep{jones2020}, a complete framework for probabilistic inference in parameter optimization and posterior sampling \citep{conroy2020}, and light-travel-time corrections, spots, and atmospheres for hot compact stars \citep{jones2026}. \phoebe is open-source, released under the General Public License and available from \url{https://phoebe-project.org}.

\phoebents's general framework for the inverse problem includes estimators that provide starting values from periodograms, from the geometry of light and radial-velocity curves, or from the neural-network-based \textsc{ebai} \citep{prsa2008}. Optimizers (Nelder--Mead, Powell, conjugate gradients, differential evolution and differential
corrections) refine the solution, and samplers (\texttt{emcee}, \citealt{emcee2019}; \texttt{dynesty}, \citealt{speagle2020}) map the posterior distributions of the parameters. Correlated noise can be modeled with Gaussian processes (\texttt{celerite2}, \citealt{foremanmackey2017}; \texttt{sklearn}, \citealt{pedregosa2011}). The same system can also be computed with alternative backends (the legacy \textsc{phoebe}/WD code; \texttt{ellc}, \citealt{maxted2016}; and \textsc{jktebop}, \citealt{southworth2004}) for cross-checks. In this work we use \textsc{phoebe}~2.6, which adds the \phoenix v3 atmosphere tables (Sec.~\ref{sec:phoenix}) and the Gaia DR4 passbands (Sec.~\ref{sec:passbands}). The fidelity of this forward model comes at a computational cost that is prohibitive for millions of systems, which motivates the emulator described in the following section.

\subsection{\phoebaints: \phoebe via AI} \label{sec:phoebai}

The Gaia DR4 time-series data are voluminous. \phoebe features hundreds of tweakable parameters that describe stellar and orbital properties. Its task is to synthesize EB observables with high accuracy and high fidelity across the entire parameter space. That takes time. Depending on the system complexity and the number of theoretical data points, it can take anywhere from tens of seconds to minutes or even longer \citep{prsa2018}. This should come as no surprise: EB models are numerical and they need to do a lot. Stars need to be discretized into surface elements and each element has its own local temperature, surface gravity, angle toward the observer, reflection, etc. The model then needs to account for dynamical motion, eclipses, variations due to tidal and rotational deformation, spots, pulsations, etc. Resorting to simplifications is not safe: simplifications lead to bias and, in turn, to incorrectly inferred parameters.

Yet this does not even begin to account for the time cost of the inverse problem: fitting parameters to observations \citep{conroy2020}. Given the complex and degenerate topology of the parameter space, simple optimizers lead to \emph{a} solution but not necessarily to \emph{the} solution. For that, we need samplers. A typical choice is a Markov Chain Monte Carlo (MCMC) sampler, yielding the posterior distributions of the parameters. An MCMC run requires millions of forward-model runs, which -- even on computer clusters -- ultimately limits how many systems we can model.

\begin{figure}[t!]
    \centering
    \includegraphics[width=0.9\linewidth]{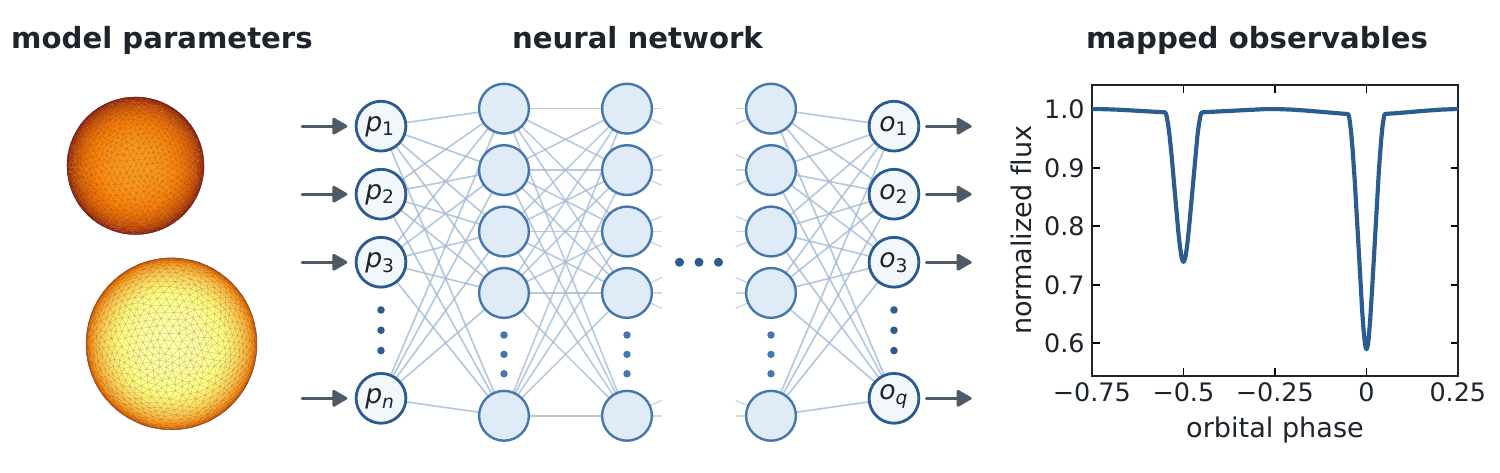}
    \caption{A schematic representation of the \phoebai network. The input layer takes the \phoebe parameters of a detached binary (left); the signal is then propagated through the network to the output layer with the emulated light curve (right).}
    \label{fig:phoebai}
\end{figure}

To combat that bottleneck, we developed and trained a neural network to emulate an eclipsing binary model \citep{wrona2025}. Fig.~\ref{fig:phoebai} depicts a schematic representation of the neural network emulator, which we call \phoebaints: \phoebe with AI. This emulator reproduces \phoebe outputs with great fidelity, but at a tiny fraction of the execution time: on average, \phoebai brings a $\unsim10^5$-fold increase in speed compared to \phoebe \citep{prsa2025}.

The original \phoebai \citep{wrona2025} was a single network trained on light curves of binaries with a fixed F0-type primary star. It took six inputs ($e\sin\omega$, $e\cos\omega$, $\cos i$, $(R_1+R_2)/a$, $R_2/R_1$ and $T_2/T_1$), passed them through six hidden layers of 512 neurons, and returned the 501 fluxes directly. Modeling Gaia EBs required several improvements. We extended the training sets to light curves in the Gaia DR4 passbands and at several metallicities (Sec.~\ref{sec:training_data}), and we upgraded the architecture of the network. Every change to any component of the network was tested against the previous version and adopted only if it brought a significant improvement.

The most significant changes concern the parameterization, which defines the input layer of the network. We replaced some of the parameters with ones that relate more directly to the shape of the light curve. The temperature ratio is replaced by the logarithm of the ratio of the passband surface brightnesses, $\log(S_2/S_1)$, which sets the relative depths of the eclipses and is computed from the atmosphere tables of the network's passband and metallicity (Sec.~\ref{sec:phoenix}). The inclination is replaced by the impact parameter $b = \cos i/r_\mathrm{sum}$, with $r_\mathrm{sum} = (R_1+R_2)/a$, and the radius ratio now enters as its logarithm (Table~\ref{tab:phoebai_networks}). The mass ratio is added: it has little effect on the light curves of well-detached systems, but in close binaries it shapes the ellipsoidal variation caused by tidal deformation. The primary is no longer a fixed star and its effective temperature and surface gravity are also inputs: limb and gravity darkening depend on both, and both matter in particular when irradiation (reflection) is significant.

We also introduced changes to the output layer. Instead of 501 independent fluxes, the networks now predict the coefficients of 128 principal components of the training light curves, and a fixed linear layer rebuilds the 501 fluxes from them. Each training light curve is divided by its own mean, and so is the network output, so the network predicts only the relative shape of the light curve; the baseline level is fit separately (Sec.~\ref{sec:phoebai_runs}). These changes improved the accuracy of the networks without sacrificing execution runtime.

Because tides circularize the orbits of close binaries \citep{zahn1977}, a large fraction of EBs have negligible eccentricities; for these systems the dimensionality of the parameter space decreases by two, $e$ and $\omega$. Consequently, we trained separate neural networks on circular and on eccentric systems. Eccentric light curves are more difficult to emulate, because both eclipses are displaced in phase and change their widths; dedicated networks keep the circular systems at a higher accuracy. The eccentric networks add $e\sin\omega$ and $e\cos\omega$ and use the impact parameter at farther conjunction, $b_\mathrm{far}$ (Table~\ref{tab:training_setup}). They work in a ``canonical'' phase frame: each training light curve is resampled with a smooth phase warp that moves the secondary eclipse to phase $-0.5$, keeps the shape of both eclipses, and magnifies narrow eclipses. The warp follows from $e$, $\omega$, $i$ and $r_\mathrm{sum}$, so the network output is mapped back to the ``physical'' phases analytically.

\begin{table*}[t!]
    \centering
    \footnotesize
    \setlength{\tabcolsep}{5pt}
    \caption{The \phoebai networks. Errors are measured on the validation light curves, in units of the mean flux; ranges are over the three passbands and five metallicities. \label{tab:phoebai_networks}}
    \begin{tabular}{lll}
    \hline \hline
     & Circular & Eccentric \\
    \hline
    Inputs & \parbox[t]{0.30\textwidth}{$b$, $r_\mathrm{sum}$, $\log(R_2/R_1)$, $\log(S_2/S_1)$, $\log T_{\mathrm{eff},1}$, $\log g_1$, $q$\strut} & \parbox[t]{0.27\textwidth}{$e\sin\omega$, $e\cos\omega$, $b_\mathrm{far}$ instead of $b$, and the six others\strut} \\
    Loss & \parbox[t]{0.30\textwidth}{MSE $+\,2.0 \times$ curvature $+\,0.1 \times$ worst 5\%\strut} & \parbox[t]{0.27\textwidth}{MSE $+\,1.0 \times$ curvature\strut} \\
    Peak learning rate, $\abun = -0.5$ / other $\abun$ & \parbox[t]{0.30\textwidth}{$1.2 \times 10^{-3}$ / $3 \times 10^{-4}$\strut} & \parbox[t]{0.27\textwidth}{$1.5 \times 10^{-3}$ / $7.5 \times 10^{-4}$, \newline then $7.5 \times 10^{-4}$ for all\strut} \\
    Epochs, $\abun = -0.5$ / other $\abun$ & \parbox[t]{0.30\textwidth}{8000 / 2000\strut} & \parbox[t]{0.27\textwidth}{5000 / 1000, then 300 for all\strut} \\
    Training / validation curves per network & \parbox[t]{0.30\textwidth}{3.6--4.1\,M / 0.39--0.43\,M\strut} & \parbox[t]{0.27\textwidth}{4.5--5.6\,M / 0.49--0.59\,M\strut} \\
    Per-curve RMS error, median & \parbox[t]{0.30\textwidth}{$5.9$--$7.5 \times 10^{-5}$\strut} & \parbox[t]{0.27\textwidth}{$7.6$--$8.7 \times 10^{-5}$\strut} \\
    Largest error per curve, median & \parbox[t]{0.30\textwidth}{$2.1$--$2.8 \times 10^{-4}$\strut} & \parbox[t]{0.27\textwidth}{$4.3$--$5.0 \times 10^{-4}$\strut} \\
    Largest error per curve, 95th percentile & \parbox[t]{0.30\textwidth}{$0.74$--$1.06 \times 10^{-3}$\strut} & \parbox[t]{0.27\textwidth}{$1.6$--$1.8 \times 10^{-3}$\strut} \\
    \hline
    \end{tabular}
\end{table*}

All networks share the same architecture. The inputs are scaled by their median and interquartile range and pass through eight fully connected hidden layers of 768 neurons with the GELU activation \citep{hendrycks2016}; a linear layer gives the 128 coefficients, followed by the fixed reconstruction layer and the normalization. Each network is trained on the light curves of its passband and metallicity (Sec.~\ref{sec:training_data}), with 10\% of the systems, the same for all passbands and metallicities, held out for validation. The loss is the mean squared error (MSE) of the normalized fluxes plus a term that matches the curvature of the light curve (its second differences in phase), which keeps the eclipse contacts sharp and suppresses spurious oscillations (ringing); for circular networks it also includes the mean of the 5\% largest squared errors of each curve. We use the Adam optimizer \citep{kingma2014} with batches of 2048 light curves and a cosine decay of the learning rate over a fixed number of epochs, and keep the final weights. In each passband, only the $\abun = -0.5$ network is trained from scratch; the networks at the other four metallicities start from its final weights and need far fewer epochs (Table~\ref{tab:phoebai_networks}). All eccentric networks were then trained for another 300 epochs on training light curves. Table~\ref{tab:phoebai_networks} summarizes the networks and their accuracy on the validation light curves.

\begin{figure}[t!]
    \centering
    \includegraphics[width=\linewidth]{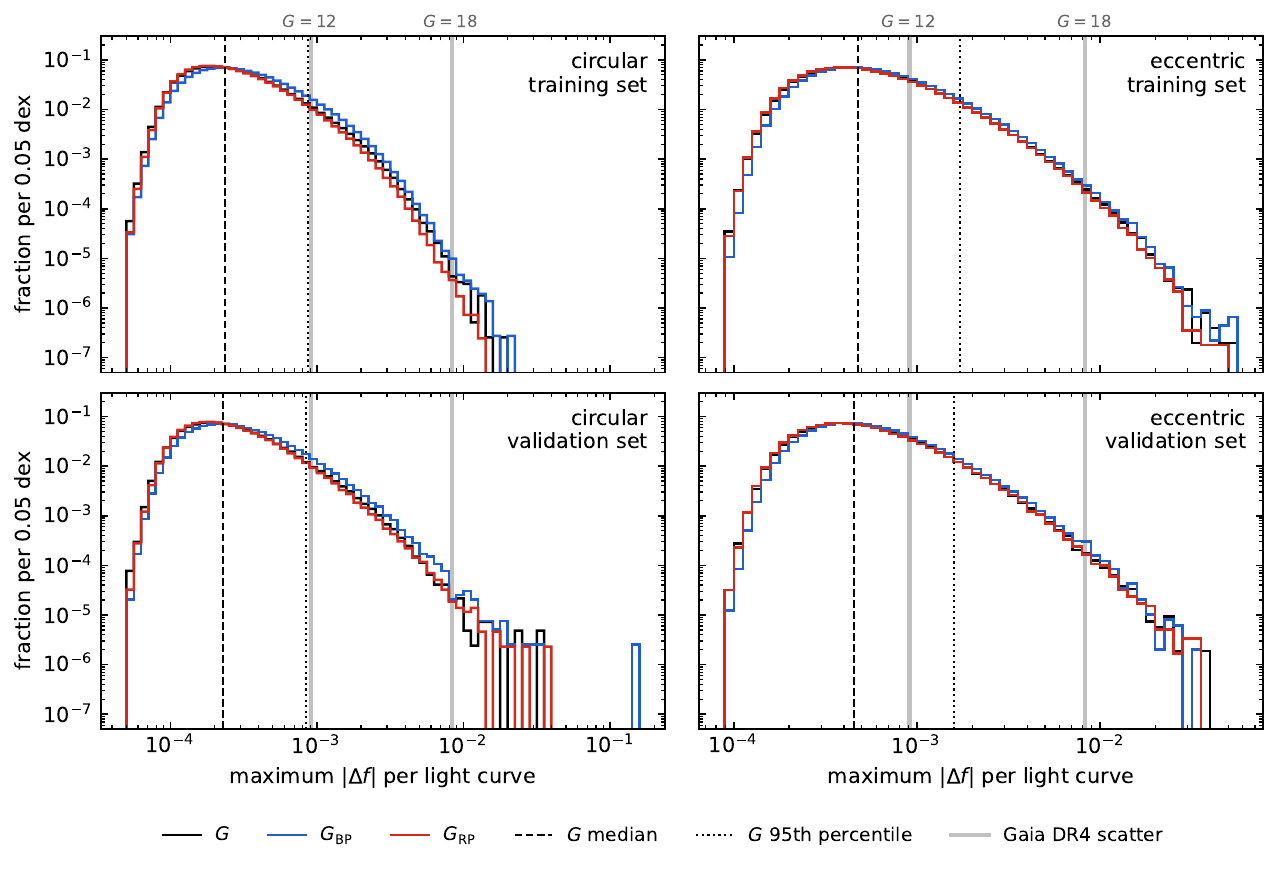}
    \caption{Distribution of the largest flux error per light curve of the $\abun = -0.5$ \phoebai networks on their complete training (top) and validation (bottom) sets, for circular (left) and eccentric (right) orbits, in $G$ (black), $\gbp$ (blue) and $\grp$ (red). The dashed and dotted lines mark the median and the 95th percentile in $G$; the gray lines mark the per-transit scatter of constant Gaia DR4 stars at $G = 12$ and $G = 18$ (0.99 and 9.0\,mmag).}
    \label{fig:phoebai_maxerr}
\end{figure}

In $G$, the 95th percentile of the largest error per light curve lies below the per-transit scatter of constant Gaia DR4 stars at $G = 12$ for the circular networks, and below that at $G = 14.5$ (1.9\,mmag) for the eccentric networks (Fig.~\ref{fig:phoebai_maxerr}). The training and validation distributions agree for both. Only 0.03\% of the eccentric validation light curves have errors above 1\% of the flux: these are the systems where the radius of one star exceeds 70\% of its Roche-lobe radius at periastron.

\subsection{The \phoebaints\ Training Data} \label{sec:training_data}

\phoebai is a set of networks, one for each combination of orbit (circular or eccentric), passband ($G$, $\gbp$ and $\grp$), and metallicity ($\abun = 0.0$, $-0.25$, $-0.5$, $-0.75$ and $-1.0$). Each network is trained on light curves computed with \phoebe and represented by 501 fluxes equally spaced in phase between $-0.75$ and $0.25$, with phase zero at the superior conjunction of the primary star \citep{wrona2025}. In our convention, the primary is the more massive star, not necessarily the more luminous one. The training sets are designed to cover the network inputs evenly and without holes; they are generated in three steps.

In the first step, the systems are drawn from Table~\ref{tab:training_setup} with a Latin hypercube method \citep{mckay1979,scipy2020}, which provides a more even coverage than independent random draws. The temperatures, radii, masses and periods are drawn from a log-uniform distribution, the inclination and the argument of periastron from uniform distributions, the mass ratio $q = M_2/M_1$ from a uniform distribution on $[0.008, 1]$, and the eccentricity from $p(e) \propto e$. The last two choices give a flat distribution of the corresponding network inputs: $p(e) \propto e$ fills the $(e \cos \omega, e \sin \omega)$ plane evenly. The analytic filters of Table~\ref{tab:training_setup} then keep the systems that are detached at periastron, show two eclipses, and have surface gravities and luminosities within the supported limits. No eclipse-depth cut is made at this step, because depths depend on the passband.

\begin{table*}[t!]
    \centering
    \footnotesize
    \setlength{\tabcolsep}{5pt}
    \caption{Parameter space, sampling priors, and selection cuts for the circular (circ) and eccentric (ecc) \phoebai training sets. \label{tab:training_setup}}
    \begin{tabular}{lll}
    \hline \hline
    Quantity / Cut & Range / Condition & \parbox[t]{0.36\textwidth}{Sampling / Criterion\strut} \\
    \hline
    \multicolumn{3}{c}{\emph{Step~1: sampling ranges and priors}} \\
    Inclination $i$ & \qtyrange[range-units=repeat]{45}{90}{\degree} & \parbox[t]{0.36\textwidth}{Uniform\strut} \\
    $T_{\mathrm{eff},1},\, T_{\mathrm{eff},2}$ & \qtyrange{2500}{30000}{\kelvin} & \parbox[t]{0.36\textwidth}{Log-uniform ($\log_{10}$)\strut} \\
    $R_1,\, R_2$ & $0.1$--$100\,R_\odot$ & \parbox[t]{0.36\textwidth}{Log-uniform ($\log_{10}$)\strut} \\
    Mass ratio $q = M_2/M_1$ & $0.008$--$1.0$ & \parbox[t]{0.36\textwidth}{Uniform\strut} \\
    Primary mass $M_1$ & $0.08$--$10\,M_\odot$ & \parbox[t]{0.36\textwidth}{Log-uniform ($\log_{10}$), conditional on $q$; $M_2 = qM_1$\strut} \\
    Orbital period $P$ & $0.1$--$100\,\mathrm{d}$ & \parbox[t]{0.36\textwidth}{Log-uniform ($\log_{10}$)\strut} \\
    Eccentricity $e$ & $0$ (circ); $0$--$0.8$ (ecc) & \parbox[t]{0.36\textwidth}{Fixed (circ); $p(e) \propto e$ (ecc)\strut} \\
    Argument of periastron $\omega$ & \qty{0}{\degree} (circ); \qtyrange[range-units=repeat]{0}{360}{\degree} (ecc) & \parbox[t]{0.36\textwidth}{Fixed (circ); uniform (ecc)\strut} \\
    \hline
    \multicolumn{3}{c}{\emph{Step~1: analytic filters}} \\
    Surface gravity $\log g_i$ & $0.0$--$6.0$ (circ) & \parbox[t]{0.36\textwidth}{Both components\strut} \\
     & $0.0$--$5.5$ ($\teff < \qty{10000}{\kelvin}$, ecc) & \mbox{} \tabularnewline
     & $0.0$--$5.0$ ($\teff \ge \qty{10000}{\kelvin}$, ecc) & \mbox{} \tabularnewline
    Luminosity $\log_{10}(L_i/L_\odot)$ & $\le 4.5$ & \parbox[t]{0.36\textwidth}{Both components (no lower bound)\strut} \\
    Tidal circularization & $e \le 0.8\,s(\log_{10} P)$ (ecc) & \raggedright Smoothstep $0$ ($P \le \qty{0.5}{\day}$) to $0.8$ ($P \ge \qty{10}{\day}$) \tabularnewline
    Detachment at periastron & $R_i < R_{L,i}$ (circ) & \parbox[t]{0.36\textwidth}{Non-colliding ($a(1-e) > R_1+R_2$)\strut} \\
     & $R_i < R_{L,i}(1-e)$ (ecc) & and within Eggleton Roche lobes \\
    Two non-overlapping eclipses & $b \le 1$ (circ); $b_{\mathrm{far}} \le 1$ (ecc) & \parbox[t]{0.36\textwidth}{Analytic first-to-fourth contact\strut} \\
     & $(w_1 + w_2)/2 < \Delta\phi_{\mathrm{sep}}$ & durations $w_1, w_2$ \\
    Minimum eclipse duration & $\min(w_1, w_2) \ge 0.012$ & \parbox[t]{0.36\textwidth}{$\ge 6$ phase steps on the 501-point grid\strut} \\
    \hline
    \multicolumn{3}{c}{\emph{Step~2 \& Step~3: model checks, depth cuts, and post-computation exclusions}} \\
    Atmosphere \& checks & Valid grid; \phoebe \op{run\_checks} & \raggedright Fig.~\ref{fig:training_kiel_atm}; both stars on-grid at all $\abun$; no periastron overflow \tabularnewline
    Irradiated eclipse depth & $\min(A_1, A_2) \ge 0.002$ (circ) & \parbox[t]{0.36\textwidth}{Per band; union across the five $\abun$\strut} \\
     & $\min(A_1, A_2) \ge 0.01$ (ecc) & \mbox{} \tabularnewline
    Reflection amplitude cap & $A_{\mathrm{irrad}} \le 1.0$ & \parbox[t]{0.36\textwidth}{Per band; enforced at every $\abun$\strut} \\
    Extrapolation / heating & $\le 25\%$ off-grid & \parbox[t]{0.36\textwidth}{Step~3 full model; removes failed\strut} \\
     & $T_{\mathrm{max}} \le \qty{15000}{\kelvin}$ (\phoenixnts) & and overheated \phoenix curves \\
    \hline
    \end{tabular}
    \tablecomments{$s(x) = 3x^2 - 2x^3$, with $x$ rising from 0 at $P = \qty{0.5}{\day}$ to 1 at $P = \qty{10}{\day}$ in $\log P$. $R_{L,i}$ is the Roche-lobe radius of star $i$ \citep{eggleton1983} for the separation $a$. $b = \cos i/r_\mathrm{sum}$, with $r_\mathrm{sum} = (R_1+R_2)/a$, is the impact parameter, and $b_\mathrm{far} = b\,(1-e^2)/(1-|e\sin\omega|)$ the impact parameter at the conjunction farther from periastron. $w_{1,2}$ are the eclipse durations in phase and $\Delta\phi_\mathrm{sep}$ the phase separation of the conjunctions. $A_{1,2}$ are the eclipse depths and $A_\mathrm{irrad}$ the peak-to-peak reflection amplitude, both relative to the continuum. $T_\mathrm{max}$ is the highest surface temperature of a star after heating by its companion.}
\end{table*}

\begin{figure}[t!]
    \centering
    \includegraphics[width=0.94\linewidth]{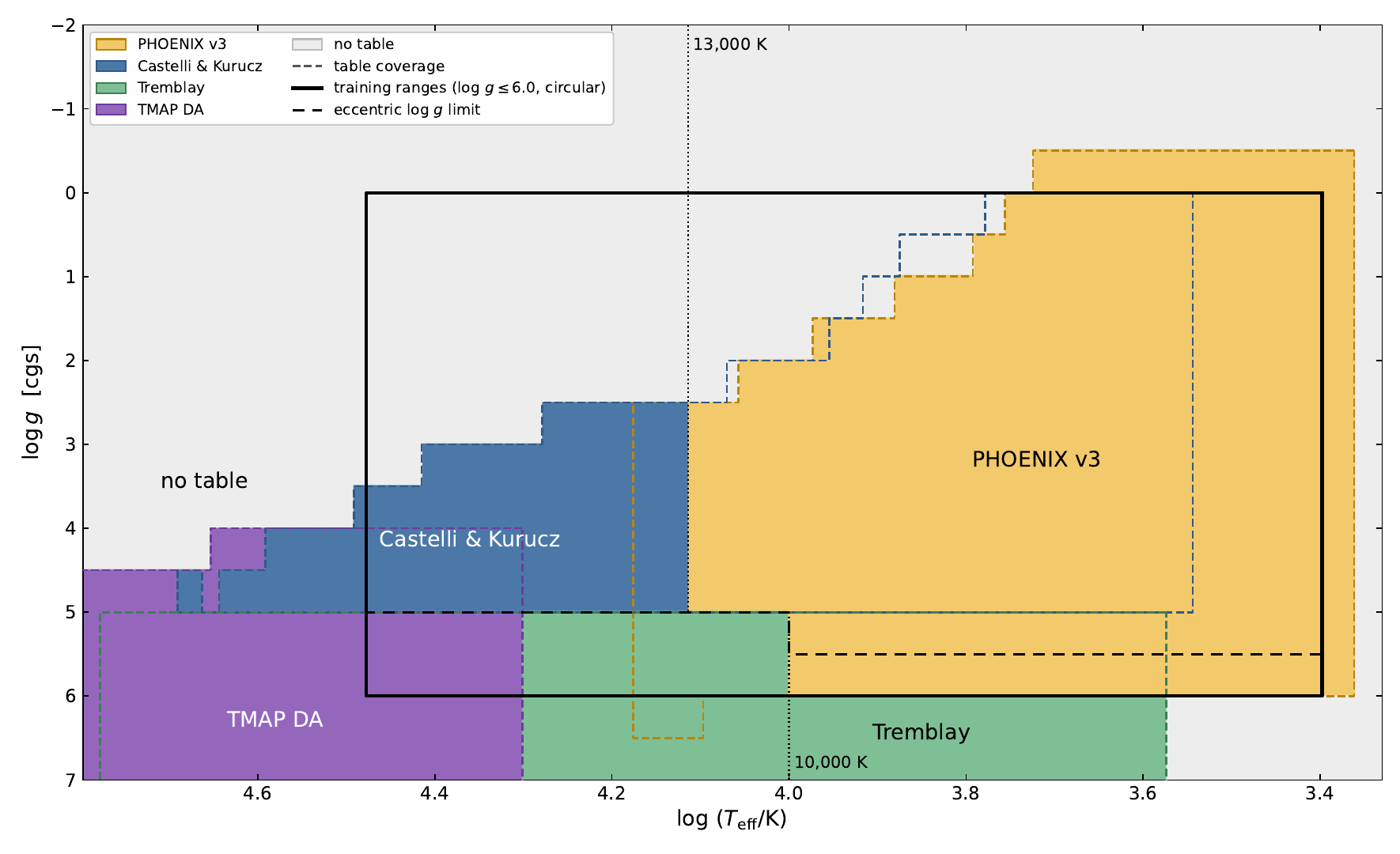}
    \caption{Atmosphere models employed in the training sets, shown in the Kiel diagram. The filled regions show the model assigned to a star of a given $\teff$ and $\logg$; the colored dashed lines show the coverage of each table. The solid black box shows the training ranges of the circular set; the dashed black line is the upper limit of $\logg$ in the eccentric set. The dotted lines mark the temperatures up to which the \phoenix tables are used (\qty{13000}{\kelvin}, or \qty{10000}{\kelvin} for $\logg > 5$). Stars in the gray region are not covered by the table that is used at their temperature, and their systems are removed from the training set.}
    \label{fig:training_kiel_atm}
\end{figure}

In the second step, each system is set up in \phoebe from its absolute parameters, and each star is assigned an atmosphere model from its $\teff$ and $\logg$ (Fig.~\ref{fig:training_kiel_atm}): the \phoenix v3 tables (Sec.~\ref{sec:phoenix}) up to \qty{13000}{\kelvin}, \citet{castelli2004} above; for compact stars ($\logg > 5$), \phoenix v3 up to \qty{10000}{\kelvin}, and the Tremblay and TMAP grids of hydrogen-rich compact stars above \citep{jones2026}. Surface elements that fall off the grid are blended with blackbody intensities, and a star that needs extrapolation for more than 25\% of its surface is rejected. \phoebents's consistency checks reject Roche-lobe overflow at periastron. Finally, both eclipse depths, including reflection, are measured in every passband and at every metallicity. A system is kept in a passband if both eclipses are at least 0.2\% (circular set) or 1\% (eccentric set) deep. A system is also dropped from a passband where its reflection amplitude exceeds 100\%.

In the third step, \phoebe computes the light curve of every viable system in each of its passbands at all metallicities, with Roche geometry, \num{3000} surface elements per star, and irradiation following \citet{horvat2018}. The bolometric gravity darkening exponent and albedo change from their convective values, 0.32 \citep{lucy1967} and 0.6 \citep{rucinski1969}, below \qty{7200}{\kelvin} to the radiative value of 1 \citep{vonzeipel1924} above \qty{8000}{\kelvin}, along a smooth transition. Both stars rotate pseudo-synchronously \citep[][eq.~42]{hut1981}. Limb darkening is interpolated from the atmosphere tables, and passband intensities are photon-weighted. Each light curve is stored relative to the median of its own out-of-eclipse fluxes; for the training, it is then divided by its mean (Sec.~\ref{sec:phoebai}). The training light curves include no third light, spots or extinction: \phoebai can add third light to the network output at fit time, and the observed light curves are dereddened beforehand (Sec.~\ref{sec:lc_dereddening}). We remove systems in which irradiation heats a star with a \phoenix atmosphere above \qty{15000}{\kelvin}, the upper edge of these tables (0.7\%), and light curves whose computation fails (0.1\%).

\begin{figure*}[t!]
    \centering
    \includegraphics[width=\linewidth]{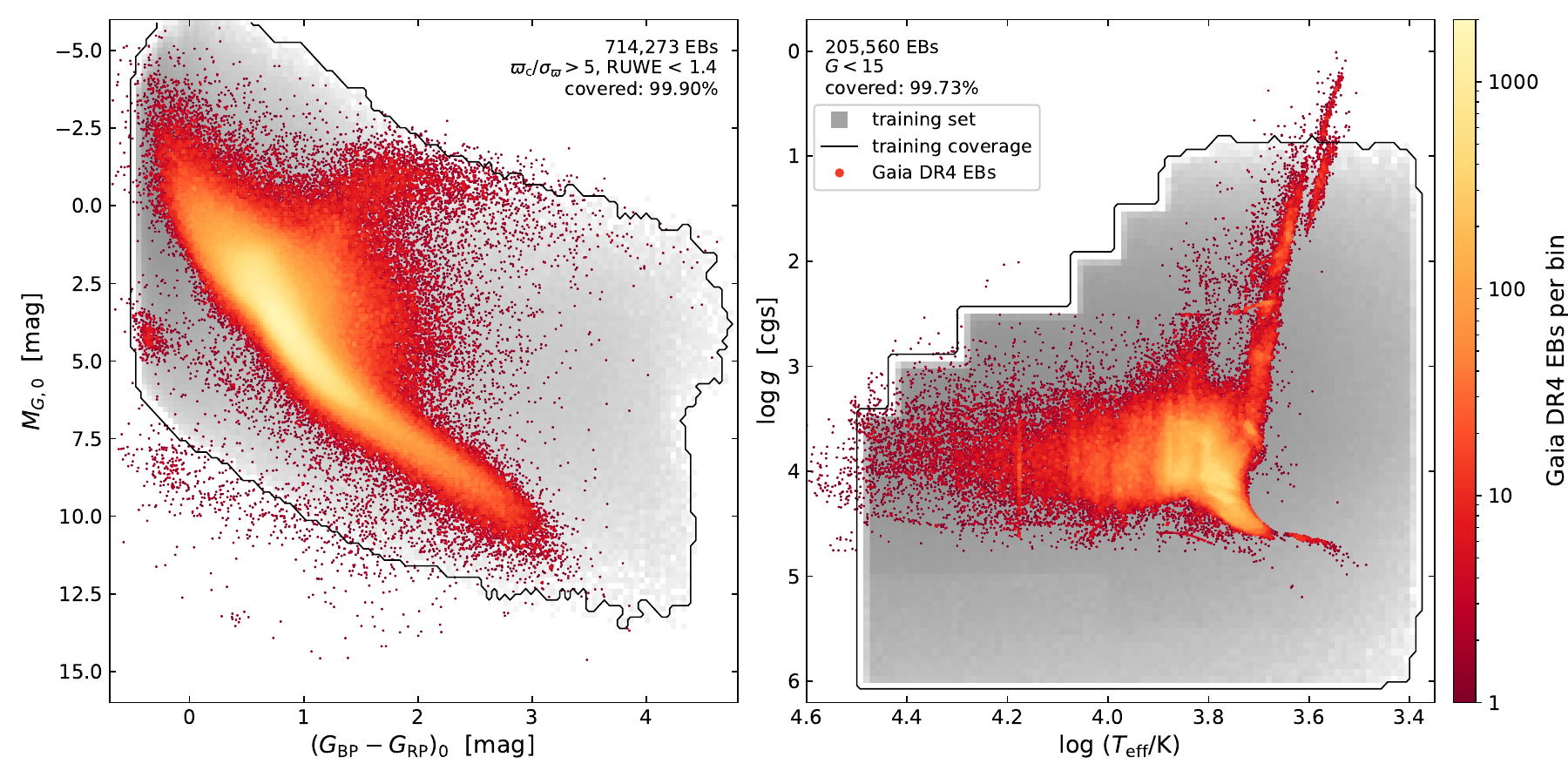}
    \caption{Coverage of the training sets compared with the Gaia DR4 EBs from the CU7 catalog and the classifier candidates (Sec.~\ref{sec:candidates}). Left: dereddened color--magnitude diagram of the \num{714273} EBs with $\varpi_\mathrm{c}/\sigma_\varpi > 5$ and $\mathrm{RUWE} < 1.4$ (Secs.~\ref{sec:distances} and \ref{sec:lc_dereddening}). The training systems (gray) are shown as unresolved composites, with each star's passband flux computed from its surface brightness and radius. Right: Kiel diagram of the \num{205560} EBs with $G < 15$, with the DR4 effective temperatures and surface gravities. For the training systems, the star that dominates the $G$ flux is shown. Each EB is a point colored by the number of EBs in its bin; the bins measure $0.025 \times 0.1$\,mag (left) and $0.005 \times 0.025$\,dex (right). The black contour, computed on a coarser grid ($120 \times 120$ bins on the left, $100 \times 100$ on the right), encloses the bins in which the training set holds at least five systems within a distance of one bin.}
    \label{fig:training_coverage}
\end{figure*}

The final training sets, including the 10\% held out for validation, hold at least 4 million light curves of circular and 5 million of eccentric systems per network, or $\unsim$150 million light curves in total.
Fig.~\ref{fig:training_coverage} compares the training set with the Gaia DR4 EBs. In the dereddened color--magnitude diagram, 99.9\% of the EBs with $\varpi_\mathrm{c}/\sigma_\varpi > 5$ and $\mathrm{RUWE} < 1.4$ lie within the coverage of the training set; the rest are mostly faint systems below the main sequence. In the Kiel diagram, 99.7\% of the EBs with $G < 15$ are covered; the rest are mostly luminous giants with $\logg < 1$ and stars hotter than \qty{30000}{\kelvin}.

\subsection{\phoenix Model Atmospheres} \label{sec:phoenix}

\phoenix is a general-purpose stellar and planetary atmosphere code \citep{phoenixcode}. \phoebe supports specific intensities computed by the \phoenix v16 code and tabulated by \citet{husser2013}. The library contains \num{7260} spectral energy distributions for temperatures ranging from $\qty{2300}{\kelvin}$ to $\qty{12000}{\kelvin}$, surface gravities from 0.0 to 6.0, and metallicities $\abun$ from $-4$ to $1$, over the wavelength range from \qty{50}{\nano\meter} to \qty{5.5}{\micro\meter}. The more recent update from 2021 (v3) extends the temperature range to \qty{15000}{\kelvin}, widens the $\log g$ range to $[-0.5, 6.5]$, and adds models with $\abun = -2.5$. Unlike the original library, it also provides a uniform \qty{0.1}{\nano\meter} dispersion across the wavelength range. This version increased the number of synthetic spectra to \num{8666}. Our quality assessment of the v3 library revealed 24 duplicate spectra and 13 outliers that hint at failed model synthesis. Those were removed from the library, and their values were instead imputed by multidimensional linear interpolation.

\begin{figure}[t]
    \centering
    \includegraphics[width=\linewidth]{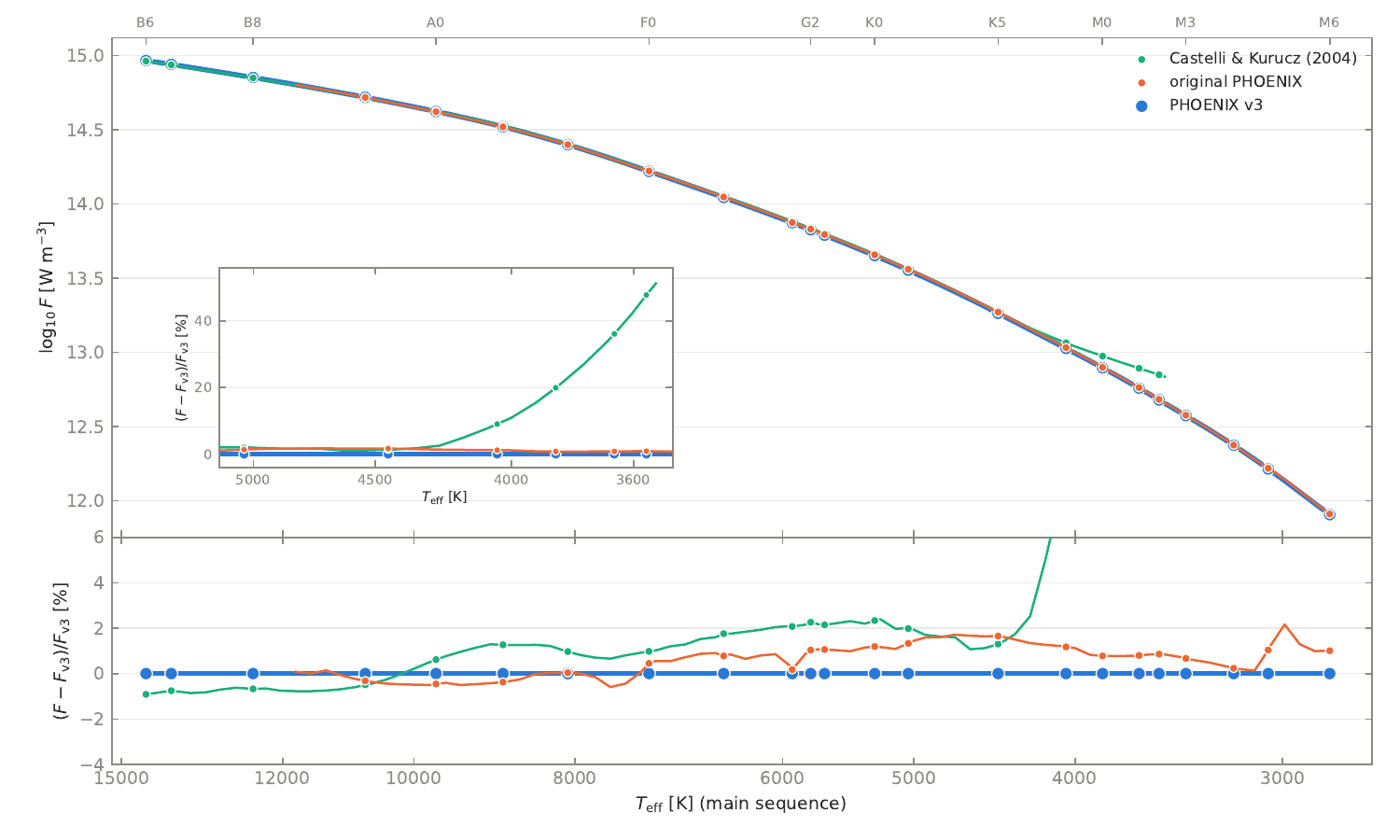} \\
 \caption{Comparison between the new \phoenix tables (blue), the original \phoenix tables (orange), and \citeauthor{castelli2004} (green) for solar-metallicity main-sequence stars in the Gaia DR4 $G$ passband (top: disk-integrated fluxes; bottom: differences relative to v3). The new \phoenix tables (v3) extend the temperatures to \qty{15000}{\kelvin} and deviate from the original tables in disk-integrated flux by up to $\unsim$2\%. The deviations from \citeauthor{castelli2004} also remain within $\unsim$2.5\% for $\teff \geq \qty{4250}{\kelvin}$, but grow to more than 50\% toward lower temperatures. The inset highlights the deviations between the \citet{castelli2004} models and \phoenix starting at $\unsim\qty{4250}{\kelvin}$.}
    \label{fig:phoenix_comparison}
\end{figure}

\phoenix tabulates $I(\mu)$, where $\mu$ is the cosine of the emergent angle, measured at the model’s outer boundary $R_0$, far outside the visible limb. If the tables were used as they are, the star would get a dark halo. This is why \phoebe finds an inflection point $\mu_c$ of the bolometric intensity profile $I(\mu)$ where the intensity drops fastest, which is at $R_c = R_0 (1 - \mu_c^2)^{1/2}$. We then reproject $R_0 \mapsto R_c$ and map each ray from the original model to the reprojected model by keeping its impact parameter intact: $\mu' = [ (\mu^2 - \mu_c^2) / (1 - \mu_c^2) ]^{1/2}$. Finally, we scale each model so that its disk-integrated bolometric flux at $R_c$ equals $\sigma \teff^4$, to conform to \phoebents's definition of $\teff$. The scaling factor is stored in the header of each rescaled SED FITS file; the full rectified library is available for download from the \phoebe webpage, \url{https://tables.phoebe-project.org}. Fig.~\ref{fig:phoenix_comparison} compares the new disk-integrated fluxes (blue) with the original \phoenix tables (orange) and \citet{castelli2004} (green). The difference between the two \phoenix versions is within 2\%; the inset highlights the departure of the \citeauthor{castelli2004} model for stars cooler than $\unsim\qty{4250}{\kelvin}$. For further details on incorporating \phoenix (and other) model atmospheres into \phoebents, please refer to \citet{prsa2016} and \citet{prsa2018}.

\section{Processing Pipeline} \label{sec:pipeline}

\subsection{Light Curve Dereddening} \label{sec:lc_dereddening}

\begin{figure}[t!]
    \centering
    \includegraphics[width=0.75\linewidth]{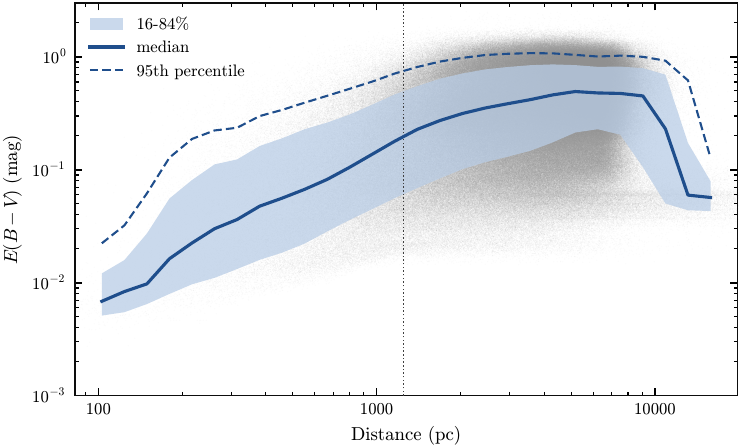}
    \caption{Dependence of the color excess $\ebv$ on distance for the dereddened EBs of the CU7 catalog. Gray points are individual sources; the solid blue line corresponds to the median color excess. The band encloses the 16th to 84th percentiles, and the dashed line corresponds to the $95^\mathrm{th}$ percentile. The dotted line marks \qty{1.25}{\kilo\parsec}, where the \citet{edenhofer2024} map is joined to that of \citet{wang2025}.}
    \label{fig:reddening}
\end{figure}

We deredden the light curves of all candidates using distances, 3D dust maps, and extinction coefficients computed for each star. We integrate the dust density of \citet{edenhofer2024} along the line of sight to the distance $d$ of each star (Sec.~\ref{sec:distances}) and convert the result to color excess, $\ebv = 0.882\,E$, where $E$ is the map extinction on the scale of the \citet{zhang2023} extinction curve, for which $A(\qty{540}{\nano\meter}) = 2.8\,E$, assuming the \citet{fitzpatrick2019} extinction law with $R_V = 3.1$. As this map only reaches \qty{1.25}{\kilo\parsec} and $\unsim$95\% of the EB candidates lie farther away, beyond that distance we add the dust from the all-sky 3D map of \citet{wang2025}, anchored to \citeauthor{edenhofer2024} at the boundary:
\begin{equation}
    \ebv(d) = \ebv^\mathrm{E24}(\qty{1.25}{kpc}) + \left[ \ebv^\mathrm{W25}(d) - \ebv^\mathrm{W25}(\qty{1.25}{kpc}) \right].
\end{equation}
The two maps agree well at the boundary, with a median offset below \qty{0.001}{\mag} and 90\% of sightlines between $-0.07$ and \qty{0.06}{\mag}. Fig.~\ref{fig:reddening} shows the resulting color excess as a function of distance. The \citeauthor{wang2025} map is reliable out to \qtyrange{3}{5}{\kilo\parsec} near the Galactic plane ($|b| < \qty{5}{\degree}$) and \qtyrange{10}{15}{\kilo\parsec} elsewhere; for the 4.7\% of sources beyond this limit, the reddening is extrapolated.

The extinction coefficients $R_X = A_X/\ebv$ are computed by reddening model spectra with the \citet{fitzpatrick2019} law ($R_V = 3.1$) and integrating them over the DR4 passbands \citep{evans2026}, using the secant value at each star's own $\ebv$. The spectra are solar-metallicity \phoenix models \citep{husser2013} up to \qty{12000}{\kelvin} and \citet{castelli2004} models from \num{13000} to \qty{40000}{\kelvin}.  Because $R_X$ depends on $\teff$, which is itself estimated from the dereddened colors, we solve for both iteratively. Starting from the observed colors, we fit $\teff$ to the dereddened mean light curve colors,
\begin{equation}
    (\gbp - \grp)_0 = (\gbp - \grp) - (R_\mathrm{BP} - R_\mathrm{RP})\,\ebv, \qquad
    (G - \grp)_0 = (G - \grp) - (R_G - R_\mathrm{RP})\,\ebv,
\end{equation}
by comparing them with synthetic colors from the same spectra, adopting an uncertainty of \qty{0.02}{\mag} per color. We then recompute $R_X$ and repeat until $\teff$ changes by less than \qty{1}{\kelvin}. At each iteration, $\log g$ is set to 2.5, 3.5, or 4.5 based on the dereddened absolute magnitude, $M_{G,0} = M_G - R_G\,\ebv$, and color. Sources without $\gbp$ are fit on $G - \grp$ alone, and those without any color are assigned $\teff = \qty{5800}{\kelvin}$.

Finally, all transits of a star in passband $X$ are scaled by the same factor relative to $\grp$:
\begin{equation}
    c_X = 10^{0.4 \, (R_X - R_\mathrm{RP}) \, \ebv}, \quad X \in \{G, \mathrm{BP}\},
\end{equation}
applied to both the fluxes and their uncertainties. Eclipse depths and light curve morphology are thus preserved, and only the color offsets are removed. Because the uncertainty of $\ebv$ does not average down over transits, we treat it as a systematic term and provide it separately rather than adding it to the per-transit errors. Only 0.3\% of the candidates have no entry in the DR4 source table; their light curves are left unchanged.

\subsection{Ephemerides of the Classifier Candidates} \label{sec:ephemerides}

For the EBs of the CU7 catalog, we adopt the published ephemerides. For the classifier candidates, we determine the period and the time of eclipse from the conditioned light curves in two independent searches. The first search uses all three passbands and ranks the trial periods up to \qty{400}{\day} by how well a harmonic series or two box-shaped eclipses reproduce the data. The second search uses $G$ alone and a harmonic series, for periods up to \qty{1970}{\day}. Both searches then fit two eclipses and an ellipsoidal variation at the most promising periods and select the best one with gradient-boosted decision trees \citep{friedman2001}. The trees are trained on EBs with known periods \citep[e.g.,][]{ogle2026} and also provide the probability that the selected period is correct. For the candidates with at least seven valid RV epochs, we search the light curves and the RVs together, including the light curves of \tess and of OGLE. The uncertainties of the periods are determined by jackknife, as in the CU7 catalog \citep[][Section~15.9.4]{2026gdr4.reptE..15A}.

We keep a candidate if its period has a probability above 0.9 in the first search, or above 0.5 if the second search finds the same period. We also keep the candidates that fail this test but whose RVs clearly show an orbit, and those that OGLE lists as EBs. For $\unsim\num{36600}$ EBs whose OGLE periods our searches do not recover, we adopt the periods of OGLE \citep{ogle2026}. A reliable period does not imply that a candidate is a genuine EB: from the share of the classifier candidates that OGLE classifies as EBs, and from the completeness of OGLE, we estimate that more than half of them are genuine.

\subsection{Classification and Morphology Parameter} \label{sec:morphology}

Traditional classification of EB light curves into Algol (EA), $\beta$~Lyrae (EB), and W~UMa (EW) types, often equated with detached, semi-detached, and contact systems \citep{malkov2007}, leaves a lot to be desired: the large parameter space of detached binaries is collapsed into a single group, while the transition between close detached, semi-detached and shallow contact morphologies is notoriously difficult to definitively characterize from light curve morphology alone. Qualifying such a class transition is akin to classifying a duck, a platypus and an otter solely by their shadows. Instead, classification should follow light curve self-similarity embedded in the data themselves rather than ad hoc classes.

\begin{figure}[t!]
    \centering
    \includegraphics[width=0.8\linewidth]{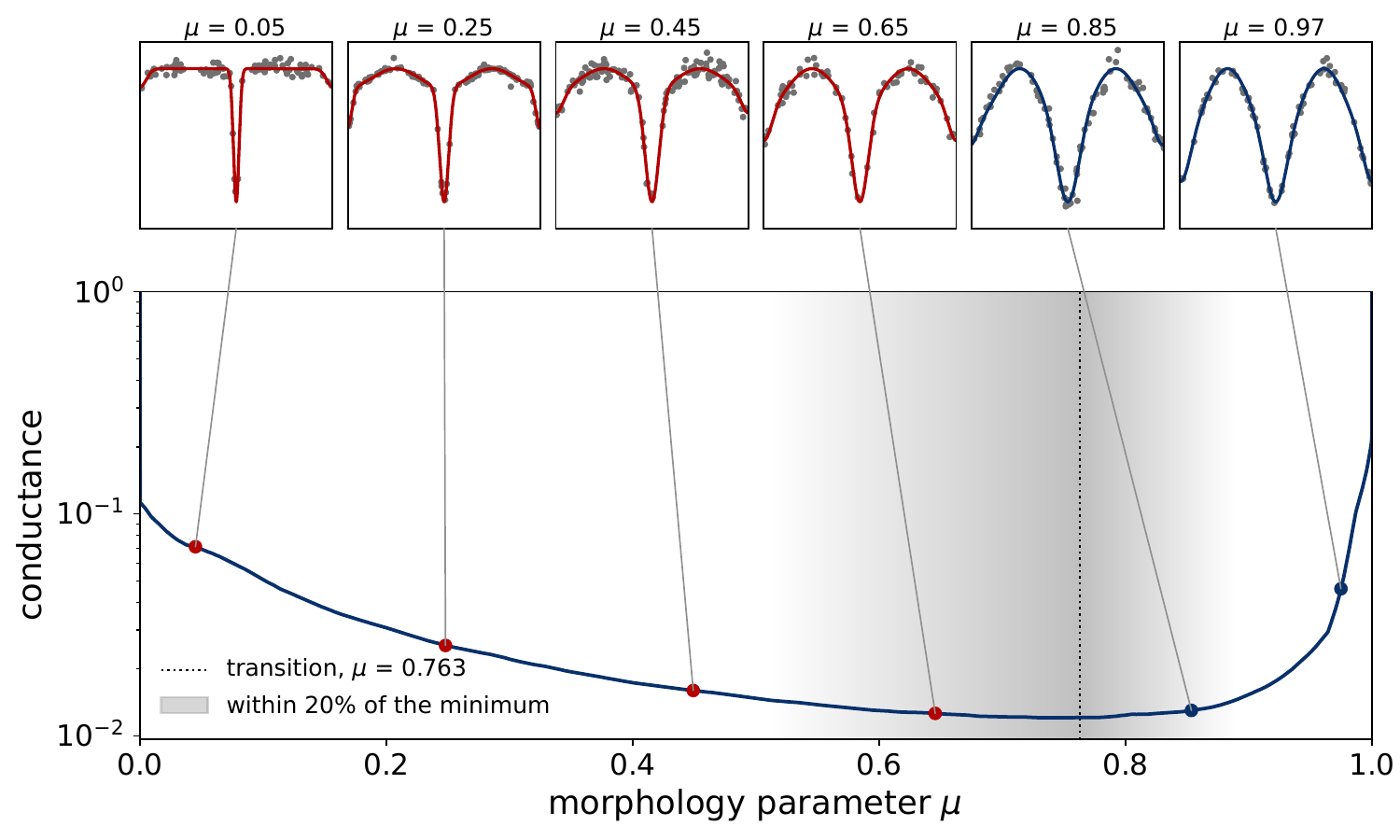} \\
    \caption{Morphology sequence of the light curves. Bottom: conductance of a cut placed at each value of the morphology parameter $\mu$. The conductance is smallest at the transition, $\mu = 0.763$ (dotted line), and the shading fades out where the conductance is 20\% above its minimum. Top: typical light curves at six values of $\mu$ (points) with their two-Gaussian model fits \citep{DR4-DPACP-264}. Red: detached and semi-detached side of the transition; blue: contact and ellipsoidal side.}
    \label{fig:morph_sequence}
\end{figure}

In this work we classify the morphology of each candidate from the shape of its phased $G$ light curve, so that detached and semi-detached systems can be distinguished from contact binaries and ellipsoidal variables before modeling. Earlier catalogs ordered phased light curves along a low-dimensional manifold: \citet{matijevic2012} used locally linear embedding \citep{roweis2000} for the \kepler EBs \citep{kirk2016}, and the \tess EB catalog \citep{prsa2022} used t-distributed stochastic neighbor embedding (t-SNE; \citealt{tsne}). For Gaia DR4, the method has to scale to 3.1 million light curves with typically 80 epochs each, and it has to be deterministic so that the classification does not change from one run to the next. t-SNE and low-dimensional embeddings with uniform manifold approximation and projection (UMAP; \citealt{mcinnes2018}) fail the second requirement: their layout depends on the random seed, and clustering in the embedding does not separate the two groups reproducibly, because the light curves form a continuous sequence rather than distinct clusters. UMAP connects each data point to its nearest neighbors in a weighted graph, initializes the low-dimensional layout with the eigenvectors of the normalized graph Laplacian that have the smallest nonzero eigenvalues (spectral embedding; \citealt{belkin2003}), and then refines this layout by stochastic gradient descent. Its approximate nearest-neighbor search is randomized as well. We build the same graph from exact nearest neighbors and, instead of computing a layout, we use the Laplacian eigenvector with the smallest nonzero eigenvalue directly as a one-dimensional ordering of the light curves. As the solution of an eigenvalue problem rather than of a stochastic optimization, this ordering does not depend on a random seed, and it varies smoothly along the sequence of light-curve shapes (cf.~Fig.~\ref{fig:morph_sequence}).

We use the cleaned $G$-band time series (Sec.~\ref{sec:photcond}) of all $\unsim$3.1 million candidates. Each light curve is folded with its ephemeris: the released one for the CU7 catalog (\texttt{frequency} and \texttt{reference\_time} in \texttt{vari\_eclipsing\_binary}; \citealt{DR4-DPACP-264}), and that of Sec.~\ref{sec:ephemerides} for the classifier candidates. The deeper eclipse of the two-Gaussian model (\texttt{derived\_primary\_ecl\_phase} in the CU7 catalog) is placed at phase 0; for purely ellipsoidal models, we place the light minimum of the cosine term at phase 0 instead. The magnitudes are converted to relative flux, interpolated linearly and periodically onto 100 equidistant phases, and rescaled to span the $[0, 1]$ range. Classification thus depends only on the shape of the light curve rather than on light levels.

For every light curve we find its $k = 50$ nearest neighbors, using the Euclidean distance between the 100-point vectors. Unlike randomized partitioning trees, this construction is exact. From these neighbors, we build the weighted graph: the weight of neighbor $j$ of light curve $i$ is $w_{ij} = \exp[-(d_{ij} - \rho_i)/\sigma_i]$, where $d_{ij}$ is their distance, $\rho_i$ is the distance to the nearest neighbor of $i$, and $\sigma_i$ is set so that $\sum_j w_{ij} = \log_2 k$; because $j$ can be among the nearest neighbors of $i$ without the reverse being true, the two directed weights are then combined into one symmetric weight, $w_{ij} + w_{ji} - w_{ij} w_{ji}$, the probability that at least one of the two light curves counts the other as a neighbor.

The morphology parameter is derived from the Fiedler vector of this graph \citep{fiedler1973}, the eigenvector with the second-smallest eigenvalue of the random-walk Laplacian $I - D^{-1} W$, where $W$ is the weight matrix and $D$ the diagonal matrix of the node degrees. This eigenvector varies smoothly over the graph and orders the light curves along its dominant direction, creating our morphology manifold. We rescale it linearly so that its 1st and 99th percentiles map to 0 and 1, clip the values outside this range, and orient it so that well-detached binaries (narrow eclipses, flat out-of-eclipse regions) lie at low values. The orientation is arbitrary; we chose it to agree with the previous definitions of the morphology parameter in \citet{kirk2016} and \citet{prsa2022}. The resulting morphology parameter $\mu$ runs from well-detached systems ($\mu \approx 0$) to contact binaries and ellipsoidal variables ($\mu \approx 1$). Its scale is set by the data alone and has no physical meaning yet; we will calibrate it against synthetic light curves in a future paper. The two groups are separated at the value of $\mu$ where the links that cross from one side to the other carry the least weight relative to the smaller side (the \emph{conductance} of the cut), $\phi = \mathrm{cut}/\min(\mathrm{vol}_1, \mathrm{vol}_2)$, where $\mathrm{cut}$ is the total weight of the edges that cross the threshold and $\mathrm{vol}_{1,2}$ are the summed node degrees on either side \citep{shi2000, vonluxburg2007}.

\begin{figure}[t!]
    \centering
    \includegraphics[width=0.8\linewidth]{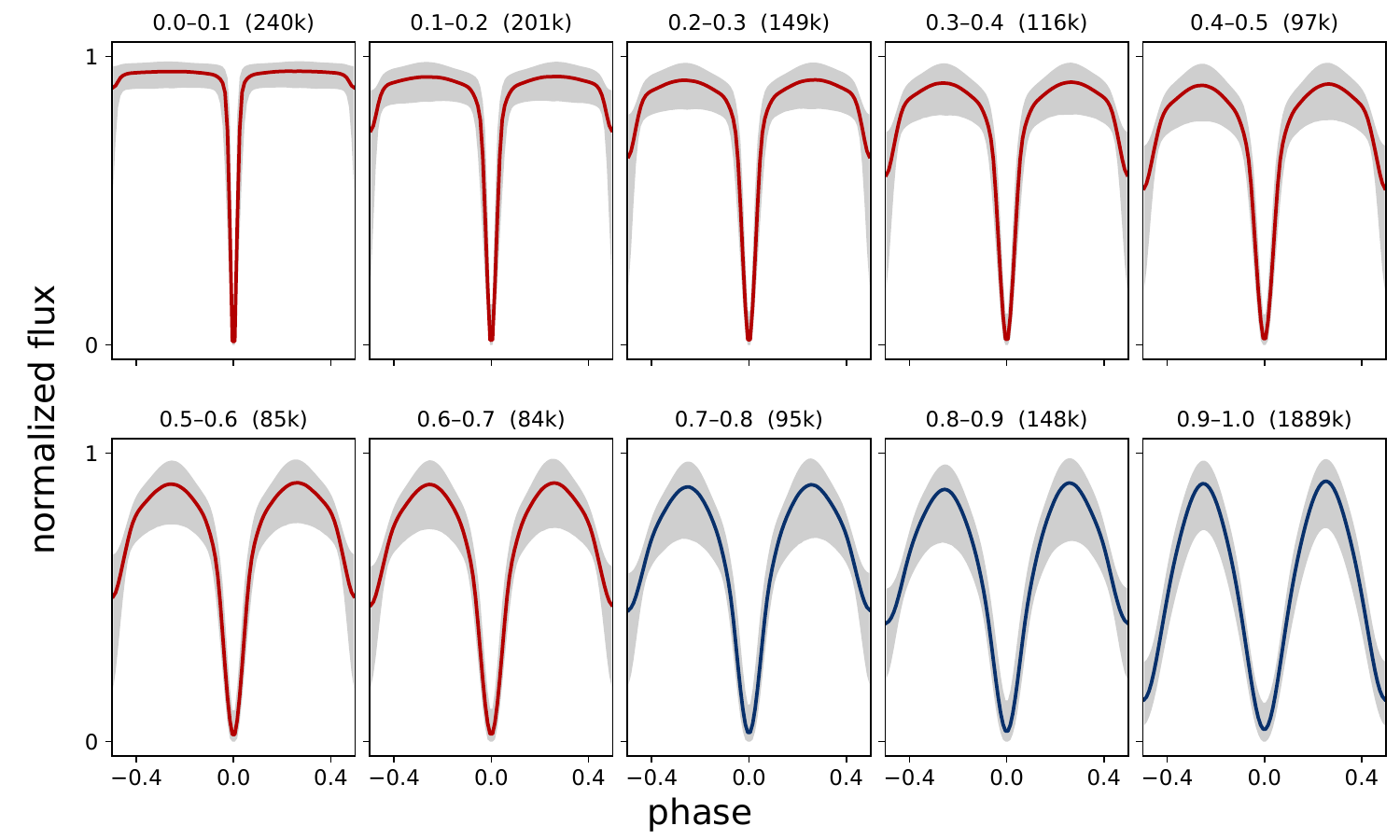} \\
    \caption{Medians of the normalized $G$ light curves of all $\unsim$3.1 million EB candidates in ten bins of the morphology parameter $\mu$; the bin range and number of systems are given above each panel, and the gray bands enclose the 16th to 84th percentiles. The deeper eclipse is at phase 0. Red: detached and semi-detached side of the transition ($\mu < 0.763$); blue: contact and ellipsoidal side, including the bin with the transition (0.7--0.8).}
    \label{fig:morphology}
\end{figure}

In our case, the conductance reaches its minimum at $\mu = 0.763$. This separates 1+ million detached and semi-detached systems (33\%) from $\unsim$2.1 million contact binaries and ellipsoidal variables (67\%). The shaded region in Fig.~\ref{fig:morph_sequence} is the transition between detached and contact morphology, where the classification is uncertain. Fig.~\ref{fig:morphology} depicts the median light curves in ten bins of $\mu$: as $\mu$ increases, the eclipses widen and the maxima become rounder, until the light curves are nearly sinusoidal. The minimum of $\phi$ is shallow, however: $\phi$ stays within 20\% of its minimum for $0.51 < \mu < 0.89$. We flag the light curves in this range (12\% of all), mostly semi-detached and near-contact systems, as borderline, because their class depends on where exactly the threshold falls.

Most candidates are fainter than $G = 17$, where the light curves are noisier and sparser than for the bright systems. To test the classification there, we degrade \num{20000} bright light curves ($G < 15$; \num{2000} in each 0.1-wide bin of $\mu$) to the quality of fainter candidates. For each target magnitude, $G = 17$, 18, 19, and 20, we reduce each light curve to the number of epochs of a randomly chosen real candidate at that magnitude and add Gaussian noise so that the total noise matches that candidate's per-epoch uncertainties. Each degraded light curve is assigned the weighted mean $\mu$ of its 50 nearest neighbors, with the weights $w_{ij}$ defined above, excluding its own original. For the original light curves, this recovers the class in 99.9\% of cases. Weighted to the $\mu$ distribution of the full sample, the class is retained for 98.2\%, 96.7\%, 93.0\%, and 87.6\% of the light curves at $G = 17$, 18, 19, and 20, respectively. Noise also shifts $\mu$ toward the contact end, so faint detached and semi-detached systems are misclassified as contact or ellipsoidal more often than the reverse (37\% against 5\% of the test light curves at $G = 20$, without weights). This test assumes the correct ephemeris; it does not account for period errors, which are more common among faint candidates.

\subsection{Radial Velocities} \label{sec:rvs}

\subsubsection{Pre-processing}
Gaia DR4 released epoch RV data for \num{40528415} objects, totaling \num{1350138497} spectra \citep{blommeGaiaDataRelease2026}.
Of those, we select the EBs of our sample and we filter out the epochs flagged as invalid by CU6 (\texttt{rv\_validity\_flag = false}).
We then apply a sigma-clipping algorithm that rejects epochs whose velocities lie more than $7\sigma$ from the median velocity, taking $\sigma = 1.4826\times {\rm MAD}$, with MAD the median absolute deviation of all epochs.
Individual systems must have at least 7 epochs to be accepted, given that SB1 RV fits have 6 free parameters (cf.~Eq.~\ref{eq:rv}).
Lastly, we remove targets with $G_{\rm RVS} > 13.5$ as their RVS spectra are expected to have a signal-to-noise ratio (S/N) of only $\unsim$1 per pixel or less.
These cuts result in a list of \num{90772} systems reported as SB1s. Using the same filtering, we extract \num{4076} SB2s.

To condition SB2 radial velocities for the pipeline analysis, we visually inspected each of these RV data sets to ensure that (1) the correct period had been determined and (2) the radial velocities had been attributed to the correct component.
To that end we inspected \tessnts, ASAS-SN \citep{shappee2014, kochanek2017} and Gaia $G$ light curves (where available) that were phase-folded on the Gaia-determined period.
For the objects with inaccurate Gaia periods, we applied a box-least-squares (BLS; \citealt{kovacs2002}) algorithm to the \tess and/or ASAS-SN light curve, followed by Phase Dispersion Minimization (PDM; \citealt{stellingwerf1978}) and finally manual adjustment to arrive at the final period. With the RV data phase-folded on the accurate period, we visually adjusted the component labels so that the radial velocities were correctly attributed to their respective components.
This is particularly important for equal-luminosity binaries, where the spectral line depths are nearly equal and automated pipelines may thus confuse the two components. As we fit a dynamical model to the RV data, we also removed any observations that exhibited the Rossiter--McLaughlin effect \citep{rossiter1924, mclaughlin1924}. Finally, RV outliers were frequently found during eclipses; those were manually removed.
This validation process resulted in \num{3971} SB2 systems with verified RVs. For 68 of them, the light curves later ruled out the adopted period, and we corrected it (Sec.~\ref{sec:sb2s}).

\subsubsection{RV Fitting Procedure}

The dynamical RV curve is parameterized by the following equation:
\begin{equation}\label{eq:rv}
    RV(t; P, e, \omega, K, \gamma, t_0) = K \left(\cos(\omega + \nu) + e\cos\omega\right) + \gamma,
\end{equation}
where $\nu = \nu(t; P, e, t_0)$ is the true anomaly of the orbiting body around the barycenter, $P$ is the orbital period, $e$ is the eccentricity, $\omega$ is the argument of periastron, $K$ is the RV semi-amplitude, $\gamma$ is the systemic velocity, and $t_0$ is the time of periastron passage.
For an SB2, the secondary star adds one extra parameter, $K_2$, and uses the same $P, e, \gamma$ and $t_0$. Its argument of periastron is shifted by half an orbit, $\omega_2 = \omega_1 + \pi$.

To improve computational efficiency, we construct a grid of $\unsim\num{100000}$ pre-computed RV curves in the parameters $e, \omega, t_0/P, K$, and $\gamma$ and use it to find the nearest neighbors for each Gaia DR4 system by minimizing the weighted $\chi^2$. The closest model is then used as the initial guess for the full optimization and the subsequent sampling.

To discriminate between circular and eccentric systems, we fit both scenarios and utilize the $F$-test to assess whether there is statistical merit in allowing $e \neq 0$:
\begin{equation}
    f = \left( \frac{\chi^2_\mathrm{circ} - \chi^2_\mathrm{ecc}}{n_\mathrm{ecc} - n_\mathrm{circ}} \right) \left( \frac{\chi^2_\mathrm{ecc}}{N_\mathrm{obs} - n_\mathrm{ecc}} \right)^{-1},
\end{equation}
where $N_\mathrm{obs}$ is the number of velocities, $N_\mathrm{obs} - n_\mathrm{ecc}$ is the number of degrees of freedom of the eccentric model, and $n_\mathrm{ecc} - n_\mathrm{circ} = 2$ is the difference in the numbers of free parameters between the eccentric and the circular model. The $p$-value of $f$ is $p = 1 - F(f; 2, N_\mathrm{obs} - n_\mathrm{ecc})$, where $F$ is the cumulative distribution function of the $F$-distribution. We control the false discovery rate at $\alpha = 0.05$ with the Benjamini--Hochberg procedure \citep{benjamini1995}, which adapts the cutoff: the more eccentric systems there are, the looser the $p$-value cutoff becomes.

As eccentricities cannot be negative, their fit values are biased upward \citep{hogg2010}. For a strictly circular orbit, the measured eccentricity is driven by noise; the probability of measuring an eccentricity of at least $e$ is $p = \exp(-\frac 12 (e/\sigma_e)^2)$, where $\sigma_e$ comes from the optimization step. At $p=0.05$, eccentricity is deemed non-zero only if $e/\sigma_e > 2.45$ \citep{lucySpectroscopicBinariesCircular1971}. \citet{lucyBayesianInferenceOrbital2013} employed Bayesian inference to revisit the test and found the threshold to be $e/\sigma_e > 2.49$, which is what we use in this work for the systems that pass the $F$-test in the previous step. When $e/\sigma_e < 2.49$, we report instead the 95\% upper limit $\varepsilon_{95}$, interpolated from Table A.2 of \citet{lucyBayesianInferenceOrbital2013}.

To provide model posteriors, we perform Markov Chain Monte Carlo (MCMC) sampling with the Julia package \texttt{Turing.jl} \citep{geTuringLanguageFlexible2018}.
The log-likelihood of the $N_\mathrm{obs}$ velocities is Gaussian,
\begin{equation} \label{eq:rv_lnl}
    \ln \mathcal{L} = -\frac{1}{2} \sum_{k=1}^{N_\mathrm{obs}} \left[ \frac{\left( RV_\mathrm{obs}(t_k) - RV_\mathrm{mod}(t_k) \right)^2}{\sigma_k^2 + \sigma_J^2} + \ln \left( 2\pi \left( \sigma_k^2 + \sigma_J^2 \right) \right) \right],
\end{equation}
where $\sigma_k$ are the formal uncertainties and the jitter $\sigma_J$ accounts for underestimated uncertainties.
Each system is sampled with the model selected by the $F$-test: systems deemed circular are sampled as circular, with $e = 0$ and $\omega = \pi/2$ fixed.
The walkers are initialized from a multivariate Gaussian centered on the best optimizer fit, with its standard errors as widths.
Both SB1 and SB2 runs use the affine-invariant ensemble sampler \citep{goodman2010} with 20 walkers for the SB1s, 32 walkers for the SB2s, and a stretch scale of 2, running in batches of \num{2500} steps. After each batch, the integrated autocorrelation length for each free parameter, $\tau_p$, is computed and compared with the current number of steps. If the number of steps (minus an assumed burn-in of 15\% of the total) is greater than 10 times the largest $\tau_p$, $\tau_{\rm max}$, we assume that the sampler has converged. We run at most \num{15000} steps; 1.0\% of the SB1s and 0.2\% of the SB2s do not converge within this limit. For most systems, $\tau_{\rm max} \lesssim 200$, so the first batch suffices.

\subsection{\phoebaints\ Runs} \label{sec:phoebai_runs}

\subsubsection{The Set of Runs}

All systems have a $G$ light curve, and some also have valid $\gbp$ and $\grp$ light curves, RVs, or a precise parallax. We fit each system in several runs, which cover every combination of data and orbit available to it (Table~\ref{tab:runs}): an eccentric SB1 system with $\gbp$ and $\grp$, for example, is also fit on a circular orbit with $G$ alone. Each run has two stages: OPT finds the best solution by global optimization, and SAMPLE then maps the posterior by MCMC. We run both for all combinations. This keeps the database homogeneous and leaves the choice of data to the user, as the additional data are not always reliable: $\gbp$ and $\grp$ are noisier and more affected by blending than $G$ \citep[][Section~15.9.4]{2026gdr4.reptE..15A}, and the velocities of an SB1 may be few or distorted by the lines of the other star. We keep only the solutions of the detached and semi-detached systems, i.e., those with $\mu < 0.763$ (Sec.~\ref{sec:morphology}).

The fits keep the period close to its initial value and cannot correct a wrong one. Where OGLE \citep{ogle2026}, \tess \citep{pawar2027} or the Gaia RVs indicate a period different from the initial one, and a comparison of fits at both periods supports it, we therefore repeat the runs with this corrected period (\texttt{P\_FIX}).

A fit also depends on which of the two stars is the primary, i.e., the more massive one. In the model, the primary is always eclipsed at phase zero (Sec.~\ref{sec:training_data}), while our ephemeris puts the deeper eclipse there (Sec.~\ref{sec:morphology}). For two unequal main-sequence stars on a circular orbit, these are the same eclipse, and the \emph{standard} case applies. For a giant with a hotter, less massive companion, the deeper eclipse is that of the companion, so the other one belongs at phase zero (\texttt{T0\_flip}). On eccentric orbits, either case may apply. As the light curve alone hardly separates the two cases (Sec.~\ref{sec:validation_results}), we fit both, except in the SB2 runs, where the RVs show which star is the more massive one and when it is eclipsed.

\subsubsection{Likelihood and Priors}

OPT and SAMPLE share one posterior probability. For fluxes $F_{Xt}$ in passbands $X$ and transits $t$, with uncertainties $\sigma_{Xt}$, the log-probability of the parameters $\vec{\theta}$ given the data $D$ is
\begin{equation} \label{eq:lnp}
    \ln p(\vec{\theta} \mid D) = -\frac{1}{2} \sum_{t} \left[ \vec{r}_t^{\,T} \mathbf{C}_t^{-1} \vec{r}_t + \ln \det\left(2\pi \mathbf{C}_t\right) \right] + \ln \pi(\vec{\theta}) + \mathrm{const}, \quad (\mathbf{C}_t)_{XX'} = (\sigma_{Xt}^2 + \epsilon_X^2 \hat{F}_{Xt}^2)\, \delta_{XX'} + s^2 \hat{F}_{Xt} \hat{F}_{X't},
\end{equation}
where $\hat{F}_{Xt} = L_X\, m_{Xt}(\vec{\theta})$ is the \phoebai light curve $m_{Xt}$ at the baseline level $L_X$, the vector $\vec{r}_t$ holds the residuals $F_{Xt} - \hat{F}_{Xt}$ of all passbands in transit $t$, and $\delta_{XX'}$ is the Kronecker delta. The noise floor $\epsilon_X$ absorbs underestimated uncertainties and small model mismatches. A part of the scatter is common to all passbands of a transit (Sec.~\ref{sec:noise_model}); $s$ is its relative size, and $s = 0$ with $G$ alone. The baseline level is not a free parameter, but the least-squares scale factor of each model with weights $1/\sigma_{Xt}^2$.

The free parameters are the network inputs (Table~\ref{tab:phoebai_networks}; one $\log(S_2/S_1)$ per passband), the noise terms $\epsilon_X$ and $s$, the period, and the time of phase zero; third light is held at zero. The metallicity is not fit but set by the choice of the networks. For $G < 16$ (13\% of the systems), we use those closest to the Gaia DR4 $\abun$. The spectra of fainter systems constrain it only weakly, so we adopt a metallicity typical of their position in the Galaxy: $\abun = 0.0$ in the disk, $-0.25$ toward the bulge, and $-1.0$ in the halo. Members of the Large and Small Magellanic Clouds are fit with $\abun = -0.5$ and $-0.75$, respectively.

The prior $\pi(\vec{\theta})$ is uniform in the free parameters within the training ranges (Sec.~\ref{sec:training_data}, Table~\ref{tab:training_setup}). It is zero (in OPT, a large penalty) where the network inputs leave the region covered by the training set, or where the masses, radii, luminosities, $\logg_2$ or $T_{\mathrm{eff},2}$ that follow from $\vec{\theta}$ leave these ranges. Gaussian priors (Table~\ref{tab:run_settings}) keep the period and the time of phase zero close to their initial values, which come from CU7 (Sec.~\ref{sec:morphology}), from our period search (Sec.~\ref{sec:ephemerides}), or, for the SB2s, from the RV fit (Sec.~\ref{sec:rvs}). Another one ties the temperatures to the Gaia DR4 $\teff$ \citep[][Section~25.1.1]{gaiadr4doc25}. As Gaia assumes a single star, its $\teff$ describes the combined light, so we compare it with the mean $\teff$ of the two stars, weighted by their $G$ fluxes.

The period and $\logg_1$ set the absolute scale of a solution (masses, radii, RV semi-amplitudes). Light curves alone do not constrain $\logg_1$, and thus the scale. We do not use the Gaia $\logg$ either: the masses scale with $g^3$, so an error of only \qty{0.1}{\dex} would change them by a factor of two. Without a parallax or RVs, we therefore give only the 68\% ranges of the masses, radii and $\logg$, and no best values. Where the data allow it (Table~\ref{tab:runs}), we repeat the runs with the parallax and the out-of-eclipse brightness and colors of the system (\texttt{PLX\_COLOR}). For these runs, we compute the absolute magnitudes of the system in the three passbands from the radii, $\teff$ and $\logg$ of the two stars, with the atmosphere tables of the networks. The model colors $\gbp - G$ and $G - \grp$ are compared with the dereddened ones; they constrain the temperatures and replace the Gaia $\teff$. The parallax and the brightness together set the size of the system: we compare the measured parallax with the one that follows from the absolute and observed Wesenheit magnitudes, $G - k\,(\gbp - \grp)$, which are nearly free of reddening for $k = 1.970 - 0.107\,E(\gbp - \grp)$ \citep{clementini2026}.

For the SB2s, and for the SB1s with a significant semi-amplitude (Table~\ref{tab:runs}), we provide two versions of the solutions with RVs, \emph{joint fits} and \emph{prior fits}; comparing them shows how much a solution depends on the way the RVs are used. In the joint fits, we model the light curves and the epoch velocities together, by adding the log-likelihood of the velocities (Eq.~\ref{eq:rv_lnl}) to Eq.~\ref{eq:lnp}. The RV curves (Eq.~\ref{eq:rv}) share $P$, $e$ and $\omega$ with the light curves, $t_0$ follows from the time of phase zero, and the semi-amplitudes follow from $\vec{\theta}$:
\begin{equation} \label{eq:semi_amplitudes}
    K_1 = \frac{q\, g_1 P \sin i}{2\pi \sqrt{1 - e^2}} \left( \frac{R_1}{a} \right)^2, \qquad K_2 = \frac{K_1}{q}.
\end{equation}
The velocities add only two parameters, the systemic velocity $\gamma$ and the jitter $\sigma_J$, and we integrate the posterior over both. We leave out epochs in which the Rossiter--McLaughlin effect or blended lines can distort the velocities (Table~\ref{tab:run_settings}). As the lines of an SB1 may belong to either star, we fit each SB1 twice, with the velocities assigned to the primary (\texttt{A1}) or to the secondary (\texttt{A2}).

In the prior fits, we model only the light curves, with Gaussian priors that approximate the posteriors of the RV fits (Sec.~\ref{sec:rvs}). For an SB1, the prior acts only on the semi-amplitude of the star whose lines were measured. We take this to be the star whose eclipse is closest in phase to the superior conjunction of the RV fit. For an SB2, it is a two-dimensional Gaussian in $(K_1, K_2)$, with a second one in $(e\cos\omega, e\sin\omega)$ where the RV orbit is eccentric.

\subsubsection{Optimization and Sampling}

An eclipse with few points often allows several solutions, and a simple optimizer may stop at the wrong one. OPT therefore searches for the maximum of $\ln p$ from many starting points, most of which are the models of a precomputed library whose light curves are closest to the observed one (Table~\ref{tab:run_settings}). For each starting point, we draw many models and refine the best of them with the Levenberg--Marquardt algorithm \citep{levenberg1944, marquardt1963}. We then continue with rounds of further fits, started around and between the best solutions found so far, until several rounds in a row bring no improvement. Besides the best solution, OPT keeps up to six clearly different ones.

For the runs without RVs, we also derive approximate 68\% and 95\% ranges from the OPT solutions, for $i$, $b$, $(R_1+R_2)/a$, $R_1/a$, $R_2/a$, $R_2/R_1$, $S_2/S_1$ and, on eccentric orbits, $e$, $e\cos\omega$ and $e\sin\omega$. We take all solutions found by OPT whose $\ln p$ is within 4 of the highest one, and approximate the posterior around each by a Gaussian: the faster $\ln p$ drops when a parameter moves away from its best value, the narrower the Gaussian. We then add up the Gaussians, each weighted by its height times its volume, and leave out the parts outside the training ranges or the region covered by the training set. The central 68\% and 95\% of this sum are the ranges. The best value of a parameter can lie outside its own range, mostly where it is at a limit, such as $i = \qty{90}{\degree}$. As we do not apply the limits on the masses, radii and $\logg_2$ here, we give no ranges for these quantities.

SAMPLE uses the MCMC algorithm of \texttt{emcee} \citep{emcee2019}, with walkers that start from the different solutions kept by OPT. In half of the steps, a walker moves along the difference between two other walkers \citep{terbraak2006}, which allows it to jump from one solution to another.

Unlike for the RV fits (Sec.~\ref{sec:rvs}), we do not judge convergence by the autocorrelation length $\tau$. A few poorly constrained, correlated parameters (most often $R_2/R_1$, $b$ and $q$) make it so long that an affordable chain spans only a few $\tau$, too few to measure it. Instead, we grade each fit by the split $\hat{R}$ \citep{gelman1992, vehtari2021}, which asks directly whether the walkers agree. After the burn-in, the chain of each walker is split into halves of $N$ steps, and $\hat{R}^2 = (N-1)/N + V_B/V_W$, where $V_B$ is the variance of the means of all halves and $V_W$ the mean variance within a half. $\hat{R} \approx 1$ when all halves sample the same distribution; it grows when walkers are stuck apart or still drift. The largest value over the parameters sets the grade (Table~\ref{tab:run_settings}).

\subsubsection{Formal Solution}

We provide the solutions of all runs, but recognize one as formal for each combination of data and period; with RVs, it is always a joint fit. We represent each run by the best model found in either stage and compare the runs by the Bayesian information criterion \citep[BIC;][]{schwarz1978}, which here includes the terms of the $\teff$ prior, or of the parallax, brightness and colors. For an SB1, two fits may leave out different epochs, so we compare them on the velocities that both have used, and first take the better of the two assignments. For each orbit, we then take the \texttt{T0\_flip} case only if its BIC is lower by more than 10, or by more than 5 where the RVs are fit as well. Finally, we compare the two orbits, each in the case chosen above, and take the eccentric one only if its BIC is lower by more than 5; for SB2s with $P < \qty{1}{\day}$, we always recommend the circular one.

Two flags mark the systems for which the data do not settle this choice. The orbit type is flagged if the BIC values of the two orbits differ by at most 5. The primary is flagged if those of the two cases differ by at most 10, if an eccentric solution has no detected second eclipse, or if the velocities of an SB2 leave a chance of more than 1\% that the other star is the more massive one.

\begin{table}[t!]
    \centering
    \footnotesize
    \setlength{\tabcolsep}{6pt}
    \caption{Options of the \phoebai runs. A run takes one option from each block and includes the systems that meet the conditions of all of them. \label{tab:runs}}
    \begin{tabular}{lll}
    \hline \hline
    Option & Name in the database & Systems \\
    \hline
    \multicolumn{3}{c}{\emph{Light curves}} \\
    $G$ & \texttt{single} & All \\
    $G$ + $\gbp$/$\grp$ & \texttt{multi} & $\gbp$ and/or $\grp$ that meet the criteria of CU7 \\
    \hline
    \multicolumn{3}{c}{\emph{Orbit}} \\
    Circular & \texttt{circ} & All \\
    Eccentric & \texttt{ecc} & $\mu < 0.763$ (Sec.~\ref{sec:morphology}) and $P > \qty{1}{\day}$; all in the SB2 runs \\
    \hline
    \multicolumn{3}{c}{\emph{RVs}} \\
    None & -- & All \\
    SB1, joint fit & \texttt{SB1\_fit\_\_A1}, \texttt{SB1\_fit\_\_A2} & SB1s whose $K$ is at least three times its uncertainty (Sec.~\ref{sec:validation_results}) \\
    SB1, prior fit & \texttt{SB1\_prior} & The same \\
    SB2, joint fit & \texttt{SB2\_fit} & All SB2s \\
    SB2, prior fit & \texttt{SB2\_prior} & All SB2s \\
    \hline
    \multicolumn{3}{c}{\emph{Period}} \\
    CU7 or Sec.~\ref{sec:ephemerides} (SB2s: RV fit) & -- & All \\
    Corrected & \texttt{P\_FIX} & Those with a corrected period; not in the SB2 runs or the prior fits \\
    \hline
    \multicolumn{3}{c}{\emph{Case (eclipse at phase zero)}} \\
    Standard & -- & All \\
    Other eclipse & \texttt{T0\_flip} & All, but not in the SB2 runs \\
    \hline
    \multicolumn{3}{c}{\emph{Temperatures and absolute scale}} \\
    Gaia $\teff$ & -- & All \\
    Parallax, brightness and colors & \texttt{PLX\_COLOR} & $\varpi_\mathrm{c}/\sigma_\varpi > 3$ (Sec.~\ref{sec:distances}), $\mathrm{RUWE} \leq 1.4$, magnitudes in $\gbp$ and $\grp$ \\
    \hline
    \end{tabular}
    \tablecomments{Systems without an entry in the DR4 source table (Sec.~\ref{sec:lc_dereddening}) are not fit. With \texttt{P\_FIX}, the joint fits include all SB1s, because the $K$ of the RV fit belongs to the uncorrected period. For a handful of SB1s (12) and SB2s (68), the runs are repeated at a corrected period (\texttt{P\_T0\_FIX}). The database keeps the two stages of a run separately, under the name of the stage followed by those of the options, e.g., \texttt{SAMPLE\_\_multi\_\_ecc\_\_SB1\_fit\_\_A1\_\_T0\_flip}.}
\end{table}

\begin{table}[t!]
    \centering
    \footnotesize
    \setlength{\tabcolsep}{4pt}
    \caption{Main settings of the \phoebai runs. \label{tab:run_settings}}
    \begin{tabular}{ll}
    \hline \hline
    Setting & \parbox[t]{0.62\linewidth}{Value\strut} \\
    \hline
    \multicolumn{2}{c}{\emph{Priors (both stages)}} \\
    Period & \parbox[t]{0.62\linewidth}{Gaussian, $\sigma_P$ from the frequency uncertainty (SB2: three times the uncertainty of the RV fit; \texttt{P\_FIX} and periods from OGLE: a phase shift of 0.005 over \qty{1900}{\day}), within $\pm 3\sigma_P$\strut} \\
    Time of phase zero & \parbox[t]{0.62\linewidth}{Gaussian, $\sigma = 0.025\,P$, within $\pm 0.1\,P$ (wider where it is uncertain); SB2: moved to the observed eclipse where the RV fit misses it\strut} \\
    $\teff$ & \parbox[t]{0.62\linewidth}{Gaussian, 10\%\strut} \\
    Noise floors and common scatter & \parbox[t]{0.62\linewidth}{Uniform in $\ln \epsilon_X$ and $\ln s$, from $-20$ to 0 (SAMPLE: integrated over $s \leq 0.2$)\strut} \\
    Systemic velocity, jitter & \parbox[t]{0.62\linewidth}{Uniform, the jitter from 0 to \qty{100}{\kilo\meter\per\second}\strut} \\
    \hline
    \multicolumn{2}{c}{\emph{RVs (joint fits)}} \\
    Epochs left out & \parbox[t]{0.62\linewidth}{Those within 0.05 of phases 0 and 0.5, i.e., around the eclipses of a circular orbit (Rossiter--McLaughlin effect), and double-lined ones whose two velocities differ by less than \qty{40}{\kilo\meter\per\second} (blended lines)\strut} \\
    Components not identified (Sec.~\ref{sec:rvcond}) & \parbox[t]{0.62\linewidth}{The higher velocity goes to the star that recedes in the model\strut} \\
    \hline
    \multicolumn{2}{c}{\emph{OPT}} \\
    Starting points & \parbox[t]{0.62\linewidth}{12 for $P \leq \qty{10}{\day}$, rising to 24 at $P \approx \qty{40}{\day}$; two thirds from the library, the others random; with several passbands, also the solutions found with $G$ alone\strut} \\
    Library & \parbox[t]{0.62\linewidth}{\num{100000} (circular) or \num{200000} (eccentric) light curves per network\strut} \\
    Models drawn per starting point & \parbox[t]{0.62\linewidth}{32 (circular), 48 (eccentric) per free parameter; the best 8 are fit\strut} \\
    Further rounds & \parbox[t]{0.62\linewidth}{16 fits each, until 5--12 (circular) or 8--12 (eccentric) rounds bring no improvement\strut} \\
    Other solutions kept & \parbox[t]{0.62\linewidth}{Those whose $-2\ln p$ is higher than that of the best one by at most 25\strut} \\
    \hline
    \multicolumn{2}{c}{\emph{SAMPLE}} \\
    Walkers & \parbox[t]{0.62\linewidth}{64\strut} \\
    Steps & \parbox[t]{0.62\linewidth}{12,000 (circular), 20,000 (eccentric, SB1, SB2)\strut} \\
    Burn-in & \parbox[t]{0.62\linewidth}{First half of the chain; walkers stuck at a much lower $\ln p$ (at most 25\%) are left out as well\strut} \\
    Grade & \parbox[t]{0.62\linewidth}{$\hat{R} \le 1.10$ good, $\le 1.60$ approximate, otherwise high $\hat{R}$\strut} \\
    \hline
    \end{tabular}
    \tablecomments{Systems without a Gaia $\teff$ are fit with the $\teff$ from their dereddened colors (Sec.~\ref{sec:lc_dereddening}) and a width of 20\%, or, where they have no colors, without this prior. To allow for outliers, the prior on $\teff$ has a second Gaussian (width 40\%, weight 5\%) for systems with $(R_1+R_2)/a \leq 0.35$ in a preliminary circular fit. The likelihood of the parallax, brightness and colors, whose uncertainties include those of the extinction and $\abun$, also has one (weight 10\%). SAMPLE leaves out a $\gbp$ or $\grp$ light curve that does not vary like that in $G$.}
\end{table}

\section{Validation}

Before we can deploy the pipeline described above on Gaia DR4 data, we need to validate its performance on a test sample. We use \phoebe (cf.~Sec.~\ref{sec:phoebe}) to generate observables from known parameters, compute them at the epochs of real Gaia EBs, and apply a realistic noise model that accurately represents statistical properties of the conditioned data (cf.~Secs.~\ref{sec:photcond} and \ref{sec:rvcond}).

\subsection{Construction of Synthetic Light Curves} \label{sec:mock}

To generate a mock data set, we create \num{10000} detached EBs, each modeled on a real Gaia EB, hereafter its \textsl{template}. As the true parameters of a template are not known, we take those of the mock system from the 10\% of the training systems that were held out for validation (Sec.~\ref{sec:phoebai}): among the systems most similar to the template in period, separation, durations and depths of the eclipses, $\teff$ and absolute magnitude, we pick one at random. In this way, the light curves resemble those of real EBs, while their parameters are known, lie within the training ranges (Table~\ref{tab:training_setup}), and were never seen by the networks. Because the many faint EBs with short periods would dominate a random selection, we select the \num{6000} templates without RVs evenly in magnitude ($11 < G < 20.5$) and with an increased share of long periods. Each mock system is assigned a weight that restores the proportions of the real detached EBs in magnitude, period and orbit type; the weighted mock data set then also reproduces their number of epochs and parallax precision.

Each mock system adopts the epochs of its template in all three passbands, along with its $G$ magnitude, extinction, and parallax uncertainty. The mock light curves thus follow the scanning law and have the gaps of real data, but contain none of the variability of the template. The eclipses are placed at a random time; we only require that they leave a detectable signal, with at least two $G$ epochs in the deeper eclipse and one in the other. We then compute the fluxes with \phoebe directly at these epochs, using the same model as for the training sets.

For the other \num{4000} systems, we choose templates with RVs, which are generally brighter, and match the RV semi-amplitudes as well where they are significant. We compute the flux-weighted RVs of both stars at the RV epochs of the template and add noise at the level that we find for it, including the jitter (Sec.~\ref{sec:rvs}). The systems with SB2 templates are treated like the real SB2s, and their ephemerides come from repeating the fits of Sec.~\ref{sec:rvs} on the mock velocities. For the others (SB1s), we keep only the velocities of the star that is brighter in $\grp$. In most real SB1s, however, the semi-amplitude is not significant. One possible reason is that Gaia measures the lines of one star in some transits and those of the other in the rest; to test this case, we include \num{1137} SB1s in which we let the velocities alternate between the two stars.

As \phoebai also relies on values from the Gaia catalog, we construct these as well, once the noise has been added (Table~\ref{tab:mock}). The Gaia $\teff$ is the flux-weighted mean of the two stars (Sec.~\ref{sec:phoebai_runs}), with errors that we draw from those of the Gaia $\teff$ of well-studied binaries \citep{southworth2015}. We also rank the mock EBs and identify valid $\gbp$ and $\grp$ light curves in the same way as CU7 \citep[][Sections~15.9.2 and 15.9.4]{2026gdr4.reptE..15A}, and draw new noise for the 5\% of systems that would not pass its quality limit ($\texttt{global\_ranking} > 0.42$).

In addition to this realistic mock data set, we also prepare a noiseless variant of \num{4000} of its systems, hereafter the ideal data set (Table~\ref{tab:mock}). Their light curves cover the whole orbit in all three passbands, and all catalog values are exact. As the velocities of both stars are known as well, we can fit every system without RVs, as an SB1, and as an SB2, and see how much information the velocities add and how far they break the degeneracies. In the fits with RVs, we take the primary as known. When a fit to such data deviates from the true parameters, the cause can only be \phoebai itself, i.e., the accuracy of its networks or the optimization, or a true parameter degeneracy (due to correlations between the parameters and the nonlinearity of the model). The ideal data set therefore provides the best attainable result, and its comparison with the realistic one tells us how much is lost to the sparse sampling, the noise, and the systematic errors and bias in the adopted catalog values. It cannot, however, test the uncertainties of the parameters, because these depend on the noise. In Sec.~\ref{sec:validation_results}, we first fit the ideal data set to test whether \phoebai finds the true solution, and then fit the realistic one to determine how accurate the parameters are with Gaia data and whether their uncertainties are realistic.

\begin{table}[t!]
    \centering
    \footnotesize
    \setlength{\tabcolsep}{4pt}
    \caption{The realistic and the ideal mock data set. \label{tab:mock}}
    \begin{tabular}{lll}
    \hline \hline
     & Realistic & Ideal \\
    \hline
    Systems, circular / eccentric & \num{5550} / \num{4450} & \num{2000} / \num{2000} \\
    Light curve epochs & Those of the template, 90 in $G$ (median) & 501, equally spaced in phase \\
    Photometric noise & Sec.~\ref{sec:noise_model} & None (uncertainties of 0.1\%) \\
    Passbands & $G$; also $\gbp$ for 66\% and $\grp$ for 70\% & $G$, $\gbp$ and $\grp$ \\
    Extinction & Catalog value with the errors of the dust maps & None \\
    Parallax & Error drawn from the uncertainty of the template & Exact \\
    Period & Error drawn from the CU7 uncertainty (SB2s: from the RV fit) & Exact \\
    Phase zero & Deeper eclipse in noisy $G$ data (SB2s: from the RV fit), & Deeper eclipse, exact \\
     & that of the primary for 70\% & \\
    $\teff$ & Typically off by 4\% & Exact \\
    $\abun$ & Error of \qty{0.25}{\dex}; the wrong network for 50\% & Exact \\
    RVs & \num{1200} SB2, \num{2800} SB1, \num{6000} without & Both stars, uncertainties of 0.2\% of $K$ \\
    Orbit type in the fits & Circular; also eccentric for $P > \qty{1}{\day}$ and in all SB2 runs & The true one \\
    \hline
    \end{tabular}
\end{table}

\subsection{Construction of the Noise Model}\label{sec:noise_model}

To keep the noise model as realistic and as free from assumptions as possible, we derive it from real Gaia DR4 epoch photometry of constant stars. From a parent sample of 1 million sources that Gaia classifies as non-variable, we draw $\unsim\num{19000}$ stars, up to 800 per 0.5-mag bin across $6 < G < 21.5$; we refer to this set as the noise characterization sample. For each star, transit and passband we tabulate the deviation from the star's mean flux in units of its uncertainty, and the quoted uncertainty relative to the typical value at that magnitude. This retains the non-Gaussian tails, the star-to-star differences in noise level, and the relation between residuals and their quoted uncertainties.

For each mock EB (Sec.~\ref{sec:mock}) we draw one star of similar $G$ magnitude from the noise characterization sample. Each point of the light curve has its noise scaled to its own magnitude in each passband, so that points in eclipse receive the noise appropriate for their depth. The noisy light curves are then passed through the same outlier rejection as the observed data (Sec.~\ref{sec:photcond}), which removes $\unsim3\%$ of the points in $G$ and $\unsim9\%$ in $\gbp$ and $\grp$.

We validate the noise model against observed EBs. Where photometric noise dominates, the predicted and observed scatter in $\gbp$ and $\grp$ agree to within $\unsim10\%$. Bright EBs, however, scatter more than constant stars: for well-detached systems with $15 < G < 17$, the out-of-eclipse scatter in $G$ is $\unsim30\%$ larger. The excess is correlated between the passbands and has a similar amplitude in all three ($\gbp/G = 1.06 \pm 0.03$, $\grp/G = 0.90 \pm 0.03$), which points to intrinsic variability, such as photospheric activity, rather than to the instrument. We therefore add it as a separate term, common to the three passbands. Its amplitude is drawn for each mock EB from a log-normal distribution that depends on $G$ and $(R_1+R_2)/a$, fit to the out-of-eclipse scatter of $\unsim\num{9000}$ observed EBs; the median rises from 1.2\,mmag at $G = 11$ to 6\,mmag at $G = 19$ for $(R_1+R_2)/a = 0.2$, and from 3 to 13\,mmag for $(R_1+R_2)/a = 0.5$. The variability is correlated in time: about three quarters of its variance persists for months, nearly half of which is modulated with the orbital period, as expected from spots, and most of the rest changes within hours.

Once the noise model has been applied to the mock data, the resulting Gaia-like light curves are passed to \phoebaints.

\subsection{Validation Results} \label{sec:validation_results}

We now fit both mock data sets and compare the solutions with the true parameters. For each system we take the recommended solution (Sec.~\ref{sec:phoebai_runs}) from both stages: the best model of OPT, and the best posterior sample of SAMPLE with the posterior ranges as its uncertainty. All solutions with RVs in this section are joint fits. Where a solution exchanges the two stars, we exchange them back before the comparison and count these cases separately. As some solutions can be far off, we measure the accuracy by the median absolute difference between the recovered and the true values, hereafter the typical error (Table~\ref{tab:validation}).

\begin{figure*}[t!]
    \centering
    \includegraphics[width=\textwidth]{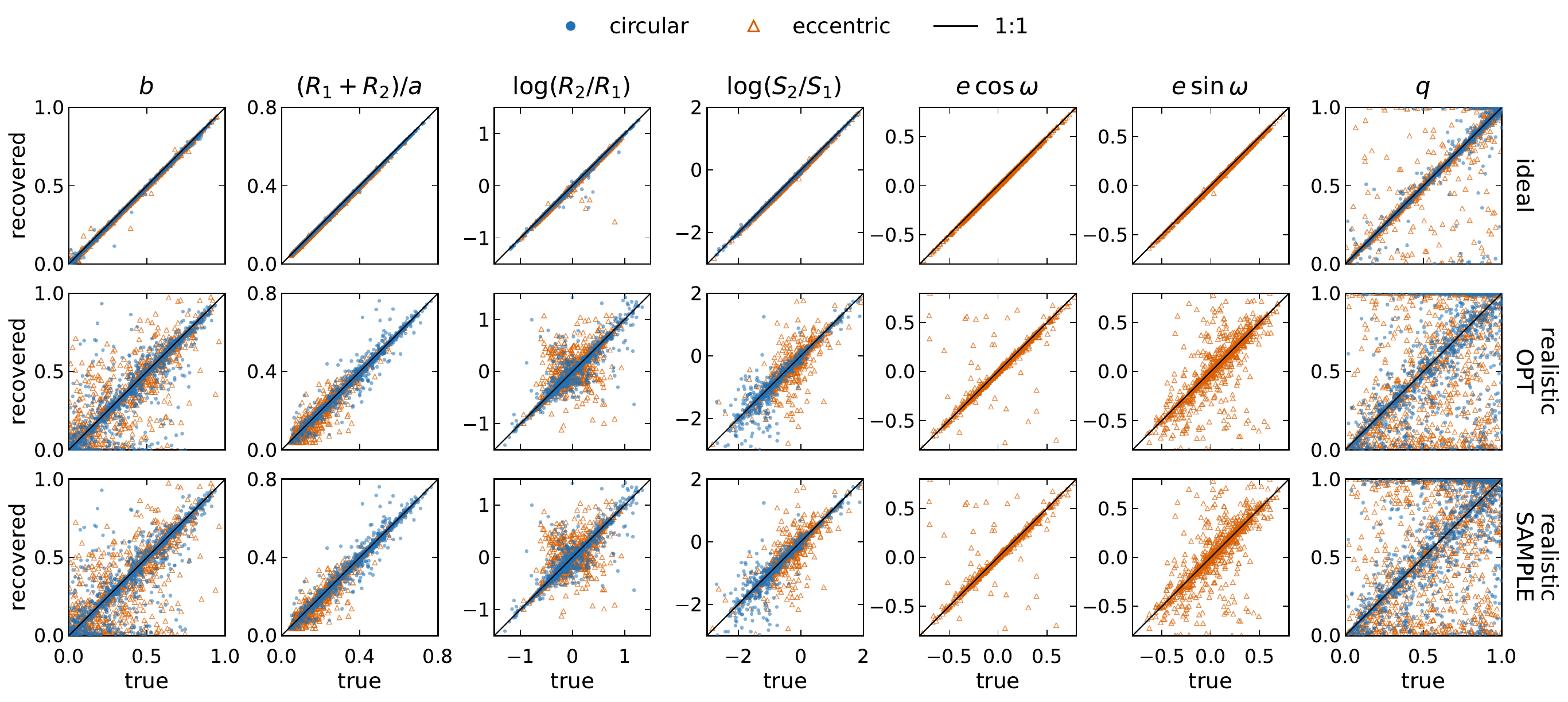}
    \caption{Recovered versus true parameters for the ideal data set (top; $G$ alone, SAMPLE), and for the OPT (middle) and SAMPLE (bottom) solutions of the realistic data set (all valid passbands), fit without RVs. Each row shows \num{1000} randomly drawn systems on circular (blue dots) and \num{1000} on eccentric orbits (orange triangles) whose orbit type was recovered; the middle and bottom rows show the same systems. $e\cos\omega$ and $e\sin\omega$ are shown only for eccentric orbits, and $q$ is the ratio of the lower to the higher mass.}
    \label{fig:mock_lc}
\end{figure*}

The ideal data set shows what \phoebai can achieve when the data are nearly perfect. The $G$ light curves alone return every parameter that shapes them almost exactly (Fig.~\ref{fig:mock_lc}, top), on eccentric orbits as well as on circular ones. In only 1\% of the systems is $R_2/R_1$ or $S_2/S_1$ off by more than \qty{0.1}{\dex}, mostly because the eclipses are grazing and constrain the ratio of the radii only weakly, or because one star is so much fainter than its companion that its eclipse is less than 0.1\% deep. Even the mass ratio is recovered well in close systems, where tides distort the stars. What a perfect light curve often cannot tell, however, is which star is the primary: for a third of the systems in $G$, and for a fifth in three passbands, the solution with the two stars exchanged fits equally well ($|\Delta\mathrm{BIC}| \leq 10$). We obtain the masses and radii from the parallax, brightness and colors (the \texttt{PLX\_COLOR} runs of Sec.~\ref{sec:phoebai_runs}) or from the RVs, for which the velocities of only one star are already sufficient.

In the realistic data set, the parameters still follow their true values without a systematic offset, but with a much larger scatter (Fig.~\ref{fig:mock_lc}). OPT and SAMPLE recover them equally well: their typical errors agree to within 7\% for every parameter in Table~\ref{tab:validation}, so we quote those of SAMPLE. We also find that these errors are set by the data and not by the fit, because only 7 of the \num{12112} OPT solutions with the right orbit type and primary fit the data clearly worse than the true parameters do ($\Delta\chi^2 > 10$). On eccentric orbits, the errors of the parameters that shape the eclipses are two to three times as large as on circular ones. The band at $q = 1$ in Fig.~\ref{fig:mock_lc} is not real; the fit often ends at this limit where the light curve hardly constrains $q$, or where the wrong star is taken as the primary.

\begin{figure*}[t!]
    \centering
    \includegraphics[width=\textwidth]{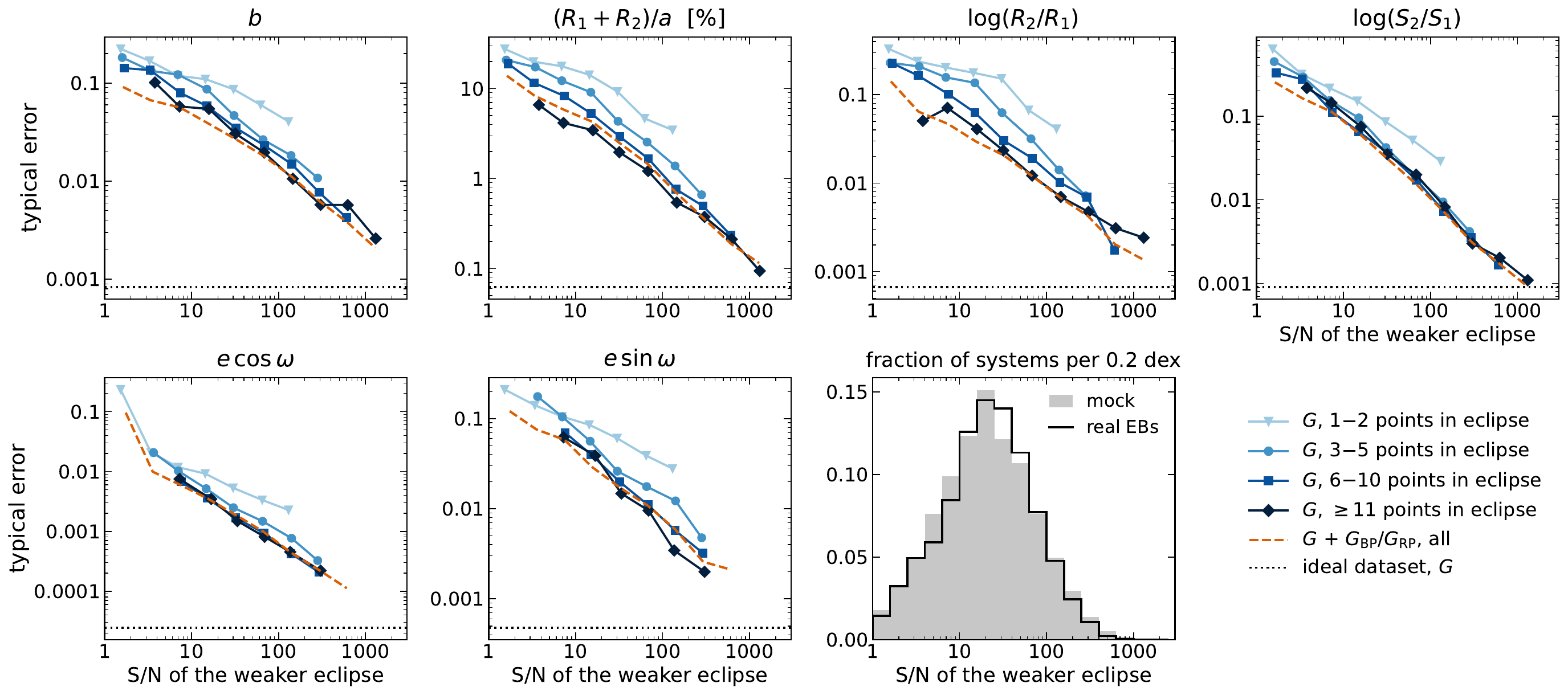}
    \caption{Typical errors in the realistic data set as a function of the S/N of the weaker eclipse, for $G$ light curves with different numbers of points in that eclipse (blue) and for all systems fit with additional passbands (orange). The dotted lines mark the typical errors in the ideal data set. The histogram compares the S/N of the weighted mock systems with that of \num{30000} randomly drawn real detached and semi-detached EBs, estimated from their light curves with the eclipse phases and durations of CU7; 5\% and 7\% of them, respectively, have $\mathrm{S/N} < 1$.}
    \label{fig:mock_quality}
\end{figure*}

How accurately we recover a system depends mainly on two properties of its light curve (Fig.~\ref{fig:mock_quality}). The first is the S/N of the weaker eclipse, $[\sum_t (\Delta F_t/\sigma_t)^2]^{1/2}$, where the sum runs over the $G$ points in the eclipse, $\Delta F_t$ is the flux missing at each of them, and $\sigma_t$ is its uncertainty, scaled to the observed scatter of the light curve. Above $\mathrm{S/N} \approx 10$, the typical errors of $S_2/S_1$ and $e\cos\omega$ scale roughly as $(\mathrm{S/N})^{-1}$, those of $(R_1+R_2)/a$, $R_2/R_1$, and $e\sin\omega$ as $(\mathrm{S/N})^{-0.8}$, and those of $b$ as $(\mathrm{S/N})^{-0.7}$. The second is the number of points in the eclipse. As $(R_1+R_2)/a$ and $R_2/R_1$ are measured from the shape of the eclipses, they profit most from additional points: at the same S/N, they are two to three times as accurate with more than ten points as with three to five. In contrast, $S_2/S_1$ follows from the depths of the eclipses, for which three points are already enough. The weighted mock systems have nearly the same distribution of S/N as the real detached and semi-detached EBs.

The light curve also has to decide between a circular and an eccentric orbit, and to show which star is the primary. We find the right orbit type for 94\% of the systems and the right primary for 75\%; for the brighter systems with valid $\gbp$ or $\grp$, these fractions are 97\% and 80\%. The two flags of Sec.~\ref{sec:phoebai_runs} mark nearly all wrong choices, as only 0.4\% of the solutions are wrong without a flag. However, they mark 82\% of all solutions (66\% of those with valid $\gbp$ or $\grp$), and two thirds of these are right.

We also test whether the uncertainties are realistic. For SAMPLE this is the case: where the orbit type and the primary are right, the 68\% and 95\% ranges contain the true values as expected. Over all solutions the fractions are slightly lower (Table~\ref{tab:validation}), because a solution with the wrong orbit type or primary often misses the true values. Chains with $\hat{R} > 1.6$ are only slightly worse than the others and thus remain useful. The approximate ranges of OPT (Sec.~\ref{sec:phoebai_runs}) are slightly inferior: for the fits to the light curves alone, again with the right orbit type and primary, they contain 66\% and 92\% of the true values, compared to 68\% and 94\% for SAMPLE. In \num{682657} solutions of real EBs, the 68\% ranges of OPT are typically as wide as those of SAMPLE, and 85\% of them agree to within a factor of two. The least reliable are those of $e\cos\omega$, 18\% of which are more than three times too narrow. We therefore use the ranges of SAMPLE wherever they are available.

\begin{figure*}[t!]
    \centering
    \includegraphics[width=\textwidth]{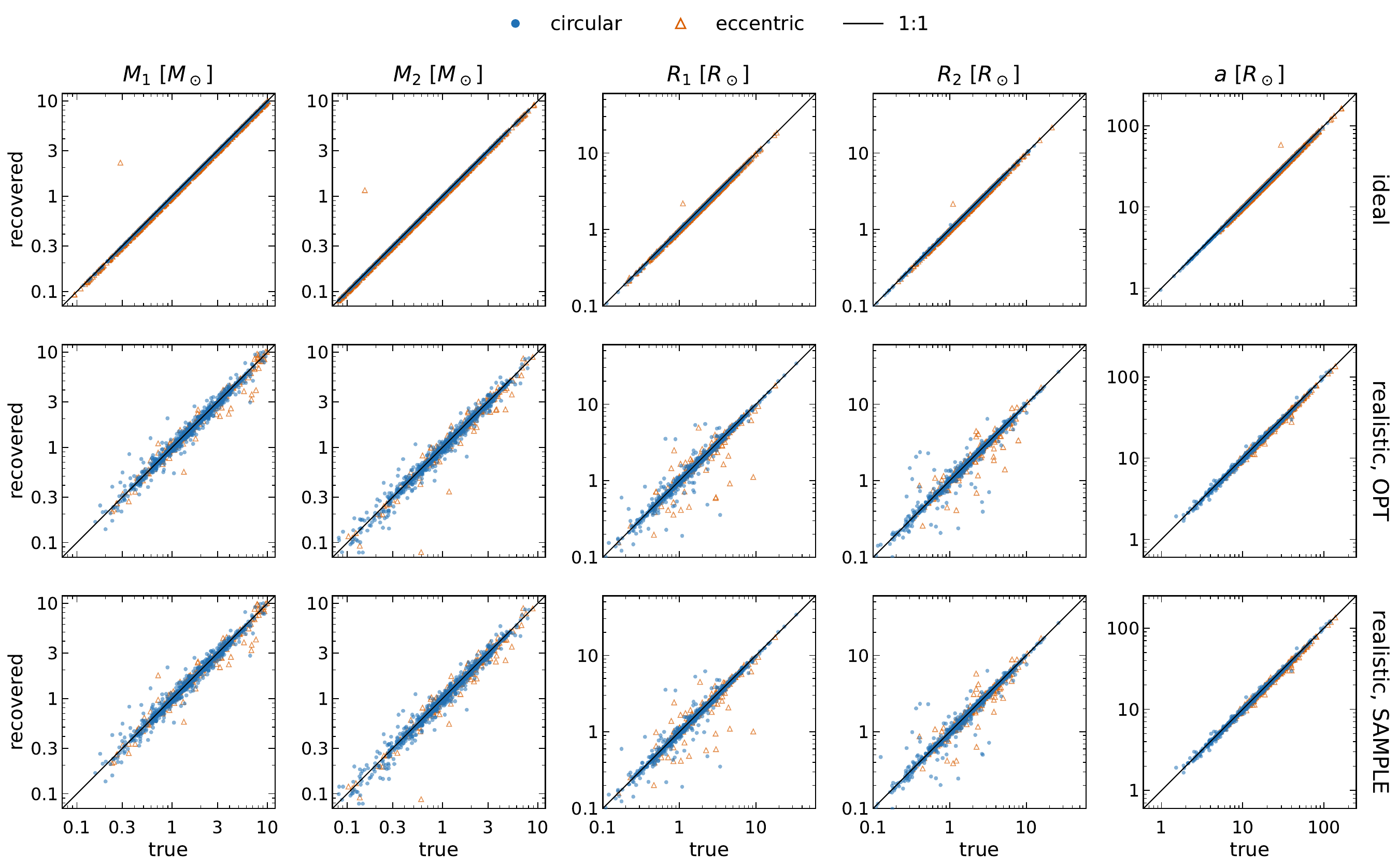}
    \caption{As Fig.~\ref{fig:mock_lc}, for the masses, radii and semimajor axes of systems fit together with the RVs of both stars: \num{1200} systems from the ideal data set (top; three passbands, SAMPLE), and all \num{1200} SB2s of the realistic data set (middle and bottom). The outlier in the top row is one of two failed fits among the \num{4000} ideal ones.}
    \label{fig:mock_sb2}
\end{figure*}

\begin{figure}[t!]
    \centering
    \includegraphics[width=0.62\textwidth]{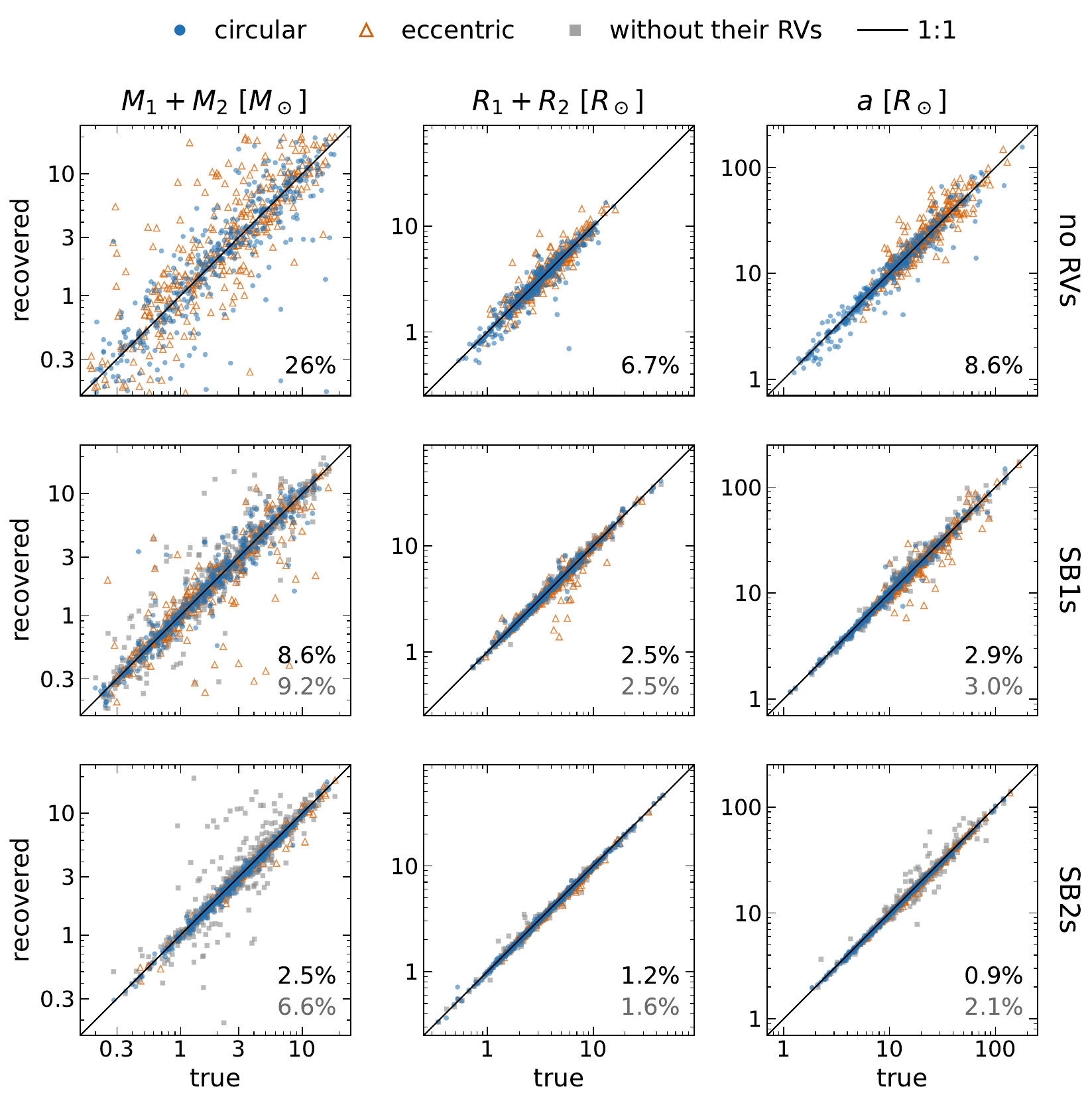}
    \caption{Recovered versus true total masses, sums of the radii and semimajor axes in the SAMPLE solutions of the realistic data set that use the parallax, brightness and colors, with all valid passbands: systems without RVs (top), and SB1s with a semi-amplitude of at least three times its uncertainty (middle) and SB2s (bottom), both fit with their RVs. Each row shows 750 randomly drawn systems. The gray squares are the same SB1s and SB2s fit without their RVs. The numbers are the typical errors of all \num{3571}, \num{1218} and \num{790} systems, respectively, in gray without their RVs.}
    \label{fig:mock_plx}
\end{figure}

The absolute parameters need an external scale. The RVs of both stars provide it and, for 95\% of the systems, also tell which star is the primary, so we recover the masses and radii best where we fit these RVs (Fig.~\ref{fig:mock_sb2}). Without RVs, we can take the scale from the parallax, brightness and colors. The sums of the masses and radii (Fig.~\ref{fig:mock_plx}) are then more accurate than the values of the individual stars, because they depend only weakly on $q$ and $R_2/R_1$.

The RVs of only one star help most where a good parallax is missing: they reduce the typical error of $M_1$ from 92\% to 26\% where the semi-amplitude exceeds five times its uncertainty. Together with a parallax, they hardly improve the sums (Fig.~\ref{fig:mock_plx}, middle); these are more accurate for the SB1s than for the systems without RVs mainly because the parallaxes of the SB1s are more precise. The RVs even do harm where they alternate between the two stars (Sec.~\ref{sec:mock}): without a parallax, a third of the values of $M_1$ are then wrong by more than $5\sigma$. As most of these systems have a small semi-amplitude, we do not fit the RVs of SB1s where it is below three times its uncertainty (for the exception with corrected periods, see Table~\ref{tab:runs}).

As the mock light curves come from the same model as the training sets, they test the fit but not the physics of the model. Real EBs can also have spots or a third star, their periods can be wrong, and in SB1s the lines of the two stars can blend, which lowers the measured semi-amplitude and with it the masses. The errors of real EBs can therefore be larger. We test this with 1896 real SB2s whose $M_1$ is known to better than 20\%. In their SAMPLE solutions, the total masses from the parallax, brightness and colors typically differ by 11\% from those from the RVs, compared to 8\% for the mock SB2s, although we left out the 8\% of the systems whose brightness and colors disagree with the fit.

We also tested the effect of a third star, whose light our fits neglect (Sec.~\ref{sec:phoebai_runs}). We added third light to the model light curves of 512 detached and semi-detached EBs and fit them again. If it contributes 10\% of the light, the fits still reproduce the light curves to better than \qty{1}{\mmag} (rms), so they do not reveal it. $R_2/R_1$ is typically 5\% too small and the inclination $\unsim\qty{1}{\degree}$ too low, while $(R_1+R_2)/a$ and $T_2/T_1$ change by only 0.2\%. These shifts are roughly proportional to the third light.

In summary, the ideal data set shows that our analysis of detached EBs is not limited by the networks or the fit: from nearly noiseless observables without any additional variability, \phoebai recovers highly accurate parameters, including the absolute ones once RVs or an exact parallax, brightness and colors are added. For real data, the accuracy therefore depends mostly on the quality of the data and on the observables that we fit. If a system is truly a detached EB and its period is close to the true one, we expect \phoebai to provide its parameters with typical errors close to those in Table~\ref{tab:validation}. For the mixture of real EBs (the weights of Sec.~\ref{sec:mock}), which are on average fainter than the mock systems, the errors of the fits without RVs are up to twice as large, except those in $(R_1+R_2)/a$ and $\teff$, which hardly change.

\begin{table}[t!]
    \centering
    \footnotesize
    \setlength{\tabcolsep}{6pt}
    \caption{Typical errors of the SAMPLE solutions of the mock data sets, and percentages of the systems whose true value lies within the 68\% / 95\% posterior range. \label{tab:validation}}
    \begin{tabular}{lrrcrc}
    \hline \hline
     & Ideal & \multicolumn{2}{c}{Realistic, $G$} & \multicolumn{2}{c}{Realistic, $G$ + $\gbp$/$\grp$} \\
    Parameter & error & error & 68\% / 95\% & error & 68\% / 95\% \\
    \hline
    \multicolumn{6}{c}{\emph{Light curves and Gaia $\teff$}} \\
    $b$ & 0.0008 & 0.038 & 65 / 92 & 0.018 & 64 / 91 \\
    $(R_1+R_2)/a$ & 0.06\% & 3.0\% & 65 / 91 & 1.4\% & 64 / 90 \\
    $\log(R_2/R_1)$ & 0.0007 & 0.044 & 62 / 88 & 0.015 & 62 / 89 \\
    $\log(S_2/S_1)$ & 0.0009 & 0.041 & 62 / 89 & 0.019 & 62 / 90 \\
    $e\cos\omega$ & 0.00002 & 0.0024 & 65 / 92 & 0.0013 & 64 / 92 \\
    $e\sin\omega$ & 0.0005 & 0.025 & 62 / 90 & 0.013 & 62 / 90 \\
    $i$ & \ang{0.02} & \ang{0.8} & 65 / 92 & \ang{0.4} & 64 / 91 \\
    $q$ & 1.1\% & 28\% & 66 / 94 & 15\% & 66 / 93 \\
    $T_{\mathrm{eff},1}$ & 0.8\% & 5.7\% & 72 / 93 & 4.2\% & 71 / 93 \\
    $T_{\mathrm{eff},2}$ & 0.7\% & 5.7\% & 68 / 92 & 4.0\% & 68 / 93 \\
    \hline
    \multicolumn{6}{c}{\emph{With parallax, brightness and colors}} \\
    $T_{\mathrm{eff},1}$ & 0.10\% & 3.4\% & 67 / 92 & 2.5\% & 69 / 93 \\
    $M_1$ & 0.8\% & 24\% & 63 / 87 & 18\% & 65 / 88 \\
    $M_2$ & 1.0\% & 26\% & 65 / 91 & 20\% & 67 / 92 \\
    $R_1$ & 0.2\% & 7.5\% & 67 / 91 & 4.7\% & 71 / 94 \\
    $R_2$ & 0.2\% & 7.6\% & 67 / 92 & 5.0\% & 71 / 94 \\
    \hline
    \multicolumn{6}{c}{\emph{With the RVs of both stars}} \\
    $M_1$ & 0.02\% & 3.5\% & 66 / 93 & 3.4\% & 65 / 93 \\
    $M_2$ & 0.02\% & 3.8\% & 65 / 94 & 3.9\% & 65 / 94 \\
    $R_1$ & 0.06\% & 3.3\% & 67 / 93 & 2.6\% & 64 / 93 \\
    $R_2$ & 0.06\% & 3.3\% & 66 / 94 & 2.6\% & 65 / 92 \\
    $a$ & 0.01\% & 1.1\% & 66 / 94 & 1.2\% & 65 / 94 \\
    \hline
    \end{tabular}
    \tablecomments{Every mock system counts equally. Ideal: \num{4000} systems, fit in $G$ in the first block and in three passbands otherwise. Realistic, in $G$ and with $\gbp$ or $\grp$ (the brighter systems): \num{10000} and \num{7293} systems in the first block, \num{6473} and \num{5494} with parallax, brightness and colors, \num{1200} and \num{1147} SB2s. $e\cos\omega$ and $e\sin\omega$ are for eccentric systems with an eccentric solution, and the ranges of $q$ for systems with the right primary.}
\end{table}

\section{Results} \label{sec:results}

In this section we present the database content and several preliminary analyses that demonstrate the power of Gaia data. We by no means aim to be exhaustive or detailed in these early analyses; rather, this section provides a glimpse into the scientific discoveries that await, and we defer in-depth exploration to the community and to our own follow-up papers.

\subsection{Database Content} \label{sec:database}

All runs described in Sec.~\ref{sec:phoebai_runs} are ingested into the online API-enabled database available at \url{https://gaiaEBs.villanova.edu}, alongside the tables they were derived from. Table~\ref{tab:database} summarizes its content.

The catalog lists all EB candidates of Sec.~\ref{sec:candidates}. Each EB has an internal identifier, which does not change between Gaia data releases; its DR4 source id is an attribute by which it can be looked up. For each EB, the database gives its position and $G$ magnitude, the adopted ephemeris, the morphology parameter and class (Sec.~\ref{sec:morphology}), and its disposition: candidate, confirmed, or false positive. The disposition is kept in a log so that each entry records who changed it, when, and why. All EBs enter the catalog as candidates.

The database also serves the data: the $G$, $\gbp$ and $\grp$ light curves that \phoebai was fit to, Gaia's epoch radial velocities of $\unsim\num{200000}$ EBs and, for $\unsim\num{4000}$ double-lined systems, the velocities sorted by component, together with the Keplerian orbits fit to them (Sec.~\ref{sec:rvs}). Light curves can be retrieved as published, in magnitudes, or as fluxes, dereddened (Sec.~\ref{sec:lc_dereddening}) and folded on any ephemeris; these are computed on request rather than stored. All times are given in the Gaia system, BJD(TCB)$\,-\,2455197.5$. The database also holds Gaia's own tables of the EBs and the tables derived in this paper (ephemerides, morphology and dereddening), with the units and descriptions of all their columns.

\begin{figure*}[t!]
    \centering
    \includegraphics[width=\textwidth]{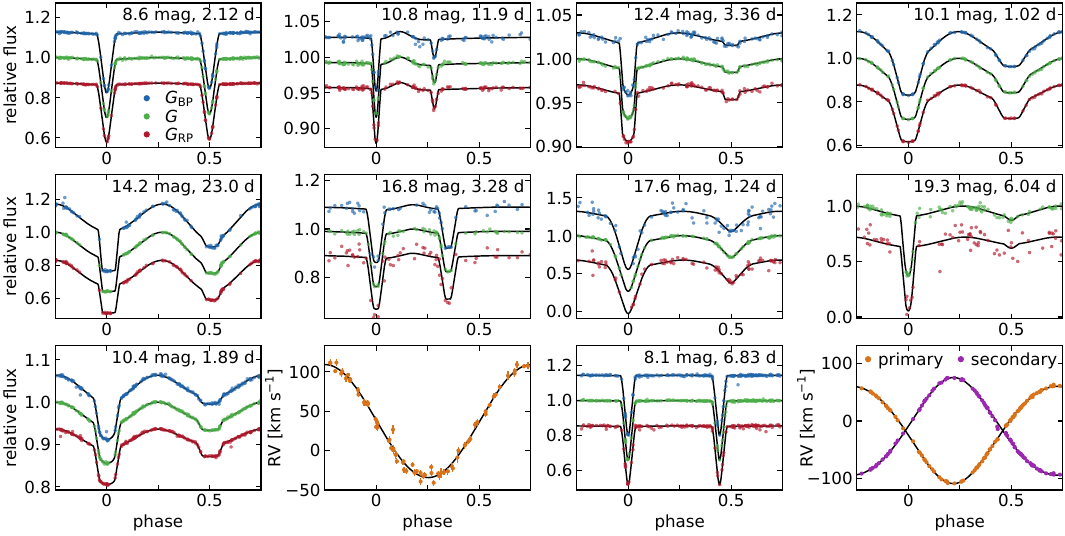}
    \caption{Phased $\gbp$ (blue), $G$ (green) and $\grp$ (red) light curves of ten EBs with their best-fit \phoebai models (black). Each panel gives the $G$ magnitude and the period. The orbits with periods of 11.9, 3.28 and \qty{6.83}{\day} are eccentric. The bottom row shows an SB1 (left) and an SB2 (right) with their RVs, which were fit together with the light curves. The $\gbp$ and $\grp$ light curves are shifted vertically for legibility.}
    \label{fig:lc_showcase}
\end{figure*}

Each \phoebai solution is stored with all its parameters and their uncertainties, its fit statistics and its flags, and is linked to the run it comes from, which records the data, the orbit, the case and the \phoebai version. The SAMPLE solutions also keep 200 samples of the posterior, chosen to represent the full chain, so that the correlations between the parameters are preserved; the full chains are archived with the run files. The light curves of any solution are computed on request with \phoebai (Sec.~\ref{sec:phoebai}), and its radial velocities are computed dynamically from its orbit, so both can be compared with the data. Fig.~\ref{fig:lc_showcase} shows ten representative examples of \phoebai fits to the Gaia data. For the SAMPLE solutions, the median and the $1\sigma$ and $2\sigma$ ranges of all their samples are shown. The database lists the solutions by the data they were fit to, and within each data type by the BIC of the best posterior sample.

\begin{figure*}[t!]
    \centering
    \includegraphics[width=\textwidth]{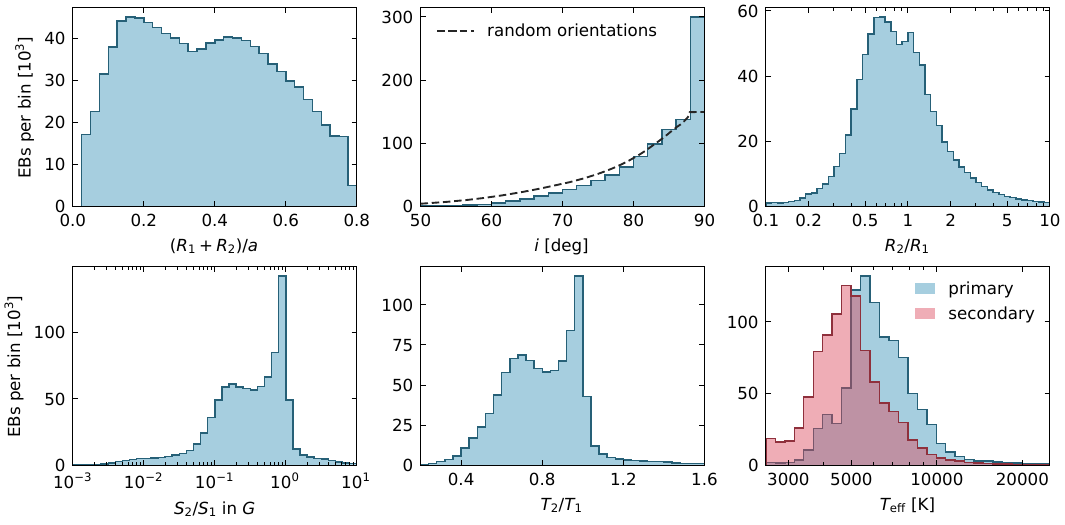}
    \caption{Distributions of the main parameters of the detached and semi-detached EBs ($\mu < 0.763$), from the recommended light curve solution of each (Sec.~\ref{sec:phoebai_runs}): the sum of the fractional radii, the inclination, the ratio of the radii, the surface brightness ratio in $G$, the temperature ratio, and the effective temperatures. The primary is the more massive star. The dashed line shows the inclinations expected for randomly oriented orbits, with $\cos i$ uniform between 0 and $(R_1+R_2)/a$. The peak at $i = \qty{90}{\degree}$ consists of fits at this limit, where the light curve hardly depends on the inclination.}
    \label{fig:parameters}
\end{figure*}

The database holds \phoebai solutions for all 1+ million detached and semi-detached EBs of our sample ($\mu < 0.763$). For each run, it keeps the best fit of OPT and the posterior samples of SAMPLE. Of these EBs, $\unsim\num{387000}$ have solutions that include $\gbp$ or $\grp$, $\unsim\num{215000}$ of them in all three passbands; $\unsim\num{23700}$ have solutions fit together with SB1 radial velocities, and $\unsim\num{2500}$ with SB2 radial velocities (Sec.~\ref{sec:sb2s}). The SB2 solutions are few, but they are the best constrained and most valuable ones in the database. Fig.~\ref{fig:parameters} shows the distributions of the main parameters. The sum of the fractional radii has two broad peaks, near 0.15 and 0.45. In the wider systems, with $(R_1+R_2)/a < 0.35$, the two stars are more often alike, which aligns with the narrow peaks near unity in $S_2/S_1$ and $T_2/T_1$. In half of the closer systems, the secondary is 20--45\% cooler than the primary, which gives the broad peaks near $S_2/S_1 = 0.2$ and $T_2/T_1 = 0.7$; nearly two thirds of these secondaries fill more than 90\% of their Roche lobes, as expected for semi-detached binaries after mass transfer. The secondary is the larger star in 37\% of the solutions; most of these secondaries are close to filling their Roche lobes. In most of the wider systems the two radii again agree within the uncertainty. The distribution of inclinations from \qty{78}{\degree} to \qty{88}{\degree} corresponds to randomly oriented orbits (dashed line); at lower inclinations there are fewer systems than expected, because grazing eclipses are shallow and easily missed. Most primaries are F to K stars, and most secondaries are G to M stars.

\begin{table}[t!]
    \centering
    \caption{Contents of the initial (v1) version of the \texttt{gaiaEBs} database. \label{tab:database}}
    \begin{tabular}{lr}
    \hline \hline
    Content & Number \\
    \hline
    EBs & \num{3103802} \\
    \quad with \phoebai solutions ($\mu < 0.763$) & \num{1025063} \\
    \quad with a solution fit to $\gbp$ or $\grp$ as well as $G$ & \num{387460} \\
    \quad with a solution fit to $G$, $\gbp$ and $\grp$ & \num{215460} \\
    \quad with a solution fit together with SB1 radial velocities & \num{23693} \\
    \quad with a solution fit together with SB2 radial velocities & \num{2516} \\
    Light curves in $G$, $\gbp$ and $\grp$ & \num{9311406} \\
    \quad photometric measurements & $\num{6.56e8}$ \\
    EBs with Gaia epoch radial velocities & \num{201983} \\
    \quad with the velocities of both components & \num{4009} \\
    \hline
    \end{tabular}
\end{table}

The catalog can be queried interactively on the website, by position, $G$ magnitude, period, morphology parameter and class, disposition, and the data type (for example, only EBs with a solution in all three passbands and SB1 radial velocities); an EB can also be queried directly by its Gaia DR4 source id. Each EB page shows its parameters, light curves and radial velocities, with any of its solutions overplotted; its disposition log; and its rows in every table that lists it. Another page documents each table, with the units and descriptions of its columns.

Underlying the website is a REST API, so everything the website shows can also be retrieved by a scripted request. The API returns JSON and is documented at \url{https://gaiaEBs.villanova.edu/api/v1/docs}. It offers a database search, the full record of each EB, its light curves (in magnitudes or fluxes, observed or dereddened, in time or in phase), radial velocities, solutions and their synthetic light curves, and queries of any table with conditions on its columns; long lists of objects are sent in a single request.

We keep the database at \url{https://gaiaEBs.villanova.edu} in two forms: versioned releases and a live database. A release is a frozen snapshot, starting with the one that accompanies this paper. Its content never changes, so that the numbers in this paper, and in any work based on a release, can be reproduced, and it is cited by its version. The live database keeps growing: we will add new \phoebai runs as the networks and the data improve, dispositions as the EBs are vetted, cross-matches with \tessnts, \kepler and OGLE, and EBs found in other surveys, provided they have a Gaia DR4 source id. Each new release is then a snapshot of the live database at a given time.

\subsection{The Selection Function} \label{sec:selection}

The detectability of eclipsing binary stars depends on Gaia's selection function, i.e., the part of the parameter space that allows EB detections. The two primary contributors are the number of data points and their S/N. Gaia's scanning law \citep{gaia2016} determines how many observations each target has in each passband. Gaia's optical design drives the achievable S/N. Table~\ref{tab:nobs_and_snr} quantifies the two effects. Each \emph{visit} is one field-of-view transit with a measured flux ($G$, $\gbp$, $\grp$), an epoch spectrum, or an epoch radial velocity (RVS), where epoch velocities are determined only for $G_\mathrm{RVS} \leq 14$ \citep{blommeGaiaDataRelease2026}. To quantify both the number of visits and the typical S/N per passband, we randomly draw $\sim$30 million sources from the Gaia DR4 archive across the sky, with at least 5 visits in $G$. Each reported S/N is the median over the stars' S/N per visit, along with the 16th to 84th percentile range, in 1-mag bins. For photometry, we report the epoch flux over its error, renormalized with the DR4 coefficients \citep{evans2026}; for RVS, we report the expected S/N per pixel of the epoch spectrum.

\begin{table}[t!]
    \centering
    \caption{Number of visits per star and signal-to-noise ratio of a single visit in Gaia DR4. \label{tab:nobs_and_snr}}
    \begin{tabular}{lccccc}
    \hline \hline
    \multicolumn{6}{c}{Visits per target:} \\
    \hline
      & $G$ & $\gbp$ & $\grp$ & RVS spectra & Radial velocities \\
    \hline
    stars with data (\%) & 100 & 93.1 & 92.6 & 14.8 & 2.0 \\
    median & 60 & 55 & 54 & 22 & 33 \\
    5th--95th percentile & 7--124 & 4--117 & 4--116 & 1--57 & 11--61 \\
    \hline
    \multicolumn{6}{c}{} \\
    \multicolumn{6}{c}{S/N of a single visit:} \\
    \hline
    $G$ range & $G$ & $\gbp$ & $\grp$ & RVS spectra & Radial velocities \\
    \hline
    6--7 & $428^{+85}_{-60}$ & $194^{+66}_{-35}$ & $160^{+37}_{-53}$ & \multicolumn{2}{c}{$143^{+55}_{-38}$} \\
    7--8 & $480^{+80}_{-55}$ & $269^{+47}_{-42}$ & $197^{+45}_{-35}$ & \multicolumn{2}{c}{$91^{+31}_{-21}$} \\
    8--9 & $505^{+75}_{-53}$ & $309^{+59}_{-45}$ & $347^{+175}_{-117}$ & \multicolumn{2}{c}{$58^{+18}_{-14}$} \\
    9--10 & $681^{+103}_{-77}$ & $341^{+56}_{-50}$ & $545^{+119}_{-106}$ & \multicolumn{2}{c}{$35^{+11}_{-8}$} \\
    10--11 & $718^{+114}_{-89}$ & $462^{+78}_{-74}$ & $739^{+108}_{-103}$ & \multicolumn{2}{c}{$21^{+7}_{-5}$} \\
    11--12 & $575^{+108}_{-102}$ & $452^{+65}_{-57}$ & $696^{+87}_{-73}$ & \multicolumn{2}{c}{$11^{+4}_{-3}$} \\
    12--13 & $956^{+151}_{-126}$ & $362^{+54}_{-59}$ & $540^{+85}_{-67}$ & \multicolumn{2}{c}{$5.6^{+2.5}_{-1.5}$} \\
    13--14 & $626^{+102}_{-76}$ & $239^{+53}_{-50}$ & $365^{+80}_{-52}$ & \multicolumn{2}{c}{$2.7^{+1.3}_{-0.8}$} \\
    14--15 & $519^{+78}_{-70}$ & $136^{+39}_{-33}$ & $225^{+54}_{-38}$ & \multicolumn{2}{c}{$1.2^{+0.6}_{-0.4}$} \\
    15--16 & $388^{+60}_{-59}$ & $68^{+24}_{-18}$ & $126^{+35}_{-27}$ & \multicolumn{2}{c}{$0.52^{+0.27}_{-0.16}$} \\
    16--17 & $249^{+47}_{-41}$ & $31^{+13}_{-10}$ & $63^{+22}_{-15}$ & \multicolumn{2}{c}{$0.22^{+0.12}_{-0.07}$} \\
    17--18 & $151^{+33}_{-27}$ & $13^{+6}_{-4}$ & $30^{+12}_{-8}$ & \multicolumn{2}{c}{$0.11^{+0.05}_{-0.06}$} \\
    18--19 & $85^{+21}_{-16}$ & $6.0^{+2.7}_{-2.1}$ & $15^{+4}_{-4}$ & \multicolumn{2}{c}{$0.046^{+0.052}_{-0.019}$} \\
    19--20 & $46^{+12}_{-9}$ & $2.3^{+1.5}_{-1.0}$ & $6.6^{+3.3}_{-2.2}$ & \multicolumn{2}{c}{\nodata} \\
    20--21 & $23^{+7}_{-5}$ & $0.81^{+0.67}_{-0.63}$ & $2.8^{+1.7}_{-1.2}$ & \multicolumn{2}{c}{\nodata} \\
    \hline
    \end{tabular}
\end{table}

\begin{figure}[t!]
    \centering
    \includegraphics[width=0.8\linewidth]{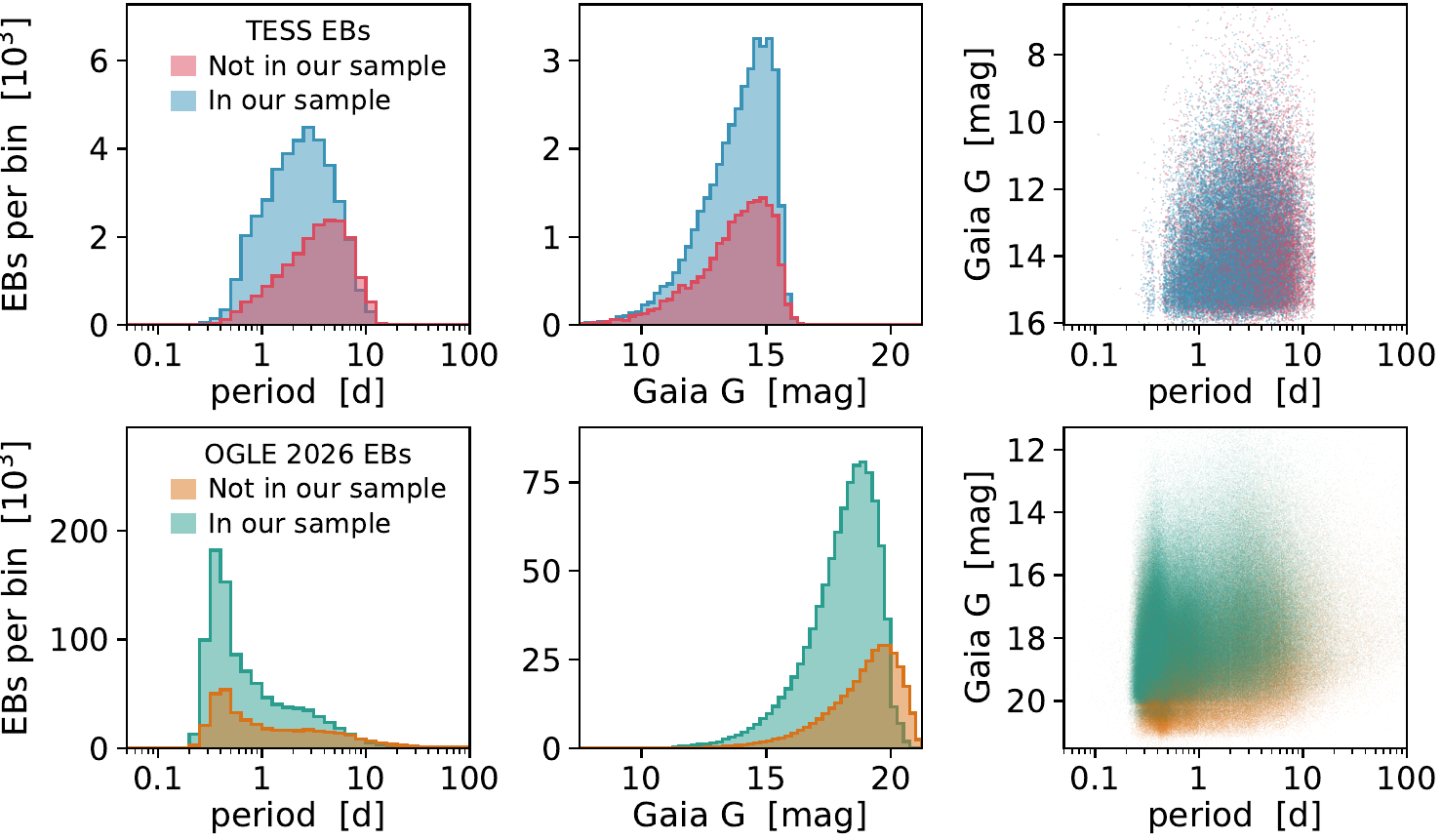} \\
    \caption{Distributions of the period (left) and $G$ magnitude (middle) of the \tess (top) and OGLE (bottom) EBs, separately for those that are in our sample (blue and green) and those that are not (red and orange). The panels on the right show the same systems in the $\log P$--$G$ plane. Compared to \tess and OGLE, Gaia loses sensitivity at longer periods because of the sparse sampling and at fainter magnitudes because of the lower S/N.}
    \label{fig:period_gmag_comparison}
\end{figure}

Because of the modest median number of observations ($\unsim$60 in $G$ for all stars, $\unsim$80 for the EBs in our sample), the loss of color information for targets fainter than $G \approx 17$, and the overall degradation of the S/N per visit for fainter targets, a bias in EB detection is inevitable. We cross-matched the \tess FFI EB sample \citep{pawar2027} and the OGLE sample \citep{ogle2026} with Gaia DR4 and separated the targets into those found and those not found in our sample. Fig.~\ref{fig:period_gmag_comparison} compares the two groups. Our sample contains 67\% of the \tess EBs and 72\% of the OGLE EBs; without the classifier candidates, it would be 60\% and 63\%. For the reasons given above, Gaia's sensitivity drops toward longer orbital periods and fainter magnitudes; the loss relative to \tess is mostly driven by longer orbital periods (we find 79\% of the EBs with $P < \qty{1}{\day}$, but only half of those with $P > \qty{5}{\day}$), while the loss relative to OGLE is driven by the fainter magnitudes (82\% at $G < 19$, but only 20\% at $G > 20$). The first effect should be at least somewhat mitigated in DR5, when all 10.5 years of data are released; the second will remain the limiting factor for completeness.

\subsection{Distribution of Orbital Periods} \label{sec:periods}

\begin{figure}[t!]
    \centering
    \includegraphics[width=0.8\linewidth]{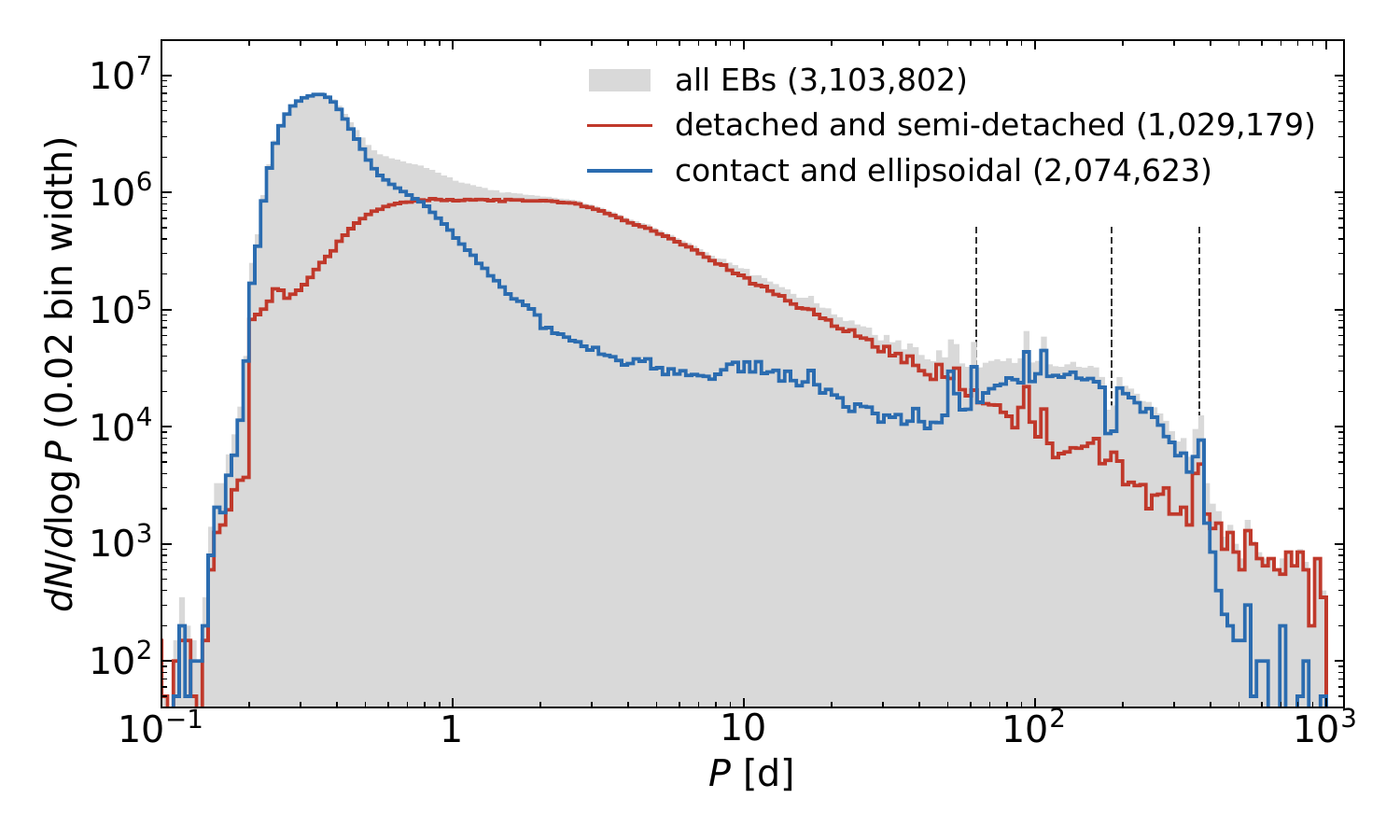}
    \caption{Distribution of the orbital periods of all \num{3103802} EBs in our sample (gray), and of the detached and semi-detached (red) and contact and ellipsoidal (blue) systems, classified by their morphology parameter (Sec.~\ref{sec:morphology}). The 33 EBs with periods below \qty{0.1}{\day} are not shown. The dashed lines mark \qty{63}{\day} (the precession period of Gaia's spin axis), half a year, and one year.}
    \label{fig:period_raw}
\end{figure}

Fig.~\ref{fig:period_raw} shows the distribution of the orbital periods of all $\unsim$3.1 million EBs in our sample, separately for the two morphology classes of Sec.~\ref{sec:morphology}. The periods of the CU7 catalog were taken from the Gaia archive without any correction; those of the classifier candidates are from Sec.~\ref{sec:ephemerides}. They range from 0.04 to $\unsim\qty{1000}{\day}$, and half of them are shorter than \qty{0.44}{d}; the step at \qty{0.2}{\day} marks the shortest period in the CU7 catalog. Contact and ellipsoidal systems dominate below $\unsim\qty{0.8}{\day}$, with a peak at \qty{0.35}{\day}. The distribution of detached and semi-detached systems is nearly flat in $\log P$ between $\unsim0.8$ and \qty{3}{\day} and declines steadily beyond. A second group of contact and ellipsoidal systems, at \qtyrange{60}{400}{\day}, consists mostly of giants: the median $\log g$ in Gaia DR4 is 1.7, and the median $\gbp - \grp$ is 2.4. Most of them are likely ellipsoidal red giants.

Above $\unsim\qty{10}{\day}$, the distribution shows narrow excesses, the strongest at 50.3, 62.9, 93.6, 108, and \qty{192}{\day} and around one year. Each of them is concentrated in one part of the sky: those at 50.3 and \qty{108}{\day}, for example, toward the Galactic bulge, and those at 93.6 and \qty{192}{\day} more than \qty{50}{\degree} from the ecliptic. Because the sequence of Gaia's scans depends on the position on the sky, the periods in these excesses are likely aliases of the scanning law, in which the 63-day precession of the spin axis \citep{gaia2016} combines with the year. Together they hold $\unsim\num{3500}$ systems more than a smooth distribution would, 70\% of them classifier candidates; among the classifier candidates, they account for nearly two thirds of the periods above \qty{30}{\day}. Near half a year the distribution instead drops, by nearly a factor of 2 between 174 and \qty{190}{\day}. Gaia scans a star in windows that recur roughly every half year, so for a period close to half a year its epochs fold onto a few phases: the $G$ epochs of a typical EB fill $\unsim85\%$ of 20 phase bins at most periods between 100 and \qty{400}{\day}, but only about half near \qty{185}{\day}. Such periods are therefore hard to find. Phase coverage is nearly as poor near one year, where the excess instead suggests that many of the periods found are spurious.

\begin{figure}[t!]
    \centering
    \includegraphics[width=0.8\linewidth]{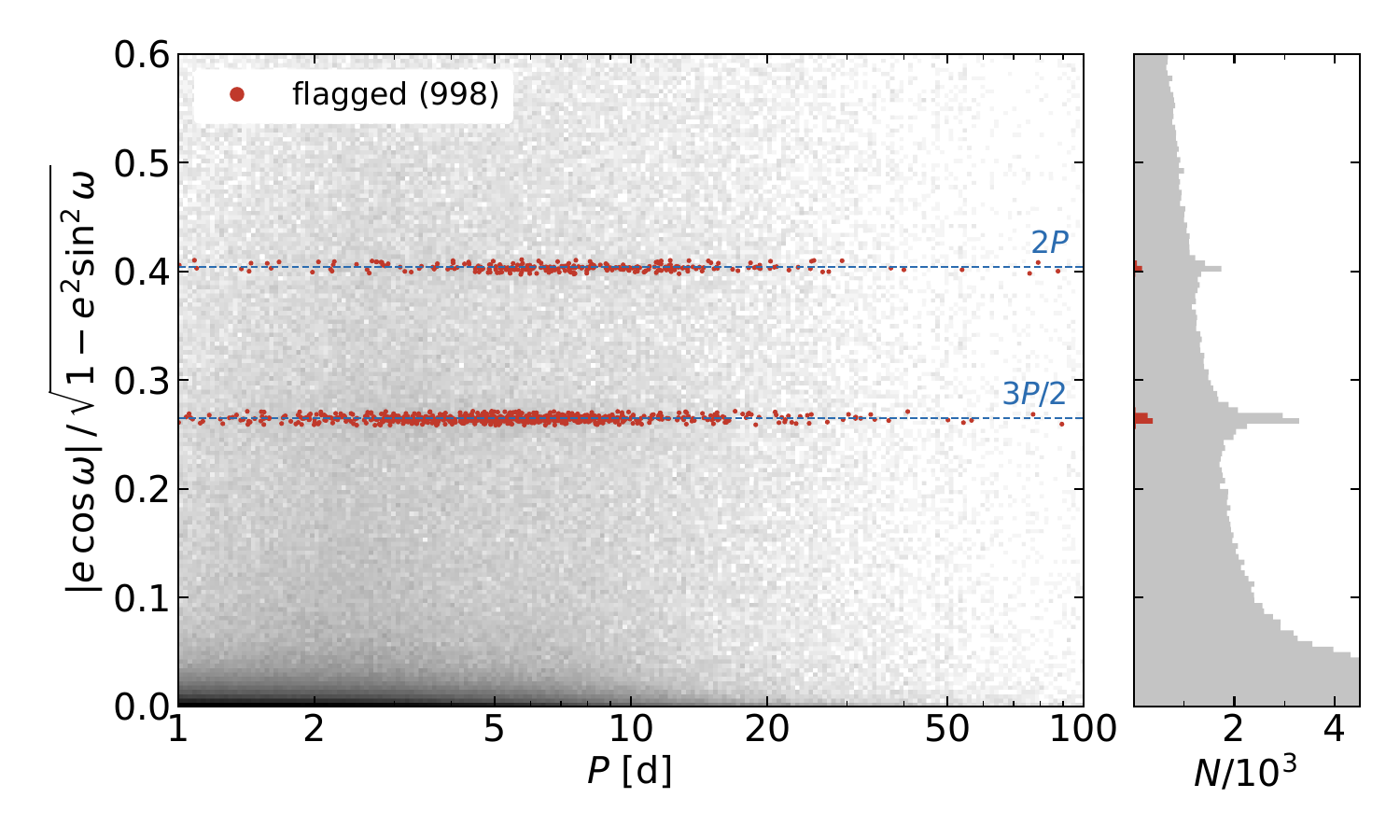}
    \caption{$|e \cos \omega| / \sqrt{1 - e^2 \sin^2 \omega}$, which depends only on the phase of the secondary eclipse, versus the orbital period for the \num{617978} systems with eccentric fits and $P > \qty{1}{\day}$ (gray scale, logarithmic). The dashed lines are at 0.265 and 0.404, where a period of 3/2 or 2 times the true one places the secondary eclipse. The red points are the 998 flagged systems. Right: the number of systems in bins of 0.005, with the flagged ones in red.}
    \label{fig:period_ridges}
\end{figure}

The eccentric fits (Sec.~\ref{sec:ecc_period}) offer a second test, for periods longer than \qty{1}{\day}. With a period that is 3/2 or 2 times the true one, the secondary eclipse falls at phase 1/3 or 2/3, or 1/4 or 3/4, and the fit takes its displacement from phase 1/2 for eccentricity. For $i = \qty{90}{\degree}$, this displacement depends only on $|e \cos \omega| / \sqrt{1 - e^2 \sin^2 \omega}$, so such periods show up as ridges at 0.265 and 0.404 (Fig.~\ref{fig:period_ridges}). The two ridges hold an excess of $\unsim\num{4400}$ and $\unsim\num{1200}$ systems over their surroundings. We flag a solution when its secondary eclipse lies within 0.004 in phase of these phases and its $G$ light curve has no point where the shorter period would place more eclipses (at phase $1 - \phi_2$, and also at 1/2 for a doubled period), so that the data cannot rule the shorter period out. Among the solutions with at least 3 points in each eclipse, the weaker eclipse at $3\sigma$ or more and reduced $\chi^2 < 5$, this flags 998 systems, which we remove in Sec.~\ref{sec:ecc_period}. The rest of the excess lies in fits too poorly constrained to tell. In all, the ridges hold 0.2\% of the catalog, and removing them leaves Fig.~\ref{fig:period_raw} largely unchanged.

\subsection{Eccentricity as a Function of Orbital Period} \label{sec:ecc_period}

\begin{figure}[t!]
    \centering
    \includegraphics[width=0.6\linewidth]{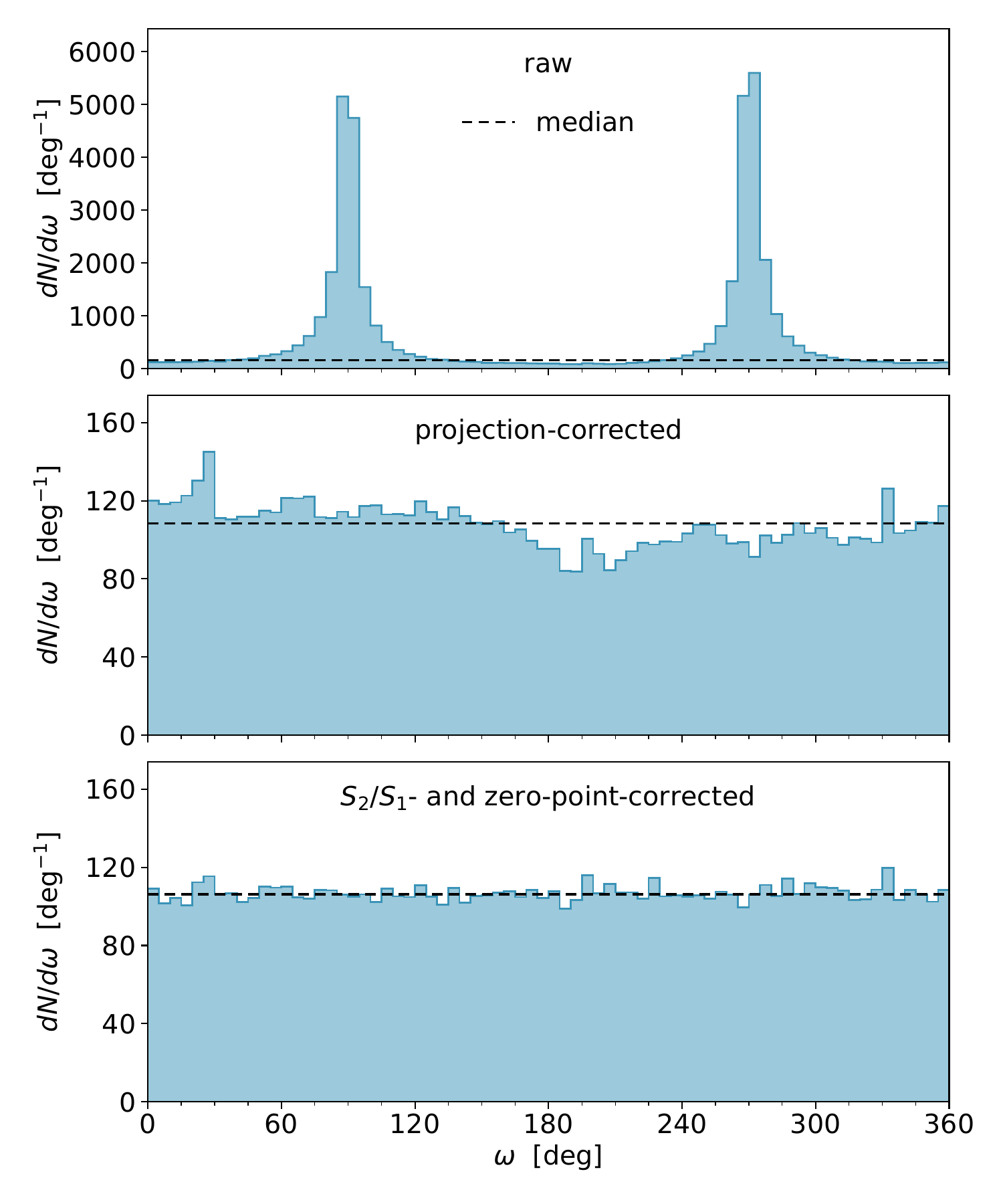} \\
    \caption{The distribution of the argument of periastron $\omega$ for the $\unsim$214k systems of the final sample, with $\omega$ computed from the posterior medians of $e \sin \omega$ and $e \cos \omega$. Top: raw distribution of $\omega$. Middle: same distribution with the peaks within $\qty{60}{\degree}$ of $\omega = \qty{90}{\degree}$ and $\qty{270}{\degree}$ thinned down to the baseline. Bottom: the same distribution, with $\omega$ of the star of higher surface brightness and with the zero-point of $e \cos \omega$ corrected. Dashed lines mark the median of the bins.}
    \label{fig:omega}
\end{figure}

With a large sample of eccentric binaries, even at the low sampling rate of Gaia DR4, we are able to study the dependence of eccentricity on orbital period. As described in Sec.~\ref{sec:phoebai}, \phoebai fits $e \sin \omega$ and $e \cos \omega$; to first order, $e \sin \omega$ is related to eclipse widths, while $e \cos \omega$ is proportional to the phase separation of the two eclipses \citep{kopal1959}. Thus, $e \cos \omega$ is significantly more precise than $e \sin \omega$ as derived from sparse data. We expect that $\omega$ is distributed uniformly in nature---there should be no preferential orientation of orbits in space. Yet when we look at the $\omega$ distribution (Fig.~\ref{fig:omega}, top panel), we see prominent peaks at $\omega = \qty{90}{\degree}$ and $\qty{270}{\degree}$. At these orientations, the eclipses are separated by 0.5 in phase and the only telltale sign of eccentricity is the difference in eclipse widths. As this is a poorly determined quantity, eccentric systems with $\omega$ close to $\qty{90}{\degree}$ or $\qty{270}{\degree}$ cannot be distinguished from circular systems. The converse holds as well: for a circular orbit, $e \cos \omega$ is constrained to be near zero while $e \sin \omega$ scatters within its larger uncertainty, which places $\omega$ near $\qty{90}{\degree}$ or $\qty{270}{\degree}$. Most of the systems in the peaks are therefore circular.

To correct for this systematic bias, we reduce the number of systems in the peaks by random removal down to the uniform baseline. Within $\qty{60}{\degree}$ of $\omega = \qty{90}{\degree}$ and $\qty{270}{\degree}$, each $\qty{5}{\degree}$ bin keeps, at random, as many systems as the bins outside this window hold on average. We do this separately for $\omega$ below and above $\qty{180}{\degree}$, and in bins of $\log P$, because the peaks are much stronger at short periods. Random removal does not favor any value of $e$ among the systems in the peaks; because most of them are circular, however, it lowers the share of circular systems in the sample. The middle panel in Fig.~\ref{fig:omega} depicts the corrected distribution of $\omega$.

In circular systems, the area of the stellar disk covered in each eclipse is the same. Thus, the deeper eclipse corresponds to the brighter ($\equiv$ higher surface brightness) star being eclipsed. This is no longer true in eccentric systems. As the covered areas depend on the orientation of the orbit with respect to the observer, it can happen that the eclipse of the hotter star is shallower. This is also driven by $\omega$: when $\omega < \qty{180}{\degree}$, the brighter star's eclipse occurs nearer periastron, where the projected separation is smaller, so more of its disk is covered. Conversely, when $\omega > \qty{180}{\degree}$, the brighter star is closer to apastron and its eclipse becomes shallower. By convention, we set phase zero to coincide with the deeper eclipse, and $\omega$ refers to the star eclipsed there. For $\omega < \qty{180}{\degree}$, that is always the brighter star. For $\omega > \qty{180}{\degree}$, it is the fainter star whenever its eclipse is deeper than that of the brighter star, which shifts $\omega$ by $\qty{180}{\degree}$. This causes the remaining anisotropy with respect to $\qty{180}{\degree}$ in the distribution of $\omega$.

This problem can be mitigated by choosing the star by the determined surface brightness ratio $S_2/S_1$ instead of eclipse depth. It is, unfortunately, impossible to do this ahead of the modeling because we do not know $S_2/S_1$ in advance; yet we can correct $\omega$ after the fact once we determine $S_2/S_1$. The bottom panel in Fig.~\ref{fig:omega} depicts the distribution of $\omega$ after the correction based on $S_2/S_1$ and on the $e \cos \omega$ zero-point for near-circular systems, which lowers the share of systems with $\omega < \qty{180}{\degree}$ from 53.2\% to 49.8\%. The zero-point is the mean $e \cos \omega$ of the systems with $e < 0.05$ in the two peaks. It should be zero, but it grows from $1 \times 10^{-4}$ in well-detached systems to $6 \times 10^{-4}$ in systems in which a star fills its Roche lobe. Without this correction, there is a deficit of systems near $\omega = \qty{180}{\degree}$ (Fig.~\ref{fig:omega}, middle panel).

\begin{figure}[t!]
    \centering
    \includegraphics[width=0.6\linewidth]{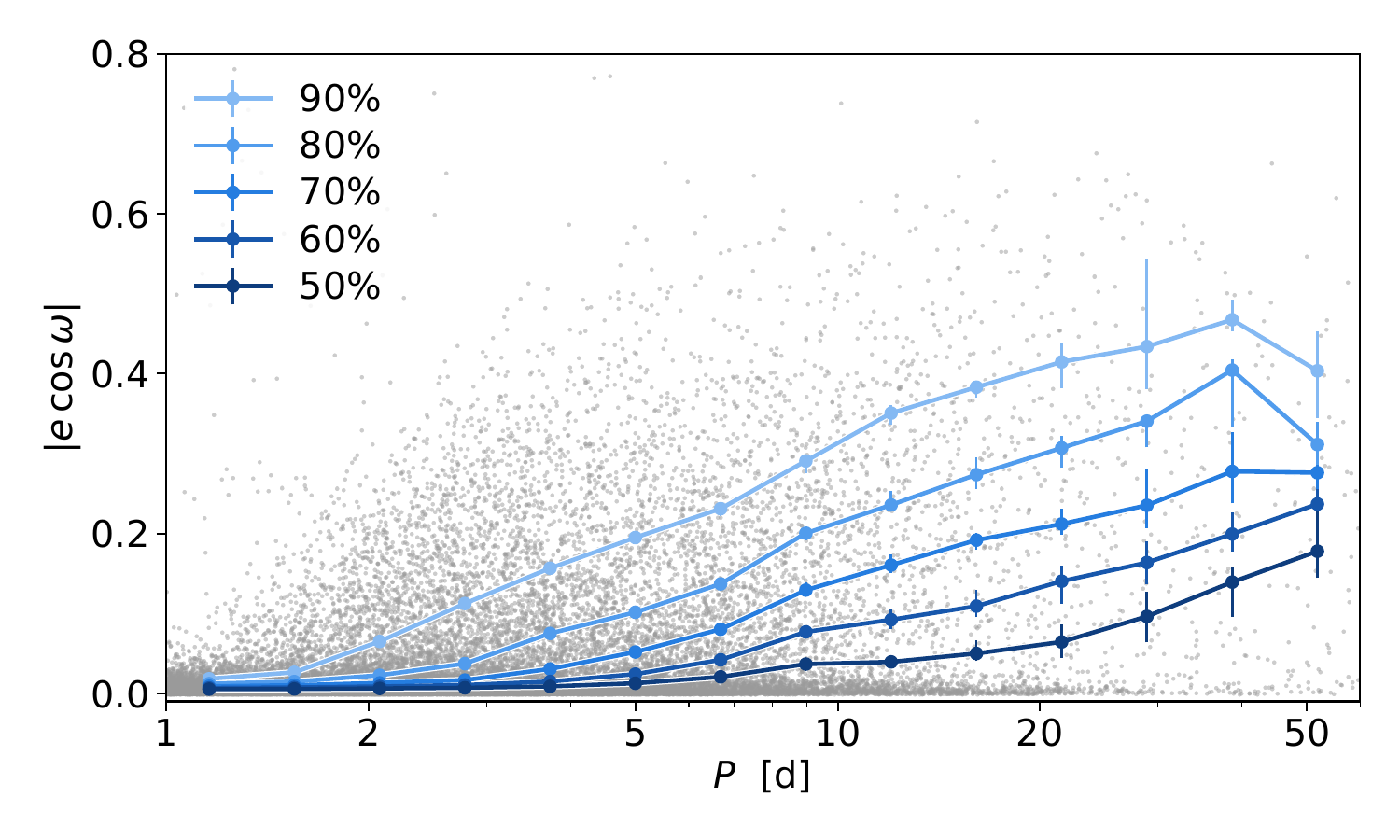} \\
    \caption{Dependence of $|e \cos \omega|$ on the orbital period for the corrected $\omega$ distribution (bottom panel of Fig.~\ref{fig:omega}). Plotted in gray are the $\unsim$39k systems that remain after the thinning. Lines: the 50th to 90th percentiles in bins of $\log P$, medians over 300 random draws; the error bars include the scatter between draws and bootstrap resampling. The rise of the percentiles with the orbital period is driven by tidal circularization in close binary systems.}
    \label{fig:elogp}
\end{figure}

With the corrected distribution of $\omega$, we can now focus on the eccentricity. A system may have been fit to $G$, $\gbp$ and $\grp$; to $G$ and one of $\gbp$ and $\grp$ when the other was not valid; or to $G$ alone; in each case with or without its SB1 velocities (Sec.~\ref{sec:rvs}), and in each of the alternative runs of Sec.~\ref{sec:phoebai_runs}. For each system and data set, we take the sampled solution with the lowest BIC value. Of the $\unsim$710k systems with eccentric fits, we keep systems with (a) $\qty{1}{\day} \leq P \leq \qty{60}{\day}$; (b) at least 3 points in each eclipse in the $G$-band light curve; (c) the shallower eclipse detected at $\geq 10\sigma$ in $G$; (d) reduced $\chi^2 < 5$; and (e) orbital periods that are not probable multiples of the true ones (cf.~Sec.~\ref{sec:periods}). These cuts leave $\unsim$214k EBs, most of them nearly circular; we refer to them as the final sample. Fig.~\ref{fig:elogp} shows the distribution of $|e \cos \omega|$ as a function of orbital period for the final sample, along with the 50th, 60th, 70th, 80th and 90th percentiles. The rise of $|e \cos \omega|$ with the orbital period directly probes circularization rates for close binary stars.

The values of $|e \cos \omega|$ agree with independent measurements. For the 345 systems of the final sample with a precise spectroscopic orbit (\citealt{2026gdr4.reptE..11A}; $\sigma_e < 0.03$) at the same period (within 1\%), the photometric and spectroscopic $|e \cos \omega|$ agree within 0.05 for 98\% of the sample.

\subsection{Eccentricity as a Function of Temperature} \label{sec:ecc_teff}

The size of the sample also allows us to compare the circularization of hot and cool stars. Tides circularize an orbit by dissipating its energy. In stars with a convective envelope, turbulent viscosity damps the equilibrium tide efficiently; in stars with a radiative envelope, the dominant mechanism is the radiative damping of the dynamical tide, which is much weaker \citep{zahn1977}. The outer convection zone thins out above the Kraft break near \qty{6250}{\kelvin} \citep{kraft1967}, so binaries with hotter components are expected to remain eccentric at separations where cooler binaries are already circular. \citet{justesen2021} found such a dependence of eccentricity on temperature and separation in eclipsing binaries observed by \tess and \kepler and from the ground.

We use the final sample of Sec.~\ref{sec:ecc_period} (without thinning) and regard a system as eccentric when $|e \cos \omega| > 0.05$. This criterion misses eccentric systems with $\omega$ near $\qty{90}{\degree}$ or $\qty{270}{\degree}$ (cf.~Sec.~\ref{sec:ecc_period}), so the fraction of eccentric systems is a lower limit. This does not have an adverse effect on the temperature test as it affects all temperatures equally. For the temperature, we take the $T_\mathrm{eff}$ of the combined light from Gaia DR4. Below the Kraft break, we also require $\log g \geq 4$ from Gaia DR4, which removes the red clump and most giants; above it, we keep all systems, because Gaia's $\log g$ of hot binaries runs low. As tidal dissipation depends steeply on the size of the stars relative to their separation, we compare systems at a fixed morphology parameter $\mu$ (Sec.~\ref{sec:morphology}). We use $\mu$ because, unlike the fractional radii, $\mu$ follows from the shape of the light curve alone. It correlates strongly with $(R_1+R_2)/a$ of the \phoebai solutions, and nearly all systems lie on the detached side of the transition ($\mu < 0.763$).

\begin{figure}[t!]
    \centering
    \includegraphics[width=0.6\linewidth]{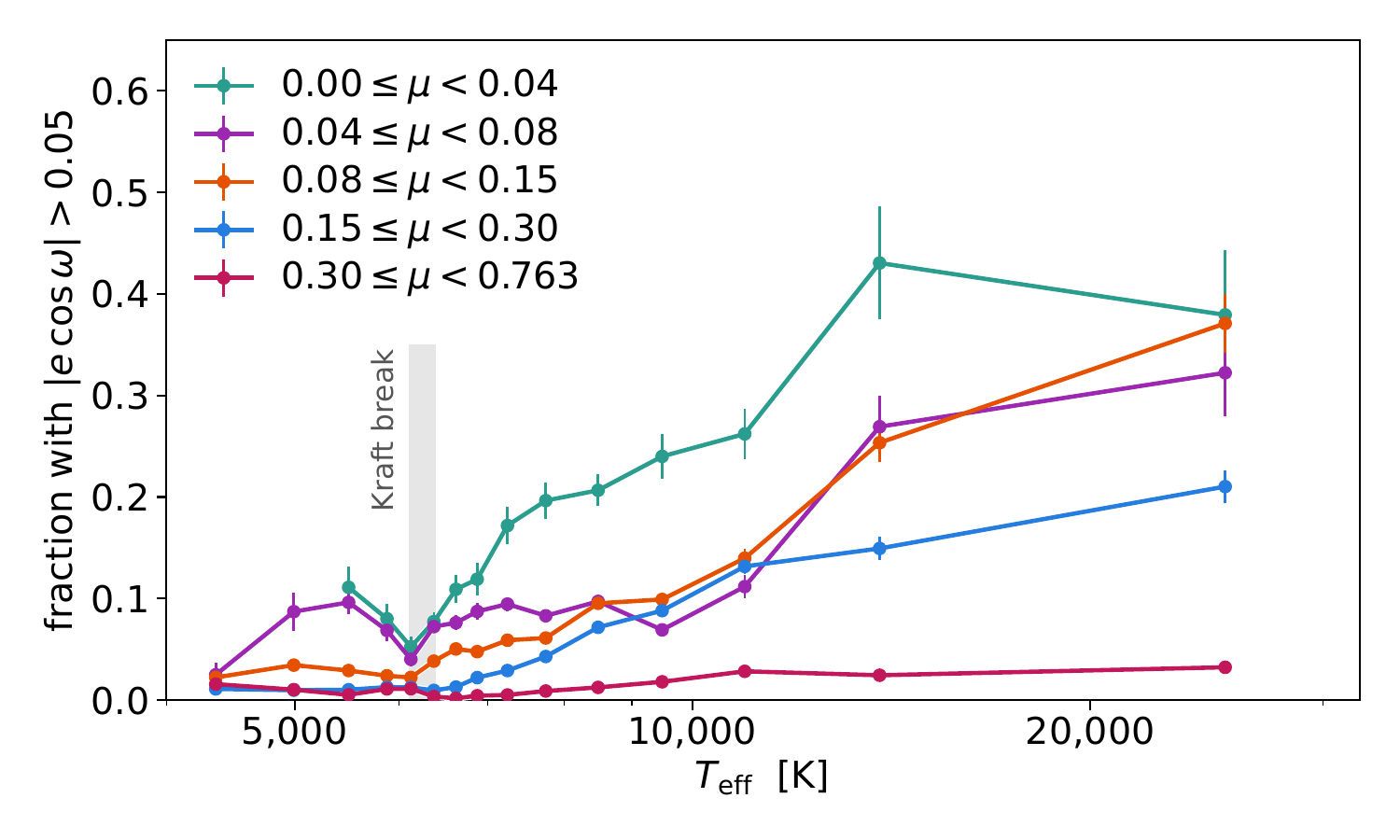} \\
    \caption{Fraction of systems with $|e \cos \omega| > 0.05$ versus effective temperature in five ranges of the morphology parameter $\mu$, for the \num{160795} systems of the final sample that remain after requiring $\log g \geq 4$ below the Kraft break. Error bars are binomial. The gray band marks the Kraft break.}
    \label{fig:ecc_teff}
\end{figure}

Fig.~\ref{fig:ecc_teff} shows the fraction of eccentric systems as a function of temperature in five ranges of $\mu$. Below the Kraft break, the fraction is mostly flat in temperature; above it, the fraction rises steeply in all but the closest systems. For $0.08 \leq \mu < 0.15$, for example, 2\% of the systems near \qty{6000}{\kelvin} are eccentric, against 10\% near \qty{8500}{\kelvin} and \numrange{25}{37}\% above \qty{12000}{\kelvin}. For $0.15 \leq \mu < 0.30$, the fraction still rises from 1\% below \qty{6250}{\kelvin} to 12\% above \qty{9000}{\kelvin}. The rise persists for bright systems ($G < 15$), for systems with little reddening ($E(B-V) < 0.2$), and in every period range below 7 days. Gaia DR4 spectroscopic orbits corroborate this further: of the systems with $\mu < 0.30$ and a precise orbit ($\sigma_e < 0.05$) at the same period, 23\% of those below \qty{6250}{\kelvin} have $e > 0.1$, against 42\% of those above \qty{9000}{\kelvin}. Without the cut in $\log g$, the fraction also rises below about \qty{5250}{\kelvin}, to $\unsim30\%$ among the most detached systems. This rise comes from evolved stars, mostly in the red clump and on the giant branch, hence the cut in $\logg$.

The dependence on temperature is what we expect if circularization is driven by the convective damping of the equilibrium tide: above the Kraft break, the convective envelopes become too thin to circularize the orbits as efficiently. Age might be one of the main contributors: hotter main-sequence stars are younger on average, so they have had less time to circularize. Separating the two effects requires ages, for example from cluster membership or kinematics, and a comparison with tidal theory, which is beyond the scope of this paper.

\subsection{Apsidal Motion} \label{sec:apsidal}

The line of apsides of an eccentric orbit advances because the stars are tidally and rotationally distorted, and because of general relativity \citep{sterne1939, gimenez1985}. The tidal term depends on how centrally concentrated the stars are, through the apsidal-motion constant $k_2$, which makes apsidal motion one of the few observational probes of stellar interiors \citep{claret2010}. It is usually measured from times of minima collected over decades \citep{kim2018}. The 5.5 years of Gaia DR4 photometry are short by comparison, but in the shortest-period eccentric systems the apsides advance by several degrees per year, enough to shift the eclipses measurably.

As $\omega$ advances, both eclipses move with respect to the mean ephemeris, in opposite directions, so that they approach or recede from each other. To first order in $e$, and for $i = \qty{90}{\degree}$, the primary eclipse is displaced in phase by $-(e/\pi) \cos\omega$ and the secondary eclipse by $+(e/\pi) \cos\omega$. Their separation and drift are then \citep{prsa2018}:
\begin{equation}
    \phi_2 - \phi_1 \approx \frac{1}{2} + \frac{2}{\pi}\, e \cos\omega, \qquad \frac{d}{dt}(\phi_2 - \phi_1) \approx -\frac{2}{\pi}\, e \sin\omega\, \dot\omega.
\end{equation}
In aligned systems, apsidal motion is always prograde, $\dot\omega > 0$, so the drift must have the sign of $-e \sin\omega$.

We measure the drift for the $\unsim$156k systems of the final sample (Sec.~\ref{sec:ecc_period}) that have at least four $G$ points in each eclipse. For each system, we fit the \phoebai model of the $G$ light curve to the $G$ photometry, letting each eclipse shift in phase linearly with time; the difference of the two slopes is the drift of $\phi_2 - \phi_1$. We convert the drift into $\dot\omega$ with the exact relation between $\phi_2 - \phi_1$, $e$ and $\omega$ for $i = \qty{90}{\degree}$. We then keep the $\unsim$125k systems in which both eclipses have points in each third of the observing span, so that the drift is measured over the whole 5.5 years. Where an eclipse is missing from one third, a gap in the data can mimic a drift, so we remove these systems from the sample.

We detect apsidal motion in 388 systems: their drifts exceed $5\sigma$ and have the expected sign. The detected systems have short orbital periods ($P \lesssim \qty{5}{\day}$) and moderate eccentricities ($\unsim$0.18), and the vast majority of them (99\%) are above the Kraft break, as expected from Sec.~\ref{sec:ecc_teff}. For the vast majority of the systems, the apsidal period, $U = \qty{360}{\degree}/\dot\omega$, lies between $\unsim$60 and $\unsim\num{1100}$ years.

To verify the consistency of the measured apsidal motion with theory, we compare the measured rates with a simplified prediction that takes into account the relativistic term \citep{gimenez1985} and the classical tidal term \citep{sterne1939}:
\begin{equation}
    \dot\omega_\mathrm{tid} = \frac{\qty{360}{\degree}}{P}\, 15 f(e)\, k_2 \left(q\, r_1^5 + \frac{r_2^5}{q}\right), \quad f(e) = \frac{1 + \frac{3}{2} e^2 + \frac{1}{8} e^4}{(1-e^2)^5},
\end{equation}
where $r_{1,2}$ are the fractional radii and $q$ is the mass ratio. We take $e$, $r_{1,2}$ and $q$ from the \phoebai solution, and estimate the mass of the primary and a common $k_2$ from Gaia's $T_\mathrm{eff}$ with main-sequence relations. We leave out the rotational term, which may add another \numrange{10}{20}\% for synchronous or pseudo-synchronous rotation.

\begin{figure}[t!]
    \centering
    \includegraphics[width=0.6\linewidth]{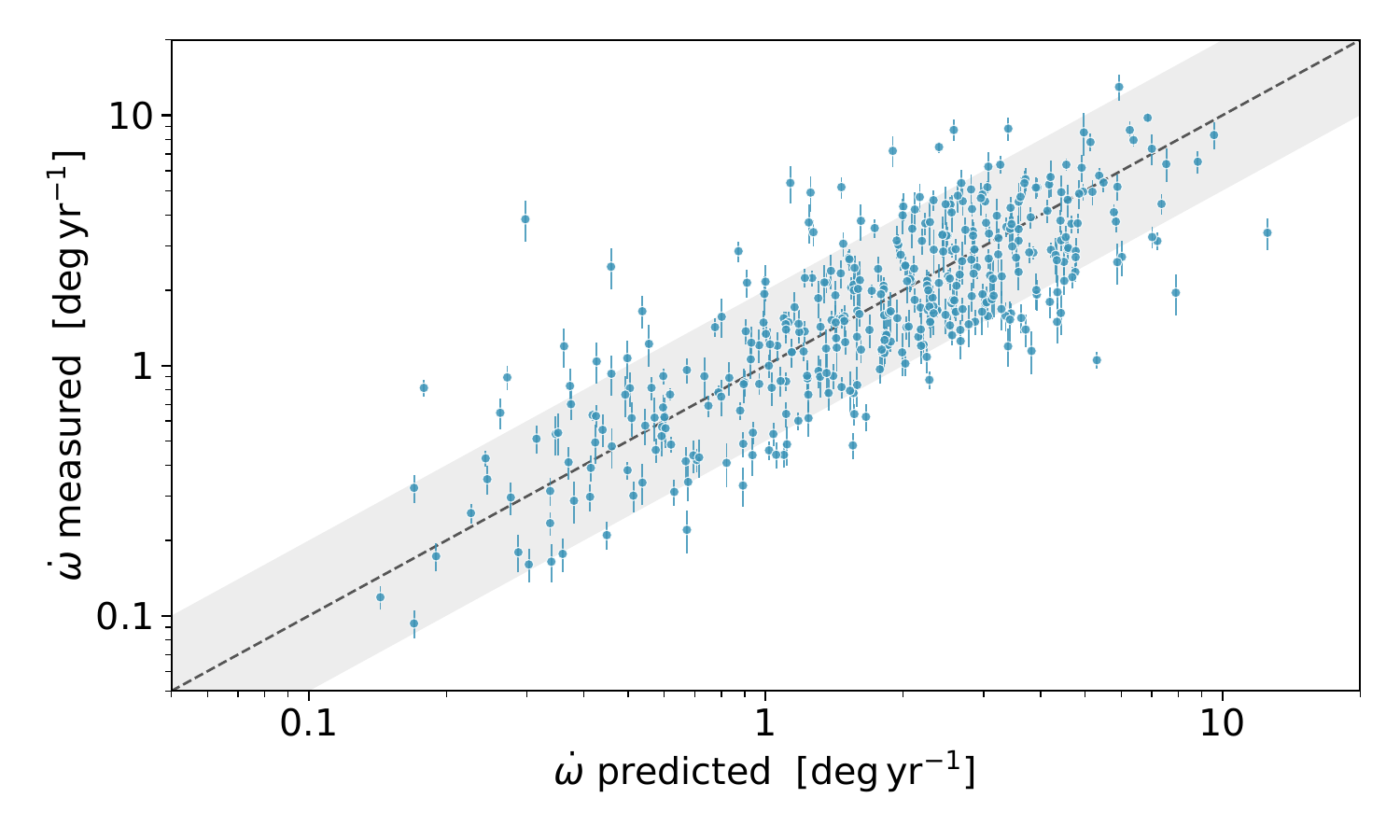} \\
    \caption{Rate of apsidal motion measured from the drift of the eclipses in Gaia $G$ photometry against the simplified prediction from general relativity and the classical tidal term, for the 388 detections. The dashed line marks equality, and the gray band deviations of up to a factor of 2.}
    \label{fig:apsidal}
\end{figure}

The measured rates follow the prediction over more than an order of magnitude (Fig.~\ref{fig:apsidal}). As the tidal term scales as $r^5$ and $k_2$ comes from the temperature alone, this strongly suggests that the drifts are indeed due to apsidal motion. With a typical uncertainty of $\unsim13\%$ per system, the measured rates are precise enough to test stellar models with $k_2$ from evolutionary tracks.

\subsection{Double-lined Spectroscopic Binaries: The Golden Sample} \label{sec:sb2s}

Eclipsing double-lined binaries are the main source of accurate stellar masses and radii \citep{torres2010, southworth2015}: the velocities of the two stars give their masses up to a factor $\sin^3 i$, and the eclipses give the inclination and the radii in units of the separation. We use the \num{3706} EBs with verified double-lined velocities (Sec.~\ref{sec:rvs}) that were fit with \phoebai together with these velocities (Sec.~\ref{sec:phoebai_runs}), yielding the masses and radii of both stars. For each EB we take one sampled solution: among those fit to $G$, $\gbp$ and $\grp$, or to fewer passbands where not all three are available, the one with the lowest BIC (Sec.~\ref{sec:database}). We do not use the \texttt{PLX\_COLOR} runs here, because we test the solutions against the parallaxes below. For 68 EBs, the light curve rules out the period of the RV orbit, and we use solutions refit at the corrected period. Their joint-fit masses agree well with spectroscopic masses, $(M_1 + M_2) \sin^3 i \propto (1 - e^2)^{3/2} (K_1 + K_2)^3 P$, evaluated at \phoebaints's inclination.

The temperatures of the primaries are computed from the Gaia colors \citep{tyler2027}. We fit the dereddened mean out-of-eclipse $\gbp - \grp$ and $G - \grp$ colors (Sec.~\ref{sec:lc_dereddening}) with the sum of two \phoenix spectra (Sec.~\ref{sec:phoenix}), with the radius ratio, the surface gravities and the surface brightness ratios $S_2/S_1$ in the three passbands taken from the \phoebai solution, posterior sample by posterior sample. The colors then determine $T_1$ to $\unsim\qty{60}{\kelvin}$, and the surface brightness ratios determine $T_2$. \phoebaints's prior is uniform in $\log (S_2/S_1)$, which pulls the samples of $T_2$ a few percent low where the second eclipse is lost in the noise. We therefore derive $T_2$ from the best-fit model, which does not have this bias, and leave out the fainter star where its eclipse is too weak to tell its temperature.

We clean the sample in four steps: (a) we remove the 133 EBs with masses outside of $\numrange{0.1}{10}\,M_\odot$, because the posteriors of these masses pile up at the limits; (b) we keep only detached and semi-detached systems with $\mu < 0.7$, slightly stricter than the transition at $\mu = 0.763$ (Sec.~\ref{sec:morphology}), $\unsim$\num{2400} in all; (c) we require the joint-fit mass to agree with that from the velocity amplitudes to within 5\%, which removes solutions that departed from their velocities; and (d) we predict the absolute $G$ magnitude of each system from the radii, surface gravities and temperatures of its stars, through \phoebaints's $G$-band surface brightness tables, and compare it with the absolute magnitude from its mean $G$ magnitude, DR4 parallax and extinction. This removes another $\unsim$140 systems that depart by more than \qty{0.5}{\mag}. The final sample comprises \num{1730} EBs.

\begin{figure*}[t!]
    \centering
    \includegraphics[width=\textwidth]{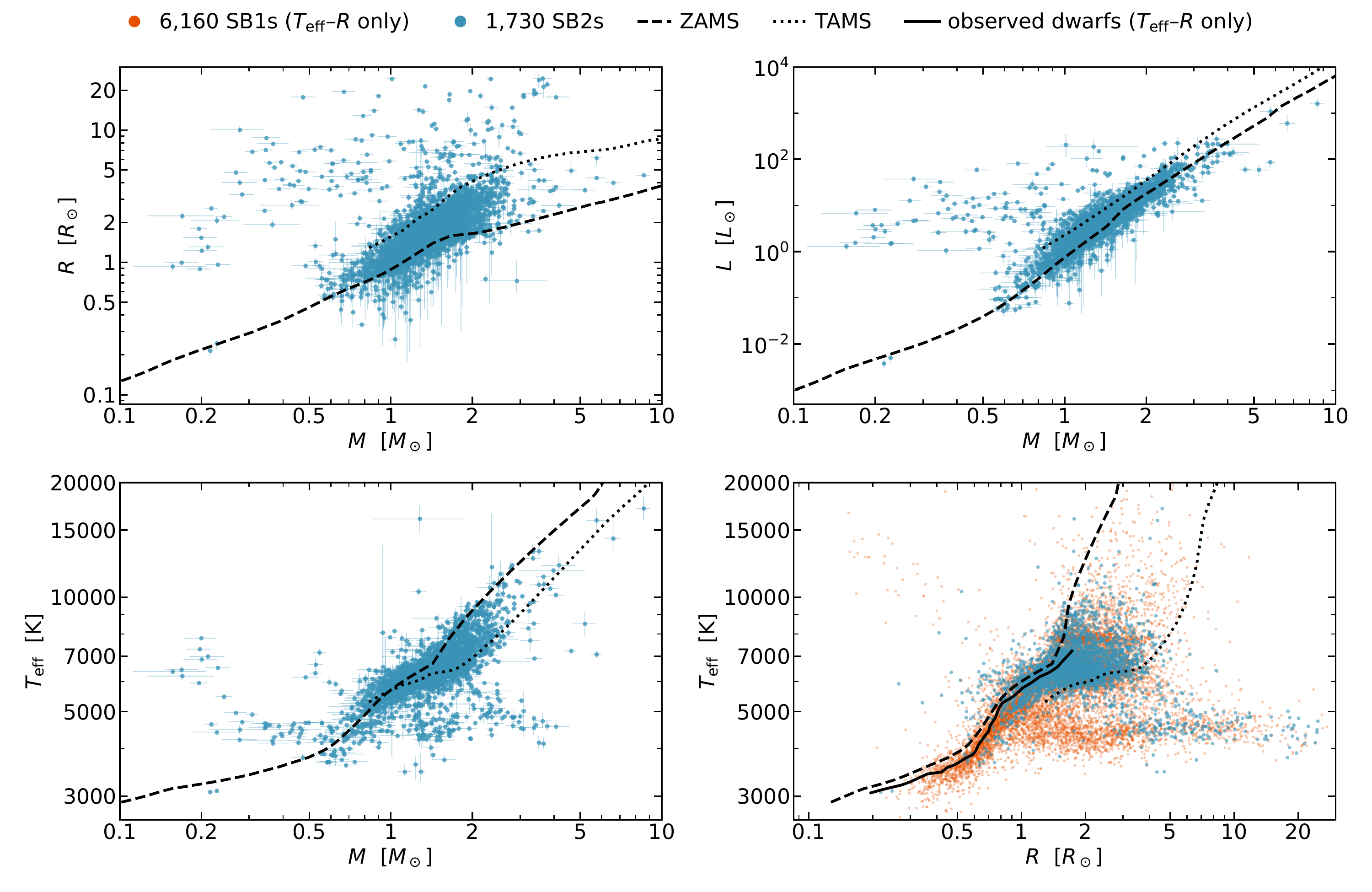}
    \caption{Mass--radius (top left), mass--luminosity (top right), mass--temperature (bottom left) and radius--temperature (bottom right) diagrams of the stars in the \num{1730} double-lined EBs with $\mu < 0.7$ that pass all cuts and have color temperatures (blue; Sec.~\ref{sec:sb2s}). The radius--temperature diagram also shows the stars in \num{6160} single-lined EBs (orange). The error bars are $1\sigma$; they are omitted from the last panel for clarity. The fainter star is left out where its eclipse is too weak to tell its temperature (115 SB2s and 276 SB1s), except in the mass--radius diagram. The dashed and dotted lines are the ZAMS and TAMS of the solar-metallicity MIST models \citep{choi2016, dotter2016}, and the solid line shows observed dwarfs \citep[][version 2022.04.16 of their table]{pecaut2013}.}
    \label{fig:sb2_relations}
\end{figure*}

Fig.~\ref{fig:sb2_relations} shows the mass--radius, mass--luminosity, mass--temperature and radius--temperature diagrams of the stars in these \num{1730} EBs, together with the zero-age and terminal-age main sequences (ZAMS and TAMS) of the MIST models for solar metallicity and $v/v_\mathrm{crit} = 0.4$ \citep{choi2016, dotter2016}. The typical uncertainties are 3\% in mass, \numrange{5}{6}\% in radius and 1\% in temperature. Most stars are on the main sequence: of those above $\qty{0.83}{\Msun}$, the lowest mass at which the MIST models reach the TAMS within \qty{20}{\giga\year}, 81\% lie between the ZAMS and the TAMS in radius, 10\% below the ZAMS and 9\% above the TAMS. Above the TAMS we find subgiants and giants, $\unsim$150 of them cooler than \qty{5500}{\kelvin} and larger than $\qty{4}{\Rsun}$, and the secondaries of semi-detached Algols, which fill their Roche lobes: most of the $\unsim$40 stars below $\qty{0.5}{\Msun}$ are such secondaries, $\unsim$10 times larger than ZAMS stars of their mass.

\begin{figure*}[t!]
    \centering
    \includegraphics[width=\textwidth]{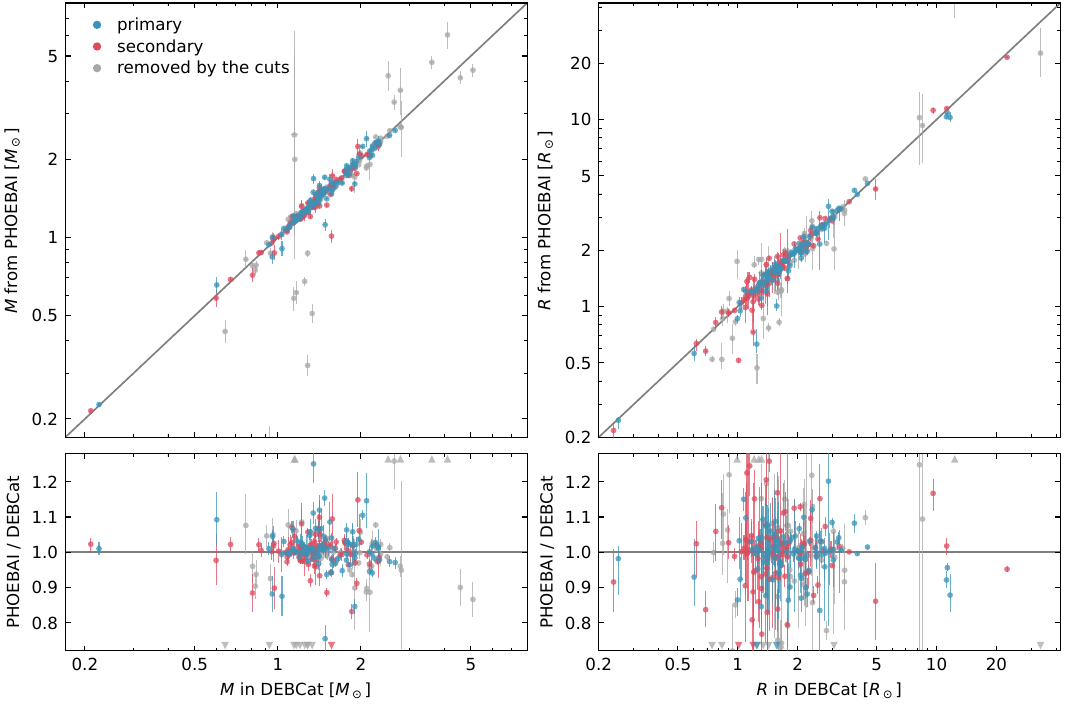}
    \caption{Masses (left) and radii (right) of the stars in the 134 double-lined EBs that are listed in DEBCat \citep{southworth2015}, compared with the published values: primaries (blue) and secondaries (red) of the 97 EBs in the final sample, and EBs removed by the cuts (gray). The stars are matched by mass, or by temperature where the two masses agree within $2\sigma$. The lower panels show the ratios; triangles mark values outside of the plotted range.}
    \label{fig:debcat}
\end{figure*}

DEBCat \citep{southworth2015} lists published masses and radii for 97 of these EBs (Fig.~\ref{fig:debcat}). We find no bias: the median ratios of our values to the published ones are 1.006 in mass and 1.003 in radius. Two thirds of the masses agree to within 3\%, two thirds of the radii to within 7\%, and two thirds of the sums of the two radii to within 3\%; the sums agree better because the light curves constrain $R_1 + R_2$ more tightly than $R_2/R_1$. The differences are larger than expected from the uncertainties, by factors of 1.8 in mass and 1.2 in radius.

The stars above $\unsim\qty{2}{\Msun}$ appear to be under-luminous compared to the ZAMS stars of the same mass: the 56 primaries above $\qty{2.5}{\Msun}$ lie \qty{0.09}{\dex} below the ZAMS luminosity, and 62\% of them lie below it. Their parallaxes confirm that they are indeed faint, so their masses are too high, by $\unsim6\%$ or more. As the masses from the velocities alone agree, the excess comes from the velocity amplitudes; a likely cause is the hot primaries, whose spectra have few lines in the RVS window. We do not correct for it here.

Single-lined EBs lack one of the velocity amplitudes, but their parallax, brightness and colors constrain the radii and temperatures of both stars (the \texttt{PLX\_COLOR} runs of Sec.~\ref{sec:phoebai_runs}). We therefore add \num{6160} SB1s to the radius--temperature diagram, each with its recommended solution (Sec.~\ref{sec:phoebai_runs}): those fit in all three passbands that have at least 3 points in each eclipse in the $G$-band light curve, pass steps (a) and (b), agree with their velocities, parallax, colors and Gaia's $T_\mathrm{eff}$, and have a primary inside \phoebaints's training range. $T_2$ again comes from the best-fit model. The typical uncertainties are 5\% in radius and 3\% in temperature, but 15\% in mass, so we leave the SB1s out of the other diagrams. For the SB2s, the radii from the parallax, brightness and colors agree with those from the velocities to within 9\% in two thirds of the systems, but are more than 25\% too large in 9\%, likely because of third light, which we cannot rule out for the SB1s.

The SB1s fill parts of the diagram where SB2s are rare: the low-mass main sequence, with 859 stars below \qty{4000}{\kelvin} and $\qty{0.8}{\Rsun}$ (15 among the SB2s); cool evolved stars, with \num{1401} stars below \qty{5200}{\kelvin} at $\numrange{1.2}{5}\,R_\odot$ (105 among the SB2s), more than half of which fill their Roche lobes; and 37 hot, small companions (upper left), mostly of A and F stars, that resemble the stripped cores of giants in EL~CVn binaries \citep{maxted2014}. The low-mass stars follow observed dwarfs \citep{boyajian2012, pecaut2013, mann2015} rather than the ZAMS: at $\numrange{0.3}{0.7}\,R_\odot$, the MIST models are \numrange{5}{10}\% hotter than observed dwarfs of the same radius.

\begin{figure}[t!]
    \centering
    \includegraphics[width=0.6\linewidth]{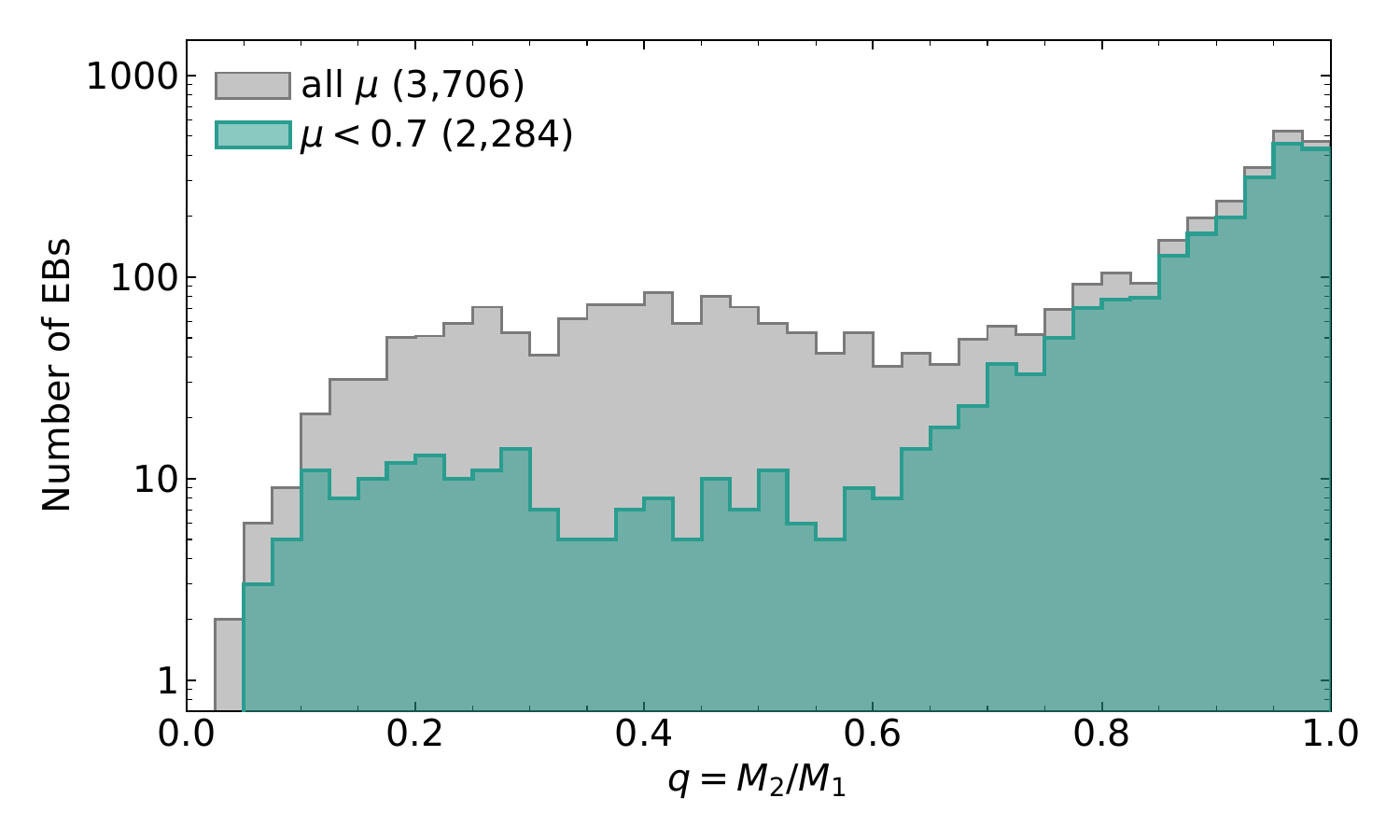}
    \caption{Distribution of the mass ratio $q = M_2/M_1$ for all \num{3706} double-lined EBs (gray) and for the \num{2284} with $\mu < 0.7$, masses inside \phoebaints's range and total masses within 20\% of those from the velocities alone (teal). The latter include the semi-detached systems.}
    \label{fig:sb2_q}
\end{figure}

Fig.~\ref{fig:sb2_q} shows the distribution of the mass ratio $q = M_2/M_1$ for all \num{3706} EBs and for the \num{2284} that pass steps (a) and (b) and step (c) with a tolerance of 20\%. We use this looser sample because the stricter cuts create bias by removing relatively more systems with low $q$, in which the velocity amplitude of the primary is small. Both distributions peak at $0.95 \leq q < 0.975$. The broad excess at $q \approx \numrange{0.2}{0.6}$ in the full sample comes mostly from contact and near-contact binaries: 74\% of the EBs with $q < 0.5$ have $\mu \geq 0.7$. Of the systems with $\mu < 0.7$, 38\% have $q > 0.95$, and most of the 7\% with $q < 0.5$ are Algols. An excess of twins is known among close binaries \citep{moe2017}, but the effect here is amplified by our selection: the lines of both stars have to be measured and both eclipses detected, which favors stars of similar luminosity. We do not correct the distribution for selection.

\section{Discussion} \label{sec:discussion}

In this section we compare our results to the two official Gaia DR4 deliverables, the CU7 geometric EB modeling \citep{DR4-DPACP-264} and the physical EB modeling of CU4 (object processing; \citealt[][Sec.~11.7]{2026gdr4.reptE..11A}; \citealt{DR4-DPACP-300}). We also showcase the prospects of combining Gaia DR4 data with \tess photometry.

\subsection{Comparison with CU7 Results}

\citet{DR4-DPACP-264} present a catalog of $\unsim$2.4 million eclipsing binary candidates based on the variability analysis. Each candidate has an associated orbital period and a geometrical model that was fit to the $G$-band light curve. The model approximates light curves by up to two Gaussians (eclipses) and a cosine term with half the orbital period (ellipsoidal variation). As such, the model is purely geometric, providing estimates for eclipse depths, widths and separations. These values, in turn, can be used to estimate physical quantities such as temperature ratio, sum of fractional radii, orbital eccentricity, inclination and argument of periastron.

\begin{figure*}[t!]
    \centering
    \includegraphics[width=\textwidth]{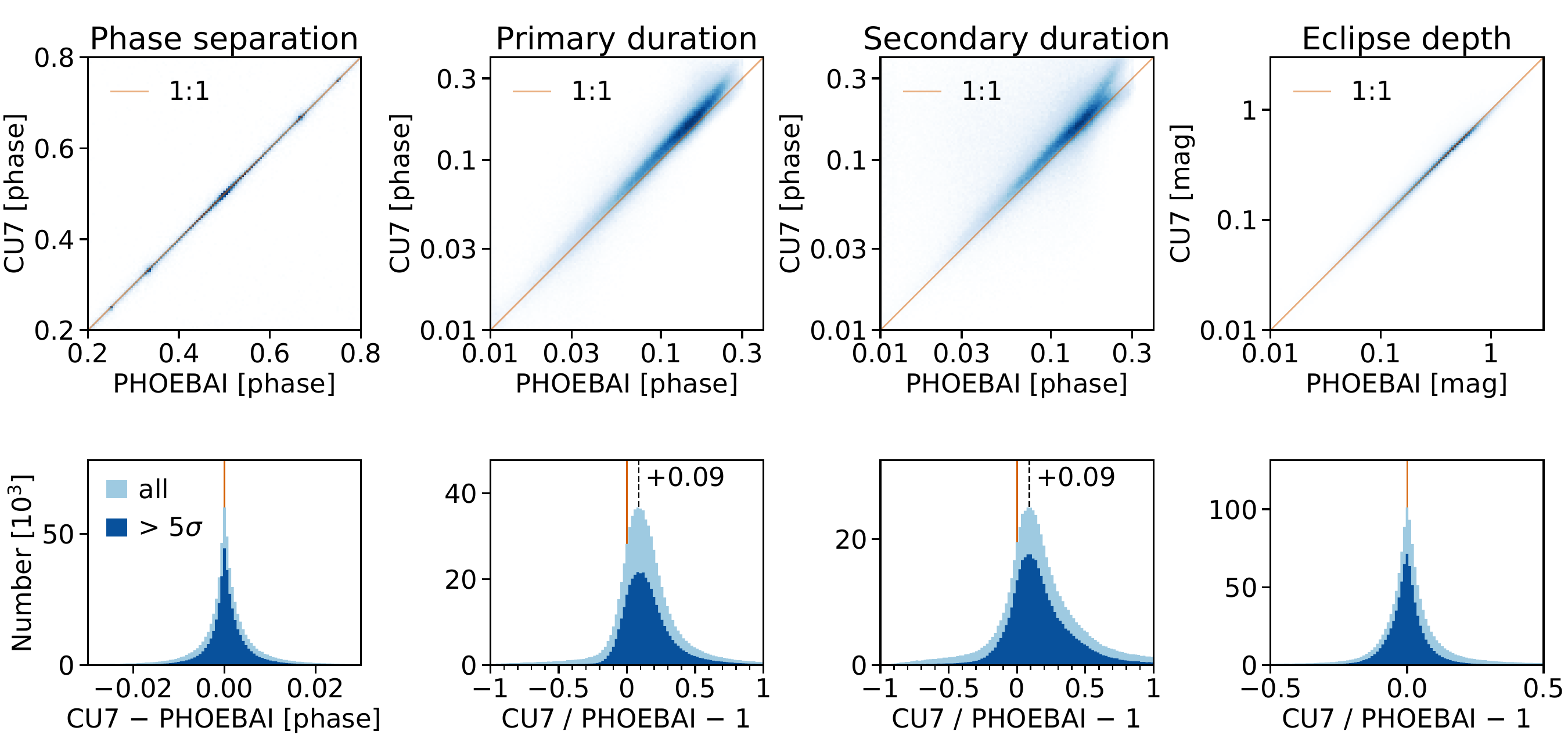}
    \caption{Comparison of phase separation, primary and secondary eclipse duration, and eclipse depth between CU7 and \phoebaints. Phase separations in the top panel are shown only for eccentric solutions; the pile-ups near 1/4, 1/3, 2/3 and 3/4 correspond to systems whose period is 2 or 3/2 times the true one (Sec.~\ref{sec:periods}). Depths include both eclipses. Solid lines mark 1:1 correspondence. Bottom: histograms of the residuals for all systems (light), including circular solutions, and for those with both depths above $5\sigma$ (dark); the tails extend beyond the plotted ranges. Dashed lines mark the peaks of the duration residuals: CU7 durations are systematically longer, typically by $\unsim9\%$.}
    \label{fig:cu7}
\end{figure*}

To compare our results with theirs, we take the opposite route: from the physical \phoebai models we predict eclipse depths, widths and separations, and compare them to those from CU7.
We limit the comparison to geometrical parameters for the detached and semi-detached systems ($\mu < 0.763$; Sec.~\ref{sec:morphology}). Eclipse positions and phases of conjunctions (hence phase separation) are predicted from Kepler's equation \citep{prsa2018}. Eclipse durations are determined by the phase intervals between the first and last contact, i.e., when the plane-of-sky-projected stellar horizons meet at ingress and at egress. As we utilize \phoebai models, we implicitly assume Roche geometry and pseudo-synchronous rotation. We measure eclipse depths in the $G$ passband, from the brightest point of the light curve to the light minimum in each eclipse. CU7 measures depths in the same way, but defines the duration as $5.6\sigma$ of the best-fit Gaussian, up to 0.4 in phase \citep[][Sec.~15.9]{2026gdr4.reptE..15A}. We leave out the systems for which CU7 models only one eclipse. The final comparison sample includes $\unsim\num{730000}$ systems. The results are summarized in Table~\ref{tab:cu7} and depicted in Fig.~\ref{fig:cu7}.

\begin{table}[t!]
    \centering
    \footnotesize
    \caption{CU7 geometric parameters compared to the predictions from the \phoebai solutions. The scatter is 1.48 times the median absolute deviation. \label{tab:cu7}}
    \begin{tabular}{lrrrr}
    \hline \hline
     & \multicolumn{2}{c}{All systems} & \multicolumn{2}{c}{Depths above 5$\sigma$} \\
    Quantity & median & scatter & median & scatter \\
    \hline
    Phase separation, CU7 $-$ \phoebaints & $+0.0003$ & 0.0050 & $+0.0003$ & 0.0029 \\
    Primary depth, CU7 / \phoebai $-$ 1 & $+0.007$ & 0.065 & $-0.004$ & 0.047 \\
    Secondary depth, CU7 / \phoebai $-$ 1 & $+0.011$ & 0.103 & $+0.003$ & 0.057 \\
    Primary duration, CU7 / \phoebai $-$ 1 & $+0.121$ & 0.165 & $+0.125$ & 0.148 \\
    Secondary duration, CU7 / \phoebai $-$ 1 & $+0.173$ & 0.273 & $+0.139$ & 0.190 \\
    \hline
    \end{tabular}
\end{table}

The phase separations largely agree between the two data sets, with a scatter of 0.005 in phase. The distribution has a long tail: in 17\% of the systems the separations differ by more than 0.05. In most of these outliers, the depth of the Gaussian that corresponds to the secondary eclipse is below $5\sigma$. These Gaussians are typically much wider than those of the primary eclipses, and their phases are distributed largely uniformly. When both eclipses are well measured, the scatter drops to 0.003 and only 2.3\% of the separations differ by more than 0.05 (cf.~Table \ref{tab:cu7}).

CU7 durations are systematically longer than the time between first and last contact: the residuals peak at $\unsim9\%$ for both eclipses, with medians of 12\% for primary and 17\% for secondary eclipses. Most of this difference comes from CU7's width definition (5.6$\sigma$) and from the way out-of-eclipse variation is modeled: when the CU7 model includes a cosine term, the excess for primary eclipses is \numrange{4}{14}\% at any $\mu$; when it does not, the Gaussians also absorb the ellipsoidal variation, and the excess grows from 8\% for $\mu < 0.15$ to $\unsim30\%$ for $\mu > 0.5$. CU7 durations should therefore not be used as contact times, for example to estimate the sum of the fractional radii, without correcting for this difference.

The depths agree to $\unsim1\%$, with a scatter of 7\% for primary and 10\% for secondary eclipses, and 5\% and 6\% when both eclipses are well measured.

\subsection{Comparison with CU4 Results}

Astrophysical modeling of the EB candidates was done within the Non-Single Star (NSS) processing \citep[][Sec.~11.7]{2026gdr4.reptE..11A}. Its inputs are the outlier-cleaned $G$ and $\grp$ light curves of the 2.4 million candidates and their CU7 periods. To fit within the available computing resources, only the $\unsim$1.6 million candidates whose geometric models have a global ranking of at least 0.5 and that have at least 21 $G$ measurements were processed; a $G+\grp$ fit additionally required 15 $\grp$ measurements, and is published only for sources with low reddening ($E(\gbp - \grp) < \qty{0.1}{\mag}$) whose joint fit is better than the $G$-only fit. The model is a Roche-geometry simulator with capabilities similar to the Wilson--Devinney code \citep{wilson1971, wilson1979}, deployed in two stages: the light curve is first matched against a library of $\unsim$3 million synthetic light curves sampled at 100 phase points, and the parameters of the best matches with at least three data points in each eclipse then seed a Levenberg--Marquardt optimizer. Solutions are rejected in post-processing when their goodness of fit is poor, when their parameters are strongly correlated, when the covariance matrix could not be computed, when parameters sit at their boundaries, or when the uncertainties of the inclination or the argument of periastron are large. The final catalog holds $\unsim1.2$ million EB solutions.

Both CU4 and \phoebai fit Roche models to the same light curves, so their parameters can be compared directly. They differ in the physics (CU4 uses blackbody atmospheres, \phoebai uses model atmospheres) and in the treatment of the uncertainties: CU4 gives one solution per system, with uncertainties from the covariance matrix at the minimum, which are likely underestimated \citep[][Sec.~11.7.7]{2026gdr4.reptE..11A}, while \phoebai samples the posterior, preserving correlations and asymmetries, and keeping alternative solutions that describe the light curve equally well. We therefore test not only how close the two sets of parameters are, but also whether CU4's values and uncertainties are consistent with our posteriors.

We limit the comparison to detached and semi-detached systems ($\mu < 0.763$); \num{403514} of them (44\%) have a CU4 solution. CU4 labels the more luminous star (in $G$) as the primary, while star~1 in our comparison is the star eclipsed at the deeper eclipse, so we exchange the stars in $\unsim20\%$ of CU4's solutions. CU4 publishes only the sum of the fractional radii because the individual radii may be unreliable; we derive them from the published fill factors, mass ratios and eccentricities. Nearly all CU4 solutions rely on the $G$ light curve alone, which constrains the ratio of the surface brightnesses but not the temperatures, so we compare $S_2/S_1$ instead of the temperature ratio. We compare mass ratios only where CU4 fit them.

We compare the CU4 solutions with the \phoebai posteriors in two ways: with the posterior of the best-fit solution, and with the joint posterior of all statistically indistinguishable solutions ($\Delta \mathrm{BIC} \leq 10$), each weighted by its approximate relative probability, $\exp(-\Delta\mathrm{BIC}/2)$ \citep{kass1995}. These solutions differ in the orbit (circular or eccentric) and in how the catalog information is assigned to the two stars (the two cases in Sec.~\ref{sec:phoebai_runs}).

\begin{table}[t!]
    \centering
    \footnotesize
    \caption{CU4 solutions compared to the \phoebai posteriors. \label{tab:cu4}}
    \begin{tabular}{lrrcc}
    \hline \hline
     & \multicolumn{2}{c}{CU4 $-$ \phoebaints} & \multicolumn{2}{c}{Within 95\%} \\
    Quantity & median & scatter & best fit & joint \\
    \hline
    Inclination [deg] & $+0.33$ & 2.22 & 66\% (82\%) & 68\% (83\%) \\
    $(R_1+R_2)/a$     & $-0.0036$ & 0.0165 & 68\% (81\%) & 70\% (82\%) \\
    $\log(R_2/R_1)$   & $+0.001$ & 0.090 & 63\% (75\%) & 66\% (77\%) \\
    $\log(S_2/S_1)$   & $+0.032$ & 0.061 & 63\% (77\%) & 65\% (78\%) \\
    \quad all four together & & & 44\% (59\%) & 46\% (61\%) \\
    $\log(L_2/L_1)$   & $+0.052$ & 0.217 & 62\% (75\%) & 65\% (77\%) \\
    $e\cos\omega$     & $+0.0000$ & 0.0017 & 70\% (80\%) & 71\% (80\%) \\
    $e\sin\omega$     & $+0.0005$ & 0.0581 & 50\% (58\%) & 51\% (58\%) \\
    $\log q$          & $-0.009$ & 0.359 & 48\% (70\%) & 51\% (72\%) \\
    \hline
    \end{tabular}
    \tablecomments{Differences and scatter (1.48 times the median absolute deviation) in columns 1 and 2 are computed between the CU4 values and posterior medians. Posterior comparisons give the percentage of CU4 parameters within the 95\% interval of the posterior: at face value and, in parentheses, accounting for the CU4 uncertainties. $S_2/S_1$ and $L_2/L_1$ are the surface brightness and luminosity ratios in $G$.
    }
\end{table}

\begin{figure*}[t!]
    \centering
    \includegraphics[width=\textwidth]{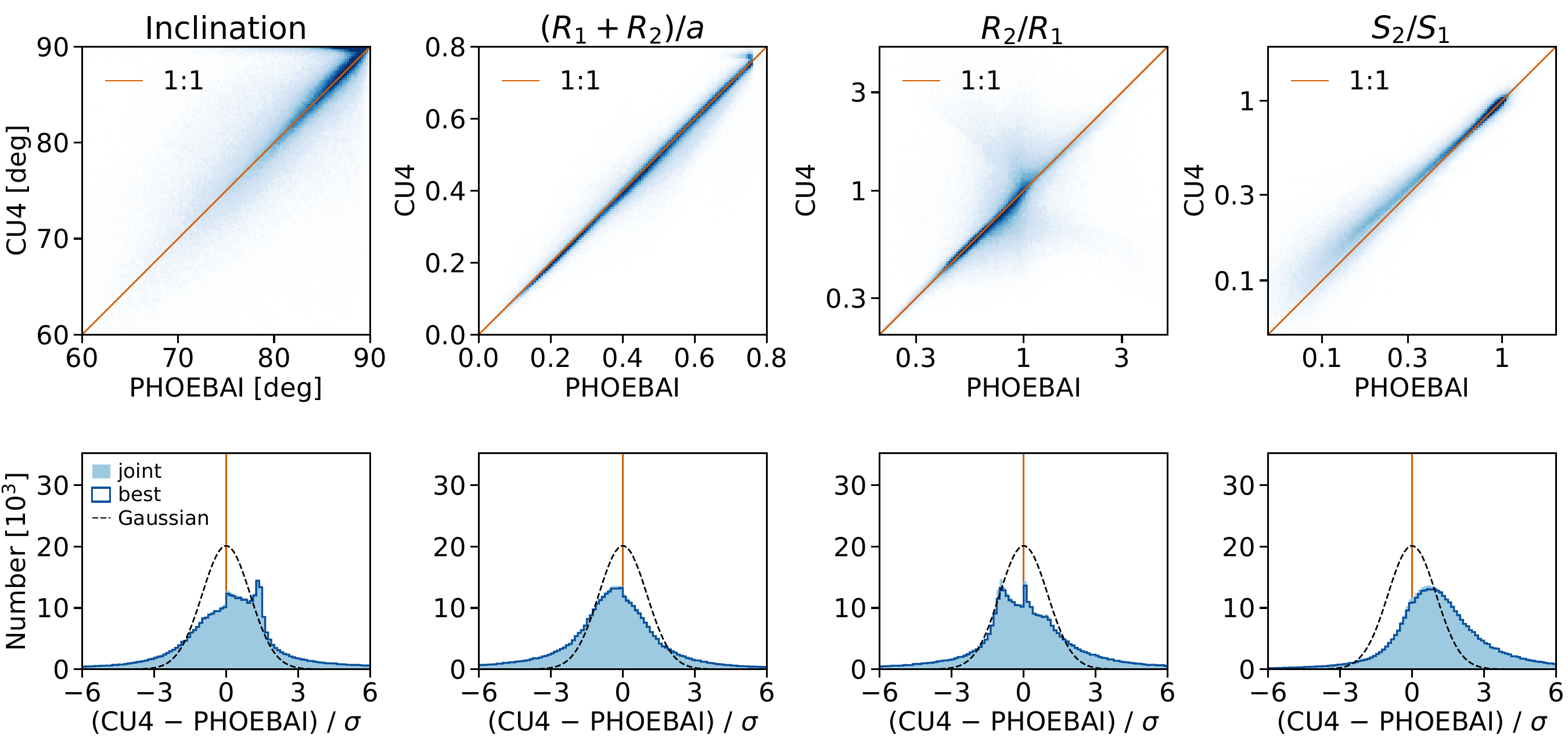}
    \caption{Comparison of the inclination, sum of the fractional radii, radius ratio and surface brightness ratio between CU4 and \phoebaints. Top: CU4 values against the medians of our best-fit posteriors. Solid lines mark 1:1 correspondence. Bottom: differences between the two in units of our $1\sigma$ uncertainty, for the joint (filled) and the best-fit posteriors (outlined); the tails extend beyond the plotted ranges. Dashed lines show the distribution expected for values drawn at random from our posteriors. The pile-up at $(R_1+R_2)/a \approx 0.76$ is where both stars fill their Roche lobes, and the narrow peak in the inclination residuals comes from CU4 solutions at $i \approx \qty{90}{\degree}$.}
    \label{fig:cu4}
\end{figure*}

Table~\ref{tab:cu4} and Fig.~\ref{fig:cu4} summarize the results. On average, the two sets agree: the median differences are \qty{0.3}{\degree} in inclination, 1\% in $(R_1+R_2)/a$ and below 1\% in $R_2/R_1$. For individual systems, however, the differences often exceed the uncertainties. We focus on the four parameters that shape the eclipses: $i$, $(R_1+R_2)/a$, $R_2/R_1$ and $S_2/S_1$. For each of them, CU4's value lies within the 95\% interval of our best-fit posterior in about two thirds of the systems, and for all four together in 44\%. Accounting for CU4's uncertainties raises these fractions to \numrange{75}{82}\% and 59\%, respectively. This suggests that CU4's parameter uncertainties are underestimated; for comparison, the most probable sample of our own posterior lies within the same region in 99\% of the systems.

The joint posteriors raise the agreement only marginally ($\sim$2\%), because most systems have either a single solution within the margin (64\%) or several that nearly coincide. In the systems that differ, CU4 reports one of the several solutions supported by the data, possibly only a local minimum. These results reinforce the need for probabilistic sampling of the parameter space in order to obtain robust error estimates of parameter values.

\begin{figure*}[t!]
    \centering
    \includegraphics[width=\textwidth]{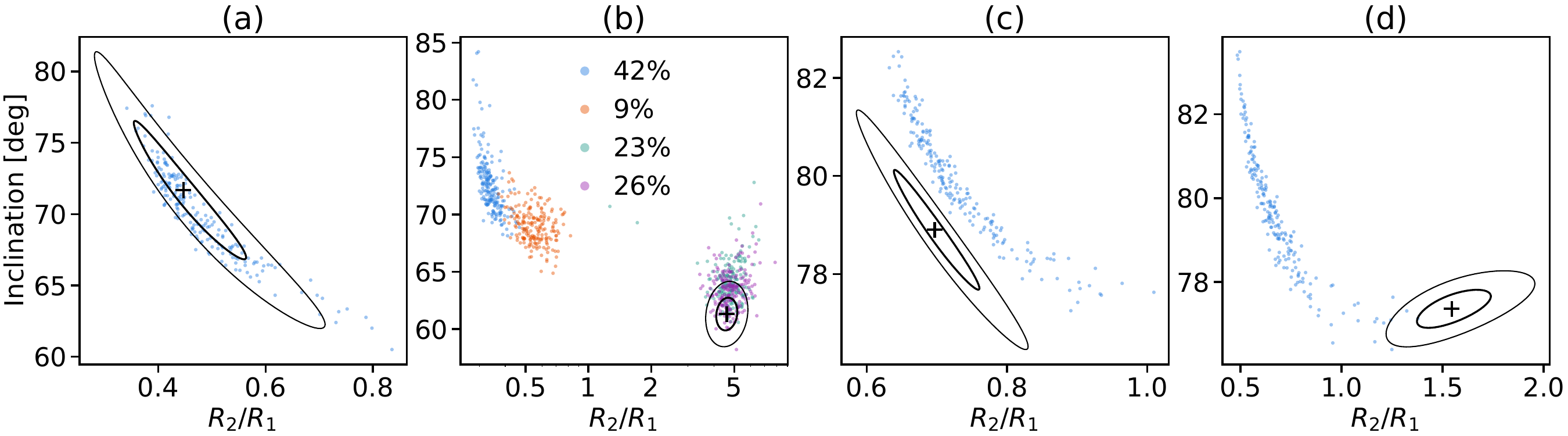}
    \caption{Posterior samples of \phoebai solutions (dots) and CU4 solutions (crosses) with their $1\sigma$ and $2\sigma$ uncertainty contours for four systems. (a) The two agree. (b) Four \phoebai solutions (colors) are statistically indistinguishable; the legend gives their weights in the joint posterior. CU4's solution is not our best fit but agrees with two of the others. (c) Each CU4 value lies within our 68\% interval, but their combination lies outside the posterior. (d) CU4's radius ratio is the inverse of ours. From left to right, the systems are Gaia DR4 6034774885970820992, 4053217537187695744, 4658417328518796032 and 3350460385101939584.}
    \label{fig:cu4_examples}
\end{figure*}

Fig.~\ref{fig:cu4_examples} shows why a single value with a symmetric uncertainty is often not sufficient. In panel (a), the two pipelines agree. In panel (b), four \phoebai solutions are statistically indistinguishable and form two groups with very different radius ratios and inclinations; CU4's solution belongs to the group that does not contain our best fit. In panel (c), each CU4 value lies within our 68\% interval, but together they miss the narrow region that the light curve allows. Because the radii and the inclination are strongly correlated, agreement in each parameter does not imply agreement of the whole solution. In panel (d), CU4's radius ratio is the inverse of ours, which happens in 5\% of the systems where the two stars differ in radius by more than 25\%. Posteriors are also often asymmetric: for both $i$ and $R_2/R_1$, the two sides of our 68\% interval differ by more than a factor of 1.5 in about a third of the systems.

We also observe systematic rather than random differences. In the $13 < G < 19$ range, the uncertainties of both data sets grow by factors of \numrange{3}{7}, but the scatter of the differences grows by less than a factor of 1.6. The agreement is worst for the brightest systems: all four parameters agree with our best-fit posterior in 11\% of the systems at $G < 14$, compared to 61\% at $G > 18$. For bright systems, the uncertainties of at least one of the two pipelines are thus too small. The largest offset is in the surface brightness ratio: CU4's values are closer to unity than ours, by an amount that grows with the contrast between the stars, from zero for equal stars to \qty{0.1}{\dex} for $S_2/S_1 < 0.16$.

The parameters of eccentric systems follow the same pattern. Their $e\cos\omega$, set by the separation of the eclipses, agrees to 0.002. Their $e\sin\omega$, which rests on the eclipse durations, agrees to 0.06, and only half of CU4's values lie within our 95\% interval. CU4 finds another \num{34236} systems eccentric, 80\% of them with $P < \qty{2}{\day}$; for $P \leq \qty{1}{\day}$, we fit only circular orbits (Sec.~\ref{sec:phoebai_runs}). In most of these systems, the secondary star is much cooler than the primary ($S_2/S_1 \sim 0.13$), so the secondary eclipse is shallow and its phase poorly determined. CU7 offers an independent test: where CU4 finds $|e\cos\omega| > 0.03$, CU7's phase separation confirms it for only 17\% of these systems, compared to 81\% of those that both pipelines find eccentric.

In summary, CU4 and \phoebai agree on average, but the uncertainties of individual CU4 solutions should be taken as lower limits. For studies of individual systems, we recommend the posterior samples, which are available for every system that we modeled (Sec.~\ref{sec:database}): they show which combinations of parameters the light curve allows, and whether more than one solution describes it.

\subsection{\tess Light Curves and Gaia Double-lined Orbits}

A double-lined spectroscopic orbit gives the masses of the two stars only up to a factor $\sin^3i$, so the inclination has to come from elsewhere, usually from eclipses. Gaia DR4 delivered more than \num{8000} double-lined spectroscopic orbits, and for 429 of them the orbit was fit together with the eclipses in the Gaia light curve (released as \textit{EclipsingSpectroSB2}), which gives the inclination and the sum of the fractional radii. These solutions are limited mainly by the Gaia epoch photometry, which has only a few points in each eclipse (cf.~Sec.~\ref{sec:selection}). Other surveys, on the other hand, observe targets at a much higher cadence; \tessnts, for example, observes stars for $\unsim$27 days almost without interruption, with a cadence of \qty{30}{min} to \qty{200}{s} in its full-frame images \citep{pawar2027}. These data alleviate the Gaia sampling problem by densely covering the eclipses, especially when folded in phase. To quantify how much \tess light curves improve the joint fit with Gaia DR4 data, we compare models with \tess data against joint solutions using Gaia light curves and radial velocities.

As a proof of concept, we selected five detached EBs from the \tess EB sample that have joint DR4 solutions, including two benchmarks (GZ~CMa and RZ~Cha; Table~\ref{tab:sb2gain}). Each system was fit with \phoebents: once to the \tess light curve and once to the Gaia DR4 $G$ light curve. The \tess light curves come from $3\times3$ pixel aperture photometry of the full-frame images, with a cadence of \qty{30}{min} (\qty{10}{min} for TIC~349490253). We fit the individual exposures without binning and average the model over each exposure. The sum and the ratio of the fractional radii, the inclination, the temperature ratio and third light were adjusted, while the mass ratio and the projected semimajor axis were fixed from the RV solution. For fifteen eclipsing binaries with published masses \citep{southworth2015,Eker2018}, Gaia's own masses differ from the published ones by about twice their quoted errors. We therefore enlarge the errors of the Gaia velocity amplitudes. As we leave those of the inclination and of the published masses unchanged, a factor of 2.3 is needed for the differences to match the errors.

\begin{figure*}
\centering
\includegraphics[width=\textwidth]{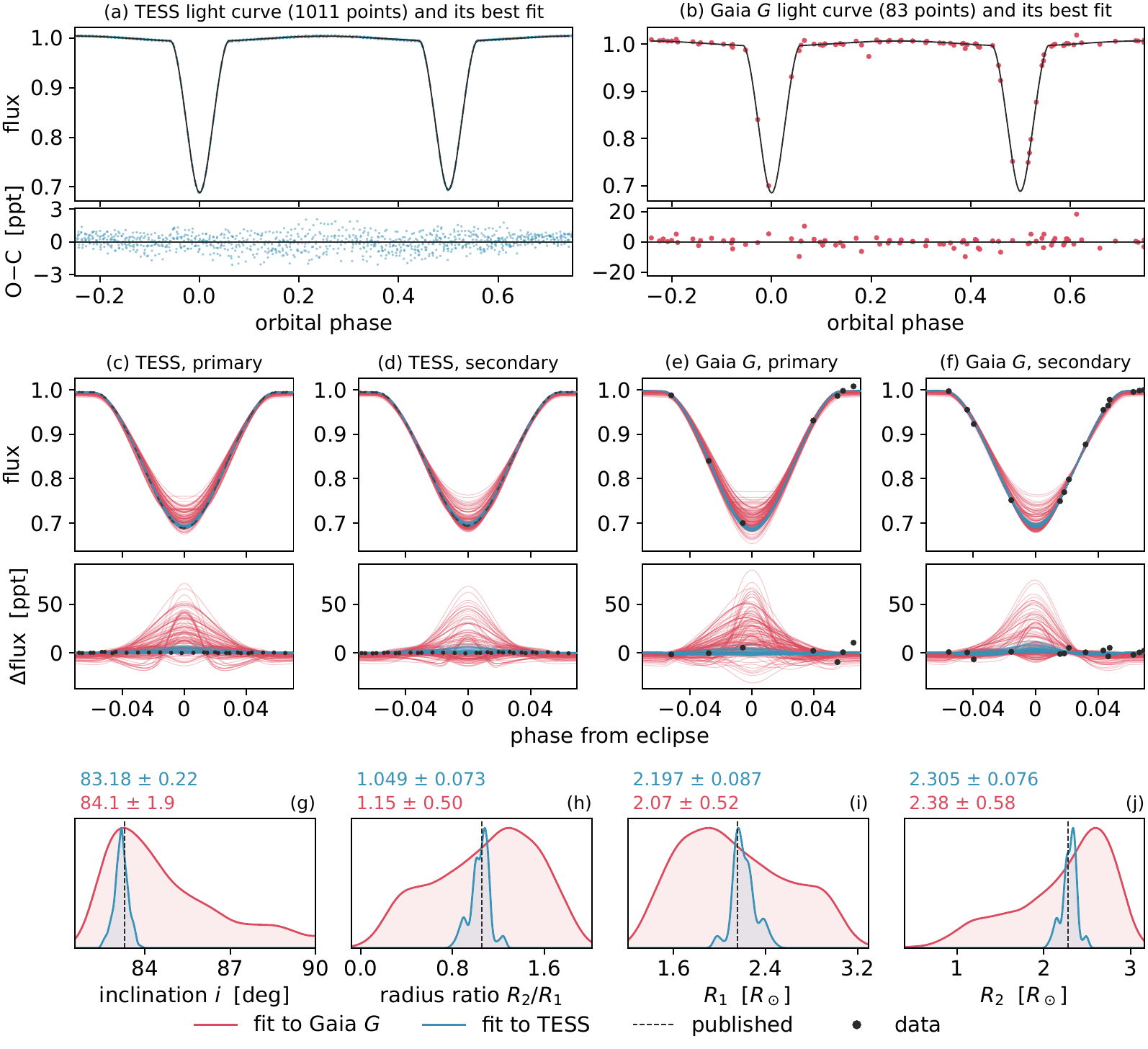}
\caption{RZ~Cha (TIC~394730113), fit with the same Gaia DR4 orbit. (a, b) \tess and Gaia DR4 $G$ light curves with their best fits. (c--f) Both eclipses with the solutions within $1\sigma$ of the Gaia fit (red) and the \tess fit (blue), with the data in black; lower panels: each solution and the data minus the best fit. The \tess points in the lower panels are averages in phase bins of 0.0035, and all other points are individual measurements. (g--j) Posteriors of the inclination, the radius ratio $R_2/R_1$ and the two radii. Dashed lines are the published values \citep{southworth2025}.}
\label{fig:gaia_context}
\end{figure*}

Fig.~\ref{fig:gaia_context} illustrates the comparison for RZ~Cha. Both fits reproduce their own data, but the Gaia light curve has only five points in the primary eclipse, two of them at its edges, so the posteriors of the Gaia fit are wide, accommodating a range of eclipse shapes that all pass through the Gaia points. The dense sampling of the \tess light curve breaks this degeneracy. The \tess solution is in agreement with Gaia data for all five systems, to within $2\sigma$ in every quantity of Table~\ref{tab:sb2gain}. In TIC~255802749 the discrepancy with the Gaia light curve exceeds $5\sigma$ if only the photometric noise is counted, about half of it in the secondary eclipse, but with the systematic errors included the two fits agree to within $0.4\sigma$. For RZ~Cha and TIC~349490253, the majority of the Gaia models within $1\sigma$ fit the \tess light curve worse than every \tess model within $1\sigma$, which shows how much the \tess data narrow the range that the Gaia points allow. Gaia's own joint solutions also agree with the \tess fits to within $2\sigma$, except for the inclination of TIC~418244848, which differs by $3.6\sigma$.

For RZ~Cha \citep{Andersen1975,southworth2025} and GZ~CMa \citep{popper1985}, the radii from the Gaia orbit and the \tess light curves agree with the published values (Table~\ref{tab:sb2gain}) to within 2\%, compared to $\unsim4\%$ from the Gaia $G$ data. The masses, set by the Gaia RVs, also agree to within $\unsim4\%$.

Combining the Gaia RV orbit with the \tess light curve yields eclipse parameters $\unsim\numrange{1.7}{5.5}$ times more precise than the Gaia $G$ light curve alone (median over the five systems, systematic errors included). Gaia RVs and \tess light curves are thus complementary: the RVs provide masses and absolute sizes, while the light curves establish the relative proportions of the stars and the orbital geometry.

\begin{deluxetable*}{llccccccc}
\tabletypesize{\scriptsize}
\tablecaption{Masses, radii, inclination and temperature ratio from the \tess and Gaia DR4 $G$ light curves, each with the same Gaia DR4 RVs, from Gaia's own DR4 solution, and from the literature. \label{tab:sb2gain}}
\tablehead{\colhead{System} & \colhead{Source} & \colhead{$i$ (deg)} & \colhead{$M_1$ ($M_\odot$)} & \colhead{$M_2$ ($M_\odot$)} & \colhead{$R_1$ ($R_\odot$)} & \colhead{$R_2$ ($R_\odot$)} & \colhead{$R_1+R_2$ ($R_\odot$)} & \colhead{$T_2/T_1$}}
\startdata
TIC 394730113 & \tess & $83.18\pm0.22$ & $1.525\pm0.028$ & $1.540\pm0.021$ & $2.197\pm0.087$ & $2.305\pm0.076$ & $4.504\pm0.030$ & $0.9947\pm0.0011$ \\
(RZ Cha) & Gaia $G$ & $84.1\pm1.9$ & $1.516\pm0.030$ & $1.530\pm0.024$ & $2.07\pm0.52$ & $2.38\pm0.58$ & $4.434\pm0.091$ & $0.996\pm0.013$ \\
 & DR4 joint & $83.01\pm0.10$ & $1.526\pm0.028$ & $1.541\pm0.020$ & \nodata & \nodata & $4.486\pm0.022$ & \nodata \\
 & literature & $83.2920\pm0.0060$ & $1.488\pm0.011$ & $1.482\pm0.011$ & $2.1580\pm0.0059$ & $2.2809\pm0.0058$ & $4.4390\pm0.0083$ & \nodata \\
TIC 349490253 & \tess & $86.22\pm0.13$ & $1.823\pm0.019$ & $1.808\pm0.025$ & $2.130\pm0.054$ & $2.200\pm0.048$ & $4.329\pm0.024$ & $0.9860\pm0.0018$ \\
 & Gaia $G$ & $86.7\pm2.1$ & $1.821\pm0.020$ & $1.806\pm0.026$ & $2.28\pm0.13$ & $2.06\pm0.16$ & $4.330\pm0.067$ & $0.9860\pm0.0070$ \\
 & DR4 joint & $86.36\pm0.28$ & $1.822\pm0.018$ & $1.806\pm0.025$ & \nodata & \nodata & $4.291\pm0.017$ & \nodata \\
TIC 418244848 & \tess & $85.922\pm0.063$ & $1.480\pm0.041$ & $1.463\pm0.055$ & $1.745\pm0.031$ & $1.695\pm0.030$ & $3.439\pm0.038$ & $0.9859\pm0.0008$ \\
 & Gaia $G$ & $86.05\pm0.35$ & $1.478\pm0.040$ & $1.461\pm0.056$ & $1.653\pm0.051$ & $1.784\pm0.045$ & $3.435\pm0.041$ & $0.9854\pm0.0010$ \\
 & DR4 joint & $86.220\pm0.053$ & $1.479\pm0.041$ & $1.461\pm0.056$ & \nodata & \nodata & $3.366\pm0.035$ & \nodata \\
TIC 255802749 & \tess & $82.27\pm0.47$ & $2.23\pm0.20$ & $1.74\pm0.28$ & $2.51\pm0.10$ & $1.794\pm0.097$ & $4.30\pm0.17$ & $0.9398\pm0.0033$ \\
 & Gaia $G$ & $82.60\pm0.83$ & $2.22\pm0.20$ & $1.74\pm0.27$ & $2.52\pm0.11$ & $1.78\pm0.11$ & $4.31\pm0.17$ & $0.9414\pm0.0047$ \\
 & DR4 joint & $81.89\pm0.16$ & $2.23\pm0.20$ & $1.75\pm0.27$ & \nodata & \nodata & $4.29\pm0.16$ & \nodata \\
TIC 295942779 & \tess & $86.82\pm0.18$ & $2.251\pm0.047$ & $2.060\pm0.034$ & $2.525\pm0.036$ & $2.105\pm0.057$ & $4.630\pm0.037$ & $0.9738\pm0.0014$ \\
(GZ CMa) & Gaia $G$ & $87.63\pm0.49$ & $2.246\pm0.047$ & $2.057\pm0.033$ & $2.573\pm0.036$ & $2.058\pm0.071$ & $4.632\pm0.071$ & $0.9799\pm0.0045$ \\
 & DR4 joint & $87.45\pm0.31$ & $2.247\pm0.048$ & $2.057\pm0.034$ & \nodata & \nodata & $4.548\pm0.027$ & \nodata \\
 & literature & $86.60\pm0.10$ & $2.206\pm0.019$ & $2.005\pm0.018$ & $2.492\pm0.032$ & $2.131\pm0.037$ & $4.623\pm0.049$ & \nodata \\
\enddata
\tablecomments{Star 1 is eclipsed at the deeper eclipse and, as the orbits are circular, is the hotter star. Errors combine the statistical and systematic errors of the light-curve fits with those of the Gaia velocity amplitudes, the latter with their stated errors enlarged by a factor of 2.3. ``DR4 joint'' is Gaia's own joint solution of its eclipses and velocities, which gives the inclination and the sum of the volume-equivalent radii but no individual radii; it gives no error for that sum, so the error listed here comes from the orbit alone. Literature masses and radii are from DEBCat \citep{southworth2015}, inclinations from \citet{southworth2025} for RZ~Cha and \citet{popper1985} for GZ~CMa. The published radii of RZ~Cha, from spherical stars, are converted to volume-equivalent radii (0.4\% larger).}
\end{deluxetable*}

\section{Conclusions} \label{sec:conclusions}

Even the cursory rundown of science deliverables presented in Sec.~\ref{sec:results} makes it abundantly clear that Gaia DR4 is indeed revolutionizing eclipsing binary science, much like \kepler \citep{borucki2010} and \tess \citep{ricker2015} before it, and alongside Rubin \citep{ivezic2019}, Roman \citep{spergel2015}, PLATO \citep{rauer2025} and other large missions and surveys. In this paper, the first in a series, we presented extensive modeling solutions for 1+ million detached and semi-detached binary stars, fit exclusively to Gaia DR4 data. These solutions, based on the \phoebai engine, were derived on the timescale of weeks, after a multi-year preparation of the network infrastructure and processing pipeline. This paper is in no small part a testament to the entire Gaia team that provided us with this exquisite data set. It is our hope and expectation that the presented catalog of EB models, based on the EB candidates of \citet{DR4-DPACP-264} and \citet{DR4-DPACP-258}, will support a multitude of community scientific explorations in stellar astrophysics.

Comparisons with CU4 and CU7 deliverables show broad consensus. The differences between \phoebai and CU7 are driven by design: the CU7 pipeline fits a two-Gaussian model to measure the geometric properties of the EBs (eclipse depths, widths and separations), while \phoebai delivers fully optimized and fully sampled physical solutions. The CU4 pipeline delivers a physical model, which can be compared directly with our own; the median differences are small, but the differences for individual systems can be large, which points to underestimated parameter uncertainties. Likewise, assuming symmetric uncertainties does not reliably capture the topology of the parameter space and can bias the results.

Our work continues towards characterizing the $\unsim2$ million contact binaries and ellipsoidal variables found in the Gaia DR4 release. We deliberately separate them from this effort because the training set, the resulting \phoebai networks, and physical circumstances that govern contact binaries are inherently distinct. Contact binary solutions will also feature full OPT and SAMPLE runs and they will be ingested into the database and be made available to the community on \url{https://gaiaEBs.villanova.edu}.

Gaia DR5, not expected before the end of 2030\footnote{\url{https://www.cosmos.esa.int/web/gaia/release}}, will be based on the complete 10.5 years of mission data, from 2014 July to 2025 January, nearly doubling the time span of DR4. For eclipsing binaries, the longer baseline means about twice as many epochs: the median EB in our sample has 80 $G$ epochs in DR4 and is expected to have $\unsim$150 in DR5. More importantly, the median number of points in the primary eclipse will grow from 4 to $\unsim$8. The fraction of detached and semi-detached systems with at least three points in each eclipse will rise from 62\% to more than 75\%, and long-period systems will be caught in eclipse in more orbits, extending the range of periods over which the sample is complete. We further expect that the uncertainties will decrease with the time span $T$ as $T^{-1/2}$, because the number of data points is proportional to $T$. The uncertainties of time-dependent quantities, such as periods or apsidal motion, will decrease as $T^{-3/2}$, because the longer baseline adds another factor of $T^{-1}$.\footnote{\url{https://www.cosmos.esa.int/web/gaia/mission-extension}} Thus, we expect a factor of $\unsim2.6$ improvement in periods and eclipse timing variations, directly affecting the detectability of apsidal motion, mass transfer and other related phenomena. Twice as many RVS transits will likewise yield more double-lined orbits and more precise velocity amplitudes, hence masses. With the \phoebai infrastructure in place, and with networks for contact binaries, which we will train next, the full DR5 data set can be modeled within weeks of its release.

\begin{acknowledgments}
First and foremost, we would like to acknowledge the incredible Gaia team that made this scientific exploration possible. In particular, we acknowledge CU7 members Krzysztof Nienartowicz, Grégory Jevardat de Fombelle and Laurent Eyer for their work on classification, disposition and curation of the EB candidate list and the associated data, and leadership of CU7. Funding for this effort was provided by NASA ADAP 80NSSC24K0822 and by NSF AST-2306996, which we gratefully acknowledge. Marcin Wrona was supported by research project No.~BPN/BEK/2023/1/00067, funded by the Polish National Agency for Academic Exchange under the Bekker NAWA 2023 program. Tilak Pawar and Behzad Tahmasebzadeh acknowledge the Villanova MSE postdoctoral program that supported their involvement. Gregor Traven acknowledges financial support of the Slovenian Research Agency (research core funding No. P1-0188) and the European Space Agency (Prodex Experiment Arrangement No. 4000143450). This work used the Augie HPC cluster, funded by award NSF 2018933, at Villanova University; the Department of Astrophysics's Terra HPC; and the University of Ljubljana's Orion HPC. The team made use of Claude Code (Anthropic) to distribute the code to HPC clusters, gather results and ingest them into the database, and run code for data analysis and figures -- a significant time-saver that we gratefully acknowledge. We also extend our profound thanks to Lauren Siebert for providing us with an endless stream of snacks while we were pulling all-nighters to complete this project.

This work has made use of data from the European Space Agency (ESA) mission {\it Gaia} (\url{https://www.cosmos.esa.int/gaia}), processed by the {\it Gaia} Data Processing and Analysis Consortium (DPAC, \url{https://www.cosmos.esa.int/web/gaia/dpac/consortium}). Funding for the DPAC has been provided by national institutions, in particular the institutions participating in the {\it Gaia} Multilateral Agreement.

\end{acknowledgments}

\facilities{Gaia, \tess}

\software{\phoebents{} \citep{prsa2005, prsa2016, conroy2020}, \phoebaints{} \citep{wrona2025}, TensorFlow \citep{tensorflow2015}, Keras \citep{chollet2015}, NumPy \citep{harris2020}, SciPy \citep{scipy2020}, Astropy \citep{astropy2022}, scikit-learn \citep{pedregosa2011}, Matplotlib \citep{hunter2007}}

\bibliography{manuscript}{}
\bibliographystyle{aasjournalv7}

\end{document}